\documentclass[aps,pra,10pt,twocolumn,superscriptaddress,floatfix,longbibliography]{revtex4-2}

\usepackage[T1]{fontenc}
\usepackage{amsmath,amsthm,amssymb}
\usepackage{txfonts}
\usepackage{dsfont}
\usepackage{graphicx}
\usepackage{xcolor}
\usepackage{ragged2e}
\usepackage[colorlinks=true,linkcolor=blue,citecolor=blue,urlcolor=blue]{hyperref}

\newcommand{\id}{\mathds{1}}
\newcommand{\tr}{\operatorname{Tr}}
\newcommand{\ket}[1]{|#1\rangle}
\newcommand{\bra}[1]{\langle #1|}
\newcommand{\avg}[1]{\langle #1\rangle}
\newcommand{\SP}{\mathcal{S}_{\rm P}}
\newcommand{\SF}{\mathcal{S}_{\rm F}}

\newtheorem{theorem}{Theorem}
\newtheorem{lemma}{Lemma}
\newtheorem{proposition}{Proposition}
\newtheorem{corollary}{Corollary}

\begin{document}

\title{Quantum networks in time}

\author{Sudip Chakrabarty}
\email{sudip27042000@gmail.com}
\affiliation{S. N. Bose National Centre for Basic Sciences, Block JD, Sector III, Salt Lake, Kolkata 700106, India}

\author{Amit Kundu}
\email{amit8967@gmail.com}
\affiliation{Optics and Quantum Information Group, The Institute of Mathematical Sciences, CIT Campus, Taramani, Chennai 600113, India}

\begin{abstract}
Quantum theory predicts correlations that no classical model can explain, both between distant particles and between measurements on one particle at different times. For distant particles, network nonlocality has shown that such correlations become far more constraining when independent sources are connected through joint measurements. For measurements in time, no comparable network picture exists. Here we introduce networks whose links run through time. Independent particles are measured once, stored, and later measured together, so that each particle carries information from the first measurement to the second. We show that the correlations of these temporal networks are determined by Jordan products of observables and states. Biased outcomes of the first measurements act as classical messages sent forward in time. When the outcomes are unbiased, temporal qubit links reproduce exactly the correlators of maximally entangled pairs, so that for qubits time by itself offers nothing beyond space. Assuming only the dimension of the stored particles and the independence of the devices, and without assuming noninvasive measurements, temporal networks certify that the stored particles held information in states that no classical memory of the same dimension can imitate. For two-level memories read with one fixed joint measurement, the standard star-network witness sees the quantum memories only in pairs, whereas the full statistics count them exactly. In small stars, a suitable fixed measurement reveals every qubit memory at any nonzero visibility of the links. Explicit bounds for biased, drifting and leaking devices make the certificates directly testable. Networks in time thus offer a natural way to certify that stored particles carry quantum information.
\end{abstract}

\maketitle

\section{Introduction}
\label{sec:intro}

Bell's theorem tells us that measurements on separated parts of an entangled system can be correlated in a way that no local account of the world reproduces \cite{Bell1964,CHSH1969,Brunner2014}. Over the past fifteen years it has become clear that the shape of the experiment matters as much as the state. When several independent sources distribute particles that later meet in joint measurements, the independence of the sources is itself a constraint on any classical explanation \cite{Branciard2010,Branciard2012,Fritz2012,Tavakoli2022}. This constraint lowers the noise that entanglement swapping can tolerate before its correlations become classical \cite{Zukowski1993,Pan1998,Branciard2010,Branciard2012,Gisin2017,Saunders2017,Carvacho2017}, organizes the correlations of star networks \cite{Tavakoli2014,Andreoli2017,Rosset2016,Kundu2020}, permits nonlocality without any choice of measurement \cite{Renou2019}, and even distinguishes quantum theory over complex numbers from its real counterpart \cite{Renou2021}. Network nonlocality has since been extended to continuous-variable systems \cite{Chakrabarty2026CV} and to sources of multipartite entanglement \cite{Chakrabarty2026Tri}, and methods to bound such correlations now form a theory of their own \cite{Fritz2012,Wolfe2019,Tavakoli2022}. Throughout this theory, every link of a network is spacelike, namely a share of an entangled state that connects two places at the same time.

Correlations between measurements made at different times on one and the same system are, in many respects, just as rich. Sequential measurements violate inequalities that hold for every macrorealist theory, in which a system always has definite properties and can be observed without being disturbed \cite{LeggettGarg1985,Emary2014,Vitagliano2023}, and such violations have been observed with superconducting circuits, photons and spins \cite{PalaciosLaloy2010,Goggin2011,Knee2012}. When the observer at each time may choose between two settings, the correlations of a qubit at two times do not depend on its initial state and coincide with those of a maximally entangled pair \cite{Brukner2004}, and the full set of temporal correlations that a single qubit can produce has been characterized \cite{Hoffmann2018}. More generally, the set of two-time correlators of quantum systems is exactly the set of correlators of two distant parties, so that the Tsirelson bound \cite{Tsirelson1980} holds in time as well \cite{Fritz2010,Budroni2013}, and a partial transposition maps temporal correlations onto spatial ones \cite{Fullwood2026}. Temporal analogues of steering \cite{Chen2014}, pseudo-density operators \cite{Fitzsimons2015,Marletto2021} and process frameworks \cite{Chiribella2009,Oreshkov2012,Costa2018} treat both kinds of correlations on an equal footing, and time ordering is known not to obstruct entanglement swapping \cite{Peres2000,Ma2012,Megidish2013}. Sequences of measurements also certify the dimension of a system \cite{Spee2020a,Spee2020b}, verify quantum memories with minimal assumptions \cite{Rosset2018}, and witness quantum memory in non-Markovian processes \cite{Giarmatzi2021}.

All of these temporal results concern a single system, or a single link between two moments. It is not known how independent temporal links combine into a network, nor what such a network can reveal. Yet whenever independent particles are measured, kept for a while, and then measured together, as in processors with mid-circuit measurements \cite{Corcoles2021} or in repeater stations that store particles before swapping them \cite{Briegel1998}, the device is a network whose links run through time. For such a device the most basic question is whether the stored particles behaved as quantum memories, and how many of them did.

Three obstacles stand in the way of a clean answer. First, the classical benchmark of temporal tests usually assumes that measurements do not disturb the system, an assumption that no experiment can verify and that leaves room for the clumsiness loophole \cite{Wilde2012,Kofler2013}. Second, a measured particle can carry information about its measurement setting into the future, so temporal correlations may contain hidden classical communication \cite{Fritz2010}, which any fair comparison with spacelike networks must take into account. Third, real devices never meet idealized conditions exactly, so every certificate has to survive small imperfections.

We are thus led to the following questions. Which correlations of a temporal network certify that its memories are quantum, without assuming noninvasive measurements and without being misled by the communication that time allows? How many quantum memories can such correlations certify, and how does the answer depend on the joint measurement? Once the communication is accounted for, does time give a network anything that space does not?
We answer these questions for star networks, in which several independent particles are each measured once and later measured together by a central node.

\subsection*{Main results}

Our main results are the following.

\begin{itemize}
\item The correlations of temporal star networks are governed by Jordan products of observables and states, which are the Margenau-Hill operators of quasiprobability theory (Lemma~\ref{lem:jordan}). This structure bounds every temporal star network whose outer nodes measure projectively, and leave the particle in the projected state, by the Tsirelson-type value $\sqrt2$, in every dimension (Theorem~\ref{thm:tsirelson}).

\item Biased outcomes act as classical messages sent forward in time. With biased outcomes, independent classical bits reach the largest algebraic value, and every apparent advantage of temporal over spacelike links is an advantage of communication (Proposition~\ref{prop:bias}).

\item For unbiased outcomes, temporal qubit links produce exactly the correlators of maximally entangled spacelike pairs, so for qubits time by itself offers a network nothing that space does not (Theorem~\ref{thm:equiv}). For larger particles an unbiased outcome no longer closes the communication channel.

\item Without any assumption of noninvasive measurements, classical memories with $d\ge2$ states and unbiased outcomes never exceed $\min\{d/2,2\}$, and this bound is reached for every number of links (Theorem~\ref{thm:memory}).

\item When the outer outcomes are unbiased and the central node performs a single fixed joint measurement, the star-network quantity $\mathcal{S}_n$ of $k$ qubits and $n-k$ classical bits never exceeds $2^{\lfloor k/2\rfloor/n}$, so this witness sees quantum memories only in pairs (Theorem~\ref{thm:pairing} and Corollary~\ref{cor:certify}). A central node with a choice of measurement removes this restriction (Proposition~\ref{prop:input}).

\item The full statistics see more than $\mathcal{S}_n$. Arranged as a matrix whose rows are labelled by the input and outcome of one outer node, they have rank at most $d$ for a classical memory with $d$ states and at most $d^2$ for a quantum one, which is the network form of a known dimension bound. For two-level memories this rank test is exact. A link can be replaced by a classical bit if and only if its matrix has rank at most two, so the smallest number of qubits that explains the data equals the number of links whose matrix has rank above two (Theorem~\ref{thm:rank} and Corollary~\ref{cor:count}). The test is valid for any bias. In the bilocal network, and numerically in stars of three and four links, a suitable fixed measurement reveals every qubit at any nonzero visibility.

\item For outcomes whose bias is at most $\epsilon$, we derive tight bounds, so that in the temporal bilocal network a value above $1+\epsilon$ certifies that both memories are quantum (Theorems~\ref{thm:biasbits} and \ref{thm:bilocal} and Corollary~\ref{cor:bias}). The certificate holds whenever the product of link visibility and measurement sharpness exceeds $(1+\epsilon)/\sqrt2$ [Eq.~\eqref{eq:robustcert}]. Finite statistics, devices that drift from run to run, and memories that leak out of their two levels enter both certificates through explicit bounds (Propositions~\ref{prop:leak} and \ref{prop:drift}).
\end{itemize}

These results separate what time contributes to a network from what is merely communication, and they show that the remaining content is a statement about memory. They also give experimentally simple benchmarks for quantum memories that rely neither on noninvasive measurements nor on trusted measurement devices, but only on the dimension of the particles and on the independence of the devices. The memory certified in this way is the particle that is stored between the two measurements, and not the channel that connects it with the particle measured at the first time, as we explain in Sec.~\ref{subsec:assumptions}.

\subsection*{Structure of the paper}

Section~\ref{sec:prelim} introduces temporal star networks, our assumptions, the benchmarks and the Jordan structure of the correlations. Section~\ref{sec:bias} shows that biased outcomes amount to communication, and Sec.~\ref{sec:equiv} proves that temporal and spacelike qubit links coincide for unbiased outcomes. Section~\ref{sec:memory} certifies quantum memories, first through $\mathcal{S}_n$, then with noisy links, and finally through the full statistics, which count them exactly. Section~\ref{sec:imperfect} extends the certificates to biased outcomes, finite statistics, drift and leakage, Sec.~\ref{sec:robust} discusses implementation, and Sec.~\ref{sec:conclusions} concludes. The appendices contain the proofs of our main results, the optimal strategies, a discussion of central nodes that relay their particles, and our numerical methods.

\section{Preliminaries}
\label{sec:prelim}

We begin by describing the networks studied in this paper and the figure of merit used to quantify their correlations. We then state the assumptions under which our certificates hold, introduce the three benchmarks against which temporal networks are compared, and derive the operator structure that underlies all later results.

\subsection{Temporal star networks}
\label{subsec:setup}

\begin{figure*}[t]
\centering
\includegraphics[width=0.9\textwidth]{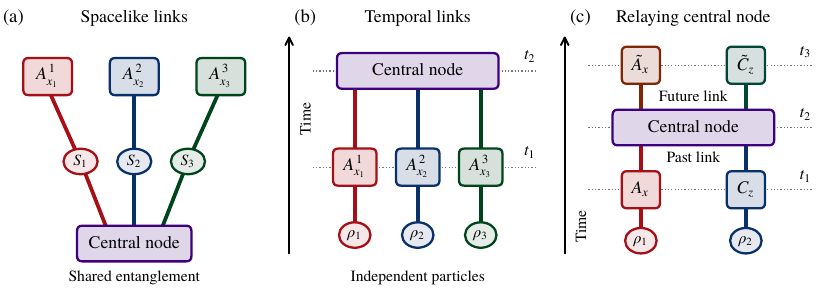}
\caption{\justifying\small Spacelike and temporal star networks. (a) Spacelike star network. Independent sources $S_1$, $S_2$ and $S_3$ (red, blue and green ellipses) share entanglement between the outer nodes $A^i_{x_i}$ and the central node (purple box). (b) Temporal star network. Three independently prepared particles in states $\rho_1$, $\rho_2$ and $\rho_3$ (red, blue and green worldlines) are measured by the outer nodes at time $t_1$ and jointly by the central node at the later time $t_2$. Each particle acts as a memory between the two times. (c) Relaying central node, discussed in Appendix~\ref{app:relay}. After the joint measurement at $t_2$, the particles are measured again at $t_3$ by $\tilde A_x$ and $\tilde C_z$ (brown and teal), which defines a future link in addition to the past link.}
\label{fig:scheme}
\end{figure*}

It is helpful to start from the familiar spacelike setting and then replace its links. In a spacelike star network, shown in Fig.~\ref{fig:scheme}(a), $n$ independent sources each send one system to an outer node and another system to a common central node. The outer nodes measure their systems, the central node performs a joint measurement on everything it has received, and the correlations among all outcomes are recorded.

In a temporal star network, shown in Fig.~\ref{fig:scheme}(b), there are no entangled sources at all. Instead, $n$ particles are prepared independently in states $\rho_1,\dots,\rho_n$. At time $t_1$, outer node $i$ receives an input $x_i\in\{0,1\}$, measures particle $i$, and records an outcome $a_i=\pm1$. We write $A^i_{x_i}$ for the observable measured at node $i$. At a later time $t_2$, the central node performs one joint measurement on all $n$ particles and records a two-bit outcome $b=(b_0,b_1)$. We denote the parity of each bit by $B^{(j)}=(-1)^{b_j}$ with $j=0,1$. The link between outer node $i$ and the central node is thus the worldline of particle $i$, and the particle acts as a memory that carries information from $t_1$ to $t_2$.

To quantify the correlations we use the quantities introduced for star networks \cite{Branciard2012,Tavakoli2014},
\begin{align}
I_n&=\frac{1}{2^n}\sum_{\vec x}\avg{A^1_{x_1}\cdots A^n_{x_n}B^{(0)}},
\label{eq:I}\\
J_n&=\frac{1}{2^n}\sum_{\vec x}(-1)^{\sum_ix_i}\avg{A^1_{x_1}\cdots A^n_{x_n}B^{(1)}},
\label{eq:J}\\
\mathcal{S}_n&=|I_n|^{1/n}+|J_n|^{1/n}.
\label{eq:S}
\end{align}
Here $\vec x=(x_1,\dots,x_n)$ runs over all $2^n$ input strings, and $\avg{A^1_{x_1}\cdots A^n_{x_n}B^{(j)}}$ is the average, over many runs with inputs $\vec x$, of the product of all outer outcomes with the parity $B^{(j)}$. The quantity $I_n$ asks how well the first bit of the central node predicts the product of the outer outcomes, whatever the inputs. The quantity $J_n$ asks the same of the second bit, after flipping the sign whenever an odd number of inputs equals one. For $n=2$ these are the quantities used to test bilocality in entanglement swapping \cite{Branciard2012}, and we refer to this case as the bilocal network. Without further qualification, the bilocal network means its temporal version. The largest algebraic value of $\mathcal{S}_n$ is $2$, reached when both $|I_n|$ and $|J_n|$ equal one.

Unless stated otherwise, the central node has no input. It reads both bits from a single measurement, exactly as a Bell state measurement does in entanglement swapping. In Sec.~\ref{subsec:input} we compare this with a central node that may choose between two measurements.

\subsection{Assumptions}
\label{subsec:assumptions}

A certificate is only as strong as the assumptions behind it. Ours do not refer to how the measurements disturb the particles, but they do refer to the size of the memories, the independence of the devices, and the bias of the outcomes. We state them here once, and refer to them by their labels throughout. Together they make our scenario semi-device-independent, in the same sense as dimension witnesses with independent devices \cite{Gallego2010,Bowles2014,Bowles2015}.

(A1) Each particle is a system of known dimension $d$, either classical, with $d$ distinguishable states, or quantum, with a $d$-dimensional Hilbert space. In the results on pairing, every particle is a two-level system, that is, a classical bit or a qubit. Between $t_1$ and $t_2$, particle $i$ is the only system that carries information from outer node $i$ to the central node. The outer node acts only at $t_1$, and no record of its input or outcome reaches the central node through any other system, classical or quantum.

(A2) No two devices of the experiment share randomness. This applies to the preparations and outer nodes of different links, and also to the central node. Each device may use its own private randomness. In particular, the particles are prepared in a product state $\rho_1\otimes\cdots\otimes\rho_n$, so that they share neither classical correlations nor entanglement.

(A3) The bias $|\avg{A^i_x}|$ of every outer outcome is at most a known number $\epsilon$, which is estimated directly from the recorded outcomes. The ideal case is $\epsilon=0$, in which every outer outcome is equally likely to be $+1$ or $-1$.

Assumption (A2) cannot be dropped, as the following examples show. Suppose two classical bits share a random sign $r=\pm1$. Both outer nodes may then output $a_i=r$ and store their inputs $x_i$ in their bits. Each outcome is unbiased, yet the central node knows that $a_1a_2=1$ and learns both inputs, which gives $I_2=J_2=1$ and $\mathcal{S}_2=2$. Similarly, if an outer node shares a random sign $r$ with the central node, it may output $ra$ instead of $a$, while the central node multiplies its parities by $r$. This turns any biased strategy into an unbiased one with the same value of $\mathcal{S}_n$, and would defeat assumption (A3). Initial entanglement between the particles must be excluded for a related reason, even when every outcome is unbiased and uncorrelated with all others. Suppose two qubits start in the maximally entangled state $(\ket{00}+\ket{11})/\sqrt2$. Each outer node draws a fair random outcome $a_i$, writes it as a bit $u_i$ with $a_i=(-1)^{u_i}$, and applies $\sigma_x^{u_i}\sigma_z^{u_i\oplus x_i}$ to its qubit. As in dense coding \cite{Bennett1992}, the Bell state measurement of the central node then reveals the two parities $(-1)^{u_1\oplus u_2}=a_1a_2$ and $(-1)^{u_1\oplus u_2\oplus x_1\oplus x_2}=(-1)^{x_1+x_2}a_1a_2$. This gives $I_2=J_2=1$ and $\mathcal{S}_2=2$, although the outcomes $a_1$ and $a_2$ are unbiased and independent. The last part of (A1) is needed for the same reason. If an outer node could send its input to the central node through a second system, a classical bit storing a uniformly random outcome would together with that system act as a classical memory with four states. Such a memory holds both the input and the outcome, so the central node learns everything it needs and reaches $I_n=J_n=1$ and $\mathcal{S}_n=2$.

Under these assumptions we can say precisely what the certificates below certify. We call the memory of link $i$ classical if the states in which particle $i$ can leave outer node $i$, for all inputs and outcomes, are diagonal in one fixed basis, so that the particle could be replaced by a classical system with $d$ states. Otherwise we call it quantum. A certificate of a quantum memory therefore shows that, between $t_1$ and $t_2$, the particle held information in states that no classical memory of the same dimension can imitate. It concerns the particle that is stored and delivered to the central node, and not the channel that connects the particle before $t_1$ with the particle after it, which is the property verified by tests of quantum memory channels \cite{Rosset2018}. Indeed, an outer node may discard the particle it measures and store a freshly prepared one instead. Throughout this paper the word memory refers to this stored particle, and our certificates are dimension-bounded statements about it, as in prepare-and-measure tests with independent devices. Certifying in addition that the storage preserves an unknown quantum state requires trusted quantum inputs \cite{Rosset2018}, which we do not assume.

\subsection{Benchmarks}
\label{subsec:benchmarks}

With the scenario and assumptions fixed, we need yardsticks. A value of $\mathcal{S}_n$ is interesting only in comparison with what other kinds of links can produce, and we use three such benchmarks.

The first benchmark is macrorealism \cite{LeggettGarg1985,Brukner2004}. In a macrorealist description, each particle carries a hidden state $\lambda_i$ that fixes all of its later responses, and the measurement at $t_1$ reveals information without disturbing $\lambda_i$. Independent preparations make the hidden states independent of each other. The outcome of the central node is then a function of $\lambda_1,\dots,\lambda_n$ alone, which is formally an $n$-local model of a star network. The known bound for such models \cite{Branciard2012,Tavakoli2014} therefore applies and reads
\begin{align}
\mathcal{S}_n\le1 .
\label{eq:nlocal}
\end{align}
A noninvasive measurement cannot influence later statistics, so any dependence of the statistics at $t_2$ on the inputs at $t_1$ already refutes macrorealism. Inequality~\eqref{eq:nlocal} is informative only for data without such dependence.

The second benchmark drops the assumption of noninvasive measurement altogether and keeps only (A1) to (A3). Each particle is now a classical memory with $d$ states. Every measurement may change the memory arbitrarily, and the outer outcome may depend on the memory and on private randomness. This model cannot be blamed on clumsy measurements, and its only resource bound, the size of the memory, is a property of the device that can be justified independently. In this form a temporal link is a prepare-and-measure channel whose sender also produces an output, and a temporal star network is a prepare-and-measure network with independent senders and a single receiver without input. The hierarchy of memory bounds we derive in Sec.~\ref{subsec:classical} therefore parallels known results for prepare-and-measure networks \cite{Bowles2015}. The rank test of Sec.~\ref{subsec:rank} is likewise the network form of the determinant and matrix-rank witnesses of classical and quantum dimension with independent devices \cite{Gallego2010,Bowles2014,deVicente2017}. What is specific to the temporal setting, and derived in the following sections, is the role of the bias as a forward message, the equivalence with spacelike networks and its failure beyond qubits, the pairing theorem with its dependence on the joint measurement, and the bounds that tolerate biased outcomes, drift and leakage. None of these follows from the existing prepare-and-measure results, which do not involve an outcome at the sender and do not separate readouts with and without a choice of measurement.

The third benchmark is the spacelike star network of Fig.~\ref{fig:scheme}(a), in which every link provides the central node with a system of the same dimension as the traveling particle. If an outer node of a spacelike network measured its system and then forwarded it to the central node, its link would become temporal. The comparison we draw is therefore between links made of shared entanglement and links made of a traveling particle. Since a traveling particle can carry classical information, we also allow spacelike links to be assisted by classical messages from the outer nodes to the central node.

\subsection{Jordan structure of temporal correlations}
\label{subsec:jordan}

Before comparing the three kinds of links, we need a convenient description of the quantum correlations of a temporal network. The basic observation is that everything the central node can learn about the outcome and input of an outer node is encoded in a single operator per link.

Any evolution of the particles between $t_1$ and $t_2$, whether local or joint, can be absorbed into the measurement of the central node \cite{Fritz2010}. We therefore describe the central node by a positive operator valued measure (POVM) $\{M_b\}$, that is, a set of positive operators with $\sum_bM_b=\id$, and define its parity operators
\begin{align}
B^{(j)}=\sum_b(-1)^{b_j}M_b ,\qquad j=0,1 .
\label{eq:parity}
\end{align}
Outer node $i$ applies, for input $x$, a quantum instrument $\{\mathcal{E}^i_{a|x}\}_{a=\pm1}$. Each $\mathcal{E}^i_{a|x}$ is a completely positive map that takes the state of the particle before the measurement to the unnormalized state after it, given outcome $a$. The probability of $a$ is $\tr\mathcal{E}^i_{a|x}(\rho_i)$. We define the link operator
\begin{align}
F^i_x=\sum_{a=\pm1}a\,\mathcal{E}^i_{a|x}(\rho_i),
\label{eq:F}
\end{align}
which is the state left behind after outcome $+1$ minus the state left behind after outcome $-1$. Its trace is the bias of the outcome, $\tr F^i_x=\avg{A^i_x}$. The following lemma shows that these operators determine all correlators, and identifies them for projective measurements.

\begin{lemma}
The correlators of a temporal star network are
\begin{align}
\avg{A^1_{x_1}\cdots A^n_{x_n}B^{(j)}}=\tr\Big[B^{(j)}\bigotimes_{i=1}^nF^i_{x_i}\Big].
\label{eq:jordan}
\end{align}
If outer node $i$ measures an observable $A_x=\Pi^x_+-\Pi^x_-$ projectively, with projectors $\Pi^x_\pm$, and leaves the particle in the projected state (the L\"uders rule), then
\begin{align}
F^i_x=\tfrac12\{A_x,\rho_i\},
\label{eq:MH}
\end{align}
where $\{X,Y\}=XY+YX$ denotes the anticommutator.
\label{lem:jordan}
\end{lemma}

\begin{proof}
Fix the inputs $\vec x$. Outer node $i$ obtains the outcome $a_i$ and leaves its particle in the unnormalized state $\mathcal{E}^i_{a_i|x_i}(\rho_i)$, whose trace is the probability of $a_i$. The particles start in a product state and each outer node acts only on its own particle. The state that reaches the central node is therefore the product of these operators, and the central node obtains $b$ with the joint probability
\begin{align}
p(\vec a,b|\vec x)=\tr\Big[M_b\bigotimes_{i=1}^n\mathcal{E}^i_{a_i|x_i}(\rho_i)\Big].
\label{eq:prob}
\end{align}
The correlator in Eq.~\eqref{eq:jordan} is the average of the product $a_1\cdots a_n(-1)^{b_j}$. We multiply Eq.~\eqref{eq:prob} by this product and sum over all outcomes. The trace is linear, and a sum of tensor products over independent indices is the tensor product of the separate sums, so
\begin{align}
&\avg{A^1_{x_1}\cdots A^n_{x_n}B^{(j)}} \nonumber \\
&=\sum_{\vec a,b}a_1\cdots a_n(-1)^{b_j}\,p(\vec a,b|\vec x)\nonumber\\
&=\tr\Big[\Big(\sum_b(-1)^{b_j}M_b\Big)\times\bigotimes_{i=1}^n\Big(\sum_{a_i}a_i\,\mathcal{E}^i_{a_i|x_i}(\rho_i)\Big)\Big].
\label{eq:corrproof}
\end{align}
The first bracket is the parity operator $B^{(j)}$ of Eq.~\eqref{eq:parity}, and the $i$th factor of the tensor product is the link operator $F^i_{x_i}$ of Eq.~\eqref{eq:F}. This is Eq.~\eqref{eq:jordan}.

We now evaluate the link operator for a projective measurement. The outer node then leaves the particle in the projected state, and the instrument is
\begin{align}
\mathcal{E}_{a|x}(\rho)=\Pi^x_a\rho\,\Pi^x_a ,\qquad \Pi^x_a=\tfrac12\big(\id+aA_x\big).
\label{eq:luders}
\end{align}
The second expression follows from $\Pi^x_++\Pi^x_-=\id$ and $\Pi^x_+-\Pi^x_-=A_x$. Multiplying out the product of the two brackets gives four terms, and in the last of them $a^2=1$, so that
\begin{align}
\Pi^x_a\rho\,\Pi^x_a=\tfrac14\big(\rho+aA_x\rho+a\rho A_x+A_x\rho A_x\big).
\label{eq:expand}
\end{align}
Next we multiply by $a$ and sum over $a=\pm1$. The first and the last term of Eq.~\eqref{eq:expand} do not depend on $a$. After multiplication by $a$ they appear once with a plus sign and once with a minus sign, and they cancel. The two middle terms already carry a factor $a$. After multiplication they carry $a^2=1$, so each of them is counted twice. What remains is
\begin{align}
\sum_{a=\pm1}a\,\Pi^x_a\rho\,\Pi^x_a=\tfrac14\cdot2\big(A_x\rho+\rho A_x\big)=\tfrac12\{A_x,\rho\},
\label{eq:Lproof}
\end{align}
which is Eq.~\eqref{eq:MH}. This completes the proof.
\end{proof}

The symmetrized product $\tfrac12\{A_x,\rho\}$ is the Jordan product of the observable and the state. It can also be written as $\sum_aa\,{\rm Re}(\Pi^x_a\rho)$, with ${\rm Re}(X)=\tfrac12(X+X^\dagger)$, and the operator ${\rm Re}(\Pi^x_a\rho)$ is the Margenau-Hill operator of the outcome $a$ \cite{MargenauHill1961,Kirkwood1933,Dirac1945}, whose negativity is a standard signature of nonclassicality \cite{Chakrabarty2026KD,Chakrabarty2026MH}. Temporal network correlations are thus traces of the central parities with tensor products of Margenau-Hill operators, which is the network form of the anticommutator rule for single temporal links \cite{Fritz2010}.

For a qubit it helps to write the link operator explicitly. With $\rho=\tfrac12(\id+\vec r\cdot\vec\sigma)$, where $\vec\sigma$ is the vector of Pauli matrices and $\vec r$ the Bloch vector, and with $A_x=\vec a_x\cdot\vec\sigma$ for a unit vector $\vec a_x$, the identity $\{\vec a\cdot\vec\sigma,\vec r\cdot\vec\sigma\}=2(\vec a\cdot\vec r)\id$ gives
\begin{align}
F_x=\tfrac12\big[(\vec a_x\cdot\vec r)\,\id+\vec a_x\cdot\vec\sigma\big].
\label{eq:qubitF}
\end{align}
The Bloch part of the link operator is the full unit vector $\vec a_x$, whatever the state. The state enters only through the identity part, whose coefficient $\vec a_x\cdot\vec r$ is precisely the bias of the outcome.

It is useful to contrast this with a spacelike link. There, the outer node measures its share of a source state $\sigma$, and the corresponding operator on the share of the central node is $X_x=\tr_A[(A_x\otimes\id)\sigma]$, the operator steered by the outer measurement. Its two halves $\tfrac12(\rho_{\rm C}\pm X_x)$ are the unnormalized states of the central share conditioned on the outcomes $\pm1$, where $\rho_{\rm C}=\tr_A\sigma$ is the reduced state of that share. Both halves are positive, which gives
\begin{align}
-\rho_{\rm C}\le X_x\le\rho_{\rm C},
\label{eq:positivity}
\end{align}
with the same $\rho_{\rm C}$ for both inputs. For a qubit, two Jordan products with unit Bloch vectors along different directions and with nonzero identity parts cannot satisfy this constraint with one common $\rho_{\rm C}$. The additional freedom of temporal links is therefore carried entirely by the identity part, that is, by the bias. The next section shows what this freedom amounts to.

\section{Bias as forward communication}
\label{sec:bias}

The identity part found above has a simple physical meaning. When the bias of an outcome depends on the input, the particle reaching the central node carries information about that input. In this section we make this precise. We first derive a general bound in terms of the link operators, then use it to bound all temporal networks with projective measurements, and finally show that biased strategies cannot separate classical from quantum memories.

Let us split the link operators into their sums and differences,
\begin{align}
F^i_\pm=F^i_0\pm F^i_1 .
\label{eq:Fpm}
\end{align}
Inserting Eq.~\eqref{eq:jordan} into Eqs.~\eqref{eq:I} and \eqref{eq:J}, the sum over the input strings factorizes over the links. The sum over $x_i$ produces $F^i_+$ in $I_n$, and the signed sum produces $F^i_-$ in $J_n$. Hence
\begin{align}
I_n&=2^{-n}\tr\Big[B^{(0)}\bigotimes_iF^i_+\Big],
\label{eq:Ipm}\\
J_n&=2^{-n}\tr\Big[B^{(1)}\bigotimes_iF^i_-\Big].
\label{eq:Jpm}
\end{align}
These expressions suggest measuring the strength of each link by the trace norms $\alpha^i_\pm=\|F^i_\pm\|_1$, where $\|X\|_1$ is the sum of the absolute values of the eigenvalues of a Hermitian operator $X$. The same expressions hold for a spacelike star network with independent sources, with $F^i_\pm$ replaced by the steered operators $X^i_\pm=X^i_0\pm X^i_1$ of Sec.~\ref{subsec:jordan}, and so does the following lemma.

\begin{lemma}
For every temporal star network with independent links,
\begin{align}
\mathcal{S}_n\le\frac12\prod_{i=1}^n\big(\alpha^i_++\alpha^i_-\big)^{1/n}.
\label{eq:budget}
\end{align}
The bound also holds when the central node measures $B^{(0)}$ and $B^{(1)}$ in different runs.
\label{lem:budget}
\end{lemma}

\begin{proof}
We first bound $I_n$ and $J_n$ separately. Let $X$ be a Hermitian operator with eigenvalues $\lambda_k$ and orthonormal eigenvectors $\ket{e_k}$. The parity operator $B^{(j)}$ is a combination of positive operators with coefficients $\pm1$ that add up to the identity, so its expectation value in every normalized vector lies between $-1$ and $1$. Writing the trace in the eigenbasis of $X$, we find
\begin{align}
\big|\tr\big[B^{(j)}X\big]\big|&=\Big|\sum_k\lambda_k\bra{e_k}B^{(j)}\ket{e_k}\Big|\nonumber\\
&\le\sum_k|\lambda_k|=\|X\|_1 .
\label{eq:dual}
\end{align}
We apply this to the tensor products in Eqs.~\eqref{eq:Ipm} and \eqref{eq:Jpm}. The eigenvalues of a tensor product are all products of the eigenvalues of its factors, so the sum of their absolute values factorizes, and the trace norm of a tensor product is the product of the trace norms. This gives
\begin{align}
|I_n|\le2^{-n}\prod_i\alpha^i_+ ,\qquad|J_n|\le2^{-n}\prod_i\alpha^i_- .
\label{eq:IJnorm}
\end{align}
Taking the $n$th root of both bounds turns the factor $2^{-n}$ into $\tfrac12$, and adding them gives
\begin{align}
\mathcal{S}_n\le\frac12\Big[\prod_i(\alpha^i_+)^{1/n}+\prod_i(\alpha^i_-)^{1/n}\Big].
\label{eq:twoterms}
\end{align}

It remains to compare the bracket with the product of the budgets. Each link appears in both terms of the bracket, once through $\alpha^i_+$ and once through $\alpha^i_-$. If a budget $\Sigma_i=\alpha^i_++\alpha^i_-$ vanishes, then $F^i_+=F^i_-=0$, so $I_n=J_n=0$ and there is nothing to prove. Otherwise we write $\alpha^i_\pm=\Sigma_i\,z^i_\pm$ with $z^i_++z^i_-=1$, and the bracket becomes
\begin{align}
\prod_i\Sigma_i^{1/n}\,\Big[\prod_i(z^i_+)^{1/n}+\prod_i(z^i_-)^{1/n}\Big].
\label{eq:bracket}
\end{align}
The geometric mean of the $n$ numbers $z^i_+$ does not exceed their arithmetic mean, and the same holds for the numbers $z^i_-$. Using this for both products and then $z^i_++z^i_-=1$ for every link, we obtain
\begin{align}
\prod_i(z^i_+)^{1/n}+\prod_i(z^i_-)^{1/n}&\le\frac1n\sum_iz^i_++\frac1n\sum_iz^i_-\nonumber\\
&=\frac1n\sum_i\big(z^i_++z^i_-\big)=1 .
\label{eq:amgm}
\end{align}
The bracket of Eq.~\eqref{eq:twoterms} is therefore at most $\prod_i\Sigma_i^{1/n}$, which is Eq.~\eqref{eq:budget}. Finally, the argument bounds $I_n$ and $J_n$ one at a time and never uses that the two parities come from one measurement, so it holds equally when they are measured in different runs. This completes the proof.
\end{proof}

We call $\alpha^i_++\alpha^i_-$ the budget of link $i$. Every link operator is a difference of two positive operators whose traces add up to one, so $\|F^i_x\|_1\le1$, and no link has budget larger than $4$. For projective measurements the budget is limited by the algebra of the observables alone, which leads to the following network version of the temporal Tsirelson bound \cite{Fritz2010,Budroni2013}.

\begin{theorem}
If every outer node of a temporal star network performs a projective measurement and leaves its particle in the projected state, then, in any dimension and for any initial states, evolution and central measurement,
\begin{align}
\mathcal{S}_n\le\sqrt2 .
\label{eq:tsirelson}
\end{align}
\label{thm:tsirelson}
\end{theorem}

The proof is given in Appendix~\ref{app:proofTsirelson}. It computes exactly the trace norm of the Jordan product of a Hermitian operator with a pure state, and then uses only the fact that projective observables square to the identity. This limits the budget of every link to $2\sqrt2$, and Lemma~\ref{lem:budget} turns this into the bound $\sqrt2$.

The same steps bound spacelike star networks without communication. For a pure source state $\ket\Psi$ the steered operator of Sec.~\ref{subsec:jordan} is $X_\pm=\tr_A\big[\ket{u_\pm}\bra\Psi\big]$ with $\ket{u_\pm}=(O_\pm\otimes\id)\ket\Psi$. The partial trace does not increase the trace norm, so $\|X_\pm\|_1\le\|\ket{u_\pm}\bra\Psi\|_1=\|(O_\pm\otimes\id)\ket\Psi\|$. The remaining steps of the proof of Theorem~\ref{thm:tsirelson} in Appendix~\ref{app:proofTsirelson} then apply without change, mixed sources follow by convexity, and general measurements of the outer nodes are projective on a larger space by Naimark's theorem. A spacelike star network with arbitrary independent sources of any dimension therefore also obeys $\mathcal{S}_n\le\sqrt2$. This value was first found for qubit sources \cite{Tavakoli2014,Andreoli2017,Kundu2020}, and dimension-free derivations based on sum-of-squares decompositions exist for bilocal and star networks \cite{Munshi2022}. The argument above obtains it as a by-product of the trace-norm bound for temporal links.

Theorem~\ref{thm:tsirelson} concerns projective, minimally disturbing measurements. It is not a statement about what a particle of a given dimension can carry, because instruments that actively write information into the particle are not bound by the relation $A_x^2=\id$ of projective observables. An outer node that measures projectively and then prepares a new state, chosen according to its input and outcome, already realizes such an instrument. The following proposition shows how far such instruments go once biased outcomes are allowed, and compares them with spacelike links assisted by classical messages.

\begin{proposition}
When outer outcomes may be biased, the following values are reached. (i) Temporal links made of independent classical bits give $\mathcal{S}_n=2$. (ii) For odd $n$, maximally entangled spacelike qubit pairs on $n-1$ links, together with one classical bit sent by the remaining outer node, give $\mathcal{S}_n=2^{\frac12+\frac1{2n}}$. (iii) Temporal qubit links with projective measurements give $\mathcal{S}_n=\sqrt2$ for every $n$.
\label{prop:bias}
\end{proposition}

The three protocols are worked out in Appendix~\ref{app:proofBias}. In each of them the central node reads two commuting parities, and the values follow by evaluating the traces in Eqs.~\eqref{eq:Ipm} and \eqref{eq:Jpm} link by link.

\begin{figure}[t]
\centering
\includegraphics[width=0.9\columnwidth]{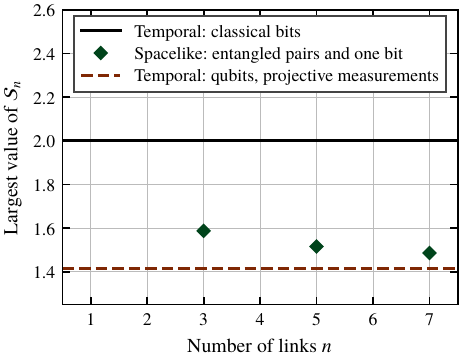}
\caption{\justifying\small Largest value of $\mathcal{S}_n$ as a function of the number of links $n$ when the outer outcomes may be biased. The solid black line and the dashed brown line are temporal networks. Independent classical bits (solid black line) reach the largest algebraic value $2$ by carrying their inputs forward [Proposition~\ref{prop:bias}(i)]. Temporal qubit links with projective measurements (dashed brown line) reach $\sqrt2$ for every $n$ [Proposition~\ref{prop:bias}(iii)] and never exceed it (Theorem~\ref{thm:tsirelson}). For odd $n$ they reach $\sqrt2$ only because the bias of one particle depends on its input, which acts as a message sent forward in time. The green diamonds are not a temporal network but a spacelike benchmark that receives the same kind of help. For odd $n$, maximally entangled pairs on $n-1$ links are combined with one classical bit that the remaining outer node sends to the central node [Proposition~\ref{prop:bias}(ii)]. They exceed $\sqrt2$, which is the largest value of every spacelike star network without communication. The gain of temporal links at odd $n$ is therefore a gain of communication.}
\label{fig:resources}
\end{figure}

Proposition~\ref{prop:bias} and Fig.~\ref{fig:resources} show that strongly biased statistics cannot distinguish classical from quantum memories, nor time from space. In protocol (iii) for odd $n$, the bias of particle $n$ depends on its input $x_n$. This changes the joint distribution of the other outer outcomes and the central outcome, so the data signal from $t_1$ to $t_2$, even though the outcome of the central node alone remains uniformly random. Temporal qubit links therefore reach the value $\sqrt2$ for odd $n$ only with the help of a signal sent forward in time. The value $\sqrt2$ is also the largest that any spacelike star network reaches without communication, as shown above. Once the spacelike links are allowed the same help, they do better. Spacelike maximally entangled pairs assisted by a single classical bit reach $2^{2/3}\approx1.587$ for $n=3$. Temporal links made of classical bits, which carry their inputs forward, reach $2$. Whatever temporal links gain from biased outcomes is therefore a gain of communication, not of time.

To isolate what time contributes beyond communication, the communication channel opened by the bias must be closed. The natural way to do this is to require unbiased outcomes, $p(a_i|x_i)=\tfrac12$. This condition is checked directly from the data, and it holds automatically for qubits prepared in the maximally mixed state and measured projectively. Its effect on the correlations is that the identity part of every link operator vanishes, since $\tr F^i_x=\avg{A^i_x}=0$. For a qubit measured projectively, unbiasedness is also equivalent to the absence of signaling in time. Averaged over the outcome, the particle leaves the outer node in the state $\tfrac12[\id+(\vec a_x\cdot\vec r)\,\vec a_x\cdot\vec\sigma]$. When $\vec a_0\neq\pm\vec a_1$, this state is the same for both inputs exactly when both coefficients $\vec a_x\cdot\vec r$ vanish, that is, when both outcomes are unbiased. For general instruments this equivalence fails. An outer node may output an unbiased outcome and still leave the particle, averaged over the outcome, in a state that depends on its input. Such residual signaling is allowed in all results below, because our bounds hold for arbitrary instruments, and it cannot raise $\mathcal{S}_n$ above them. Whether unbiased outcomes remove every channel through which $\mathcal{S}_n$ can profit from the input of an outer node depends on the dimension of the particles. The next two sections analyze this ideal case, and Sec.~\ref{sec:imperfect} allows small biases.

\section{Time equals space for unbiased qubit correlators}
\label{sec:equiv}

Without bias, the only feature that distinguished temporal from spacelike links in Sec.~\ref{subsec:jordan} is gone. We now ask whether anything temporal remains. For qubits the answer is that nothing does, as the following theorem shows by computing the full set of link operators in both settings.

\begin{theorem}
For qubit links with unbiased outer outcomes, the set of pairs $(F_0,F_1)$ produced by temporal links, with arbitrary initial states and instruments, equals the set produced by spacelike links made of a maximally entangled pair with arbitrary two-outcome measurements. Both sets consist of all pairs
\begin{align}
F_x=\tfrac12\,\vec m_x\cdot\vec\sigma,\qquad|\vec m_x|\le1 .
\label{eq:ball}
\end{align}
Consequently, temporal and spacelike qubit star networks produce identical correlators for every central measurement.
\label{thm:equiv}
\end{theorem}

The proof is given in Appendix~\ref{app:proofEquiv}. For a temporal link, every post-measurement operator of an unbiased qubit outcome is written in Bloch form, and their difference gives a vector in the unit ball. For a spacelike link, the operator steered by an arbitrary unbiased measurement on a maximally entangled pair is the transposed measurement operator, which fills the same ball.

Theorem~\ref{thm:equiv} is the network form of the correspondence between temporal correlations and maximally entangled states \cite{Brukner2004,Fritz2010,Fullwood2026}, and for a single link it agrees with the characterization of qubit temporal correlations in Ref.~\cite{Hoffmann2018}. The equivalence concerns the correlators of Eq.~\eqref{eq:jordan}, and hence every quantity built from them, such as $I_n$, $J_n$ and $\mathcal{S}_n$. It does not extend to the full distribution of outcomes. In a temporal link the outcome-averaged state $\sum_a\mathcal{E}_{a|x}(\rho)$ may depend on $x$, so the marginal distribution of the central node may depend on the inputs, which no spacelike link without communication allows.

For qubits, Theorem~\ref{thm:equiv} answers the last of our three questions in the negative. Once the communication carried by biases is removed, temporal qubit links give a network nothing that maximally entangled qubit links do not. This answer is specific to qubits. For larger particles a traceless link operator can still depend on the input. A classical trit, for instance, can output a fair random outcome, store it, and after the outcome $-1$ also record its input in the third state. Its outcomes are unbiased, yet it reaches $\mathcal{S}_n=3/2$ (Appendix~\ref{app:strategies}), above the value $\sqrt2$ that bounds every spacelike star network without communication. For such particles an unbiased outcome no longer prevents the stored particle from carrying information about the input. Beyond qubits, unbiasedness alone therefore does not isolate what time contributes, and we restrict the comparison with space to qubits.

Theorem~\ref{thm:equiv} also connects temporal networks with prepare-and-measure networks. With unbiased outcomes, an outer node that ignores the incoming particle, draws its outcome at random and prepares a fresh particle realizes every link operator that a temporal qubit link can produce. Operationally, an unbiased temporal star network is thus a prepare-and-measure network whose senders announce a random outcome, and general tools for such networks \cite{Wang2019} apply to it. A related comparison, between a central node that relays its particles to later measurements and one that does not, is discussed in Appendix~\ref{app:relay}. It shows that relaying, rather than time itself, is what lets a node be strongly correlated with both its past and its future.

The operational content of a temporal network therefore does not lie in a contrast with space. It lies in what the correlations reveal about the particles that carried the information, namely the memories. This is the subject of the next section.

\section{Certifying quantum memories}
\label{sec:memory}

Having removed communication from the picture, we now ask what the value of $\mathcal{S}_n$ tells us about the memories, classical or quantum in the sense defined in Sec.~\ref{subsec:assumptions}. From here on every network is temporal, and the memories are the particles stored between $t_1$ and $t_2$. Spacelike links appear only where we compare with them explicitly. We first bound classical memories of any size, then compare classical bits with qubits link by link, and show how the answer depends on whether the central node has a choice of measurement. We then include noisy links, and finally show that the full statistics, beyond the value of $\mathcal{S}_n$, count two-level quantum memories exactly.

\subsection{Classical memories of every size}
\label{subsec:classical}

The simplest question is how large $\mathcal{S}_n$ can be when every particle is a classical memory with $d$ states. A classical memory cannot hold superpositions, so its link operators are diagonal in a fixed basis. This restricts the budget of each link, and Lemma~\ref{lem:budget} turns this restriction into a bound.

\begin{theorem}
Assume (A1) and (A2), and let every outer outcome be unbiased. If each particle is a classical memory with $d\ge2$ states, then
\begin{align}
\mathcal{S}_n\le\min\{d/2,\,2\},
\label{eq:memory}
\end{align}
and the bound is reached for every $n$.
\label{thm:memory}
\end{theorem}

The proof, given in Appendix~\ref{app:proofMemory}, uses that the link operators of a classical memory are diagonal. Unbiasedness limits each diagonal entry to $\tfrac12$ in absolute value and the sum of their absolute values to one, which bounds the budget of each link by $\min\{d,4\}$.

For qubits, Theorem~\ref{thm:equiv} gives $F_x=\tfrac12\vec m_x\cdot\vec\sigma$ with $|\vec m_x|\le1$, so the budget is $|\vec m_0+\vec m_1|+|\vec m_0-\vec m_1|$. The sum and the difference of two vectors in the unit ball satisfy $|\vec m_0+\vec m_1|^2+|\vec m_0-\vec m_1|^2\le4$, so the budget is at most $2\sqrt2$, and Lemma~\ref{lem:budget} gives $\mathcal{S}_n\le\sqrt2$ for unbiased qubit links.

In the bilocal network this value is reached by a Bell state measurement [Proposition~\ref{prop:bias}(iii)]. The resulting hierarchy for $n=2$ is shown in Fig.~\ref{fig:memory}(a). A classical bit gives $1$, a qubit $\sqrt2$, a classical trit $3/2$, and a classical memory with four states the largest value $2$. For a qutrit, the best protocol we found reaches $1.527$, above the classical trit, while the budget bound limits qutrits to $(1+\sqrt5)/2\approx1.618$ (Appendix~\ref{app:numerics}). This qutrit window is the one case of Fig.~\ref{fig:memory}(a) in which the largest value is not known exactly. For two-level particles, a value $\mathcal{S}_2>1$ with unbiased outcomes excludes two classical bits, so at least one memory is quantum. The next subsection shows that in fact both are.

\subsection{The star witness sees quantum memories in pairs}
\label{subsec:pairing}

Suppose now that every particle is a two-level system, either a qubit or a classical bit, and that we wish to know how many of them are quantum. A qubit link has budget at most $2\sqrt2$ and a bit at most $2$, so Lemma~\ref{lem:budget} gives $\mathcal{S}_n\le2^{k/(2n)}$ for $k$ qubits and $n-k$ bits. This bound, however, ignores a constraint on the central node. Its two parities must be read from a single measurement, and therefore must commute. A sharp qubit link contributes to $I_n$ and $J_n$ along two orthogonal Bloch directions, and orthogonal Pauli operators anticommute. When the number of qubits is odd, the two operators that the central node would need to read anticommute as a whole, and no single measurement can read both. We will show that this costs exactly one qubit.

To make this argument rigorous, we first need to know that the best qubit links are sharp, meaning that both vectors $\vec m_0$ and $\vec m_1$ in Eq.~\eqref{eq:ball} are unit vectors. The following lemma shows that no generality is lost in assuming this.

\begin{lemma}
Fix the central measurement and all links except one unbiased qubit link. The maximum of $\mathcal{S}_n$ over the link operators~\eqref{eq:ball} of this link is attained with $|\vec m_0|=|\vec m_1|=1$.
\label{lem:sharp}
\end{lemma}

The proof is given in Appendix~\ref{app:proofSharp}. It uses that $I_n$ and $J_n$ depend linearly on the vectors $\vec m_0$ and $\vec m_1$, so that the optimum is found on the boundary of the unit ball.

With sharp links at hand, we can turn the anticommutation argument into a bound. The theorem below is the central result about the star witness $\mathcal{S}_n$.

\begin{theorem}
Assume (A1) and (A2), let every outer outcome be unbiased, and let the central node have no input. If $k$ links are qubits, with arbitrary initial states and instruments, and the remaining $n-k$ links are classical bits, then
\begin{align}
\mathcal{S}_n\le2^{\lfloor k/2\rfloor/n},
\label{eq:pairing}
\end{align}
where $\lfloor k/2\rfloor$ is the largest integer not exceeding $k/2$. The bound is reached for every $n$ and $k$.
\label{thm:pairing}
\end{theorem}

The proof is given in Appendix~\ref{app:proofPairing}. After all qubit links are made sharp with Lemma~\ref{lem:sharp}, the link operators of the whole network are collected into two tensor products of Pauli operators, one for $I_n$ and one for $J_n$. These two strings anticommute when $k$ is odd, and a single measurement cannot be aligned with both of them.

Theorem~\ref{thm:pairing} leads directly to a certificate for the number of quantum memories in a network. Let $r$ be a positive integer. If fewer than $2r$ memories are quantum, then $\lfloor k/2\rfloor\le r-1$, and Eq.~\eqref{eq:pairing} bounds $\mathcal{S}_n$ by $2^{(r-1)/n}$. Observing a larger value therefore rules out this possibility.

\begin{corollary}
Assume (A1) and (A2), let every outer outcome be unbiased, and let the central node have no input. An observed value
\begin{align}
\mathcal{S}_n>2^{(r-1)/n}
\label{eq:certify}
\end{align}
certifies that at least $2r$ memories are quantum. In particular, any value $\mathcal{S}_2>1$ certifies that both memories of the bilocal network are quantum.
\label{cor:certify}
\end{corollary}

The meaning of the pairing theorem is simple. A qubit enters the network through two orthogonal, and hence anticommuting, Bloch directions, one for each parity, whereas a classical bit offers only one. A second qubit restores commutation, since two anticommuting factors together commute, and quantum memories therefore become visible to $\mathcal{S}_n$ only in pairs. Through the value of $\mathcal{S}_n$, a single qubit among classical bits cannot be distinguished from a bit, and in a network with an odd number of qubits one of them always remains hidden. This is a property of the star witness, which compresses the data into two parity correlators, and not of the data themselves. Section~\ref{subsec:rank} shows that the full statistics count the qubits exactly.

The pairing theorem also applies to networks made only of qubits. In particular, $n$ temporal or maximally entangled qubit links with odd $n$ obey $\mathcal{S}_n\le2^{\frac12-\frac1{2n}}$, the same value as $n-1$ qubits and one bit. This is below the value $\sqrt2$ that temporal qubit links reach for every $n$ when their outcomes may be biased (Fig.~\ref{fig:resources}), which confirms that the gain found in Sec.~\ref{sec:bias} came from communication. Figure~\ref{fig:memory}(b) shows the staircase of Eq.~\eqref{eq:pairing} for $n=3$ and $n=4$, together with numerical optima over arbitrary qubit instruments and central measurements, which agree with it (Appendix~\ref{app:numerics}).

\subsection{A central node with a choice of measurement}
\label{subsec:input}

The proof of Theorem~\ref{thm:pairing} used one property of the central node in an essential way, namely that both parities come from the same measurement. This suggests that the pairing is a property of the readout rather than of quantum memory as such. To test this, suppose that the central node receives an input $y\in\{0,1\}$. It measures $B^{(0)}$ when $y=0$ and $B^{(1)}$ when $y=1$, and $I_n$ and $J_n$ are evaluated on the corresponding runs. The two parities no longer need to commute, and the anticommutation argument no longer applies.

\begin{proposition}
Assume (A1) and (A2), let every outer outcome be unbiased, and let the central node have an input as described above. If $k$ links are qubits and $n-k$ links are classical bits, then
\begin{align}
\mathcal{S}_n\le2^{k/(2n)},
\label{eq:input}
\end{align}
and the bound is reached for every $k$. In particular, an observed value $\mathcal{S}_n>2^{(k-1)/(2n)}$ certifies that at least $k$ memories are quantum.
\label{prop:input}
\end{proposition}

\begin{proof}
Lemma~\ref{lem:budget} holds when the two parities are measured in different runs. With budget at most $2\sqrt2$ for each of the $k$ qubits and at most $2$ for each of the $n-k$ bits, it gives
\begin{align}
\mathcal{S}_n\le\tfrac12\big[(2\sqrt2)^k\,2^{n-k}\big]^{1/n}=\tfrac12\cdot2^{\frac{k}{2n}+1}=2^{k/(2n)} .
\label{eq:inputproof}
\end{align}
To reach this value, every qubit link starts in the maximally mixed state and uses the measurements of Proposition~\ref{prop:bias}(iii), which by Eqs.~\eqref{eq:Fplusqubit} and \eqref{eq:Fminusqubit} give $F_+=\sigma_z/\sqrt2$ and $F_-=\sigma_x/\sqrt2$. Every bit link uses the strategy of Appendix~\ref{app:strategies}, which gives $F_\pm=\tfrac12\sigma_z$. The central node measures
\begin{align}
B^{(0)}=\sigma_z^{\otimes k}\otimes\sigma_z^{\otimes(n-k)}\quad\text{if }y=0,\nonumber\\
B^{(1)}=\sigma_x^{\otimes k}\otimes\sigma_z^{\otimes(n-k)}\quad\text{if }y=1.
\label{eq:inputB}
\end{align}
These two observables are measured in different runs, so they need not commute. Each qubit contributes the factor $\tr[\sigma_z\sigma_z]/\sqrt2=\sqrt2$ to $I_n$ and the same factor to $J_n$, and each bit contributes $\tr[\sigma_z\sigma_z]/2=1$. Hence $I_n=J_n=2^{-n}(\sqrt2)^k=2^{k/2-n}$, and $\mathcal{S}_n=2\cdot2^{k/(2n)-1}=2^{k/(2n)}$. Finally, $k-1$ qubits give at most $2^{(k-1)/(2n)}$, so a larger observed value requires at least $k$ quantum memories. This completes the proof.
\end{proof}

\begin{figure*}[t]
\centering
\includegraphics[width=0.85\textwidth,height=0.4\textheight,keepaspectratio]{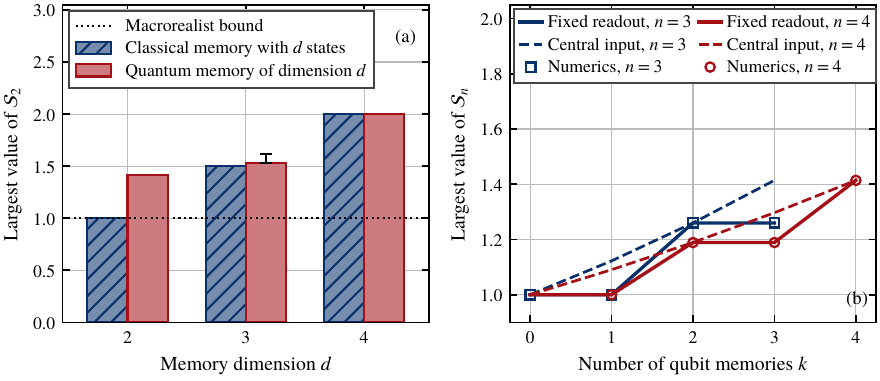}
\caption{\justifying\small Certifying quantum memories with unbiased outcomes. (a) Largest value of $\mathcal{S}_2$ in the temporal bilocal network for classical memories with $d$ states (blue hatched bars) and quantum memories of dimension $d$ (red bars), from Theorem~\ref{thm:memory} and Sec.~\ref{subsec:classical}. The black error bar marks the numerical window between $1.527$ and $(1+\sqrt5)/2$ for qutrits, and the dotted black line is the macrorealist bound. (b) Largest value of $\mathcal{S}_n$ for $k$ qubit memories and $n-k$ classical bits. Solid lines show the pairing bound~\eqref{eq:pairing} for a fixed central measurement, and dashed lines the bound~\eqref{eq:input} for a central node with a choice of measurement, in blue for $n=3$ and in red for $n=4$. Open blue squares ($n=3$) and open red circles ($n=4$) are numerical optima over arbitrary qubit instruments and fixed central measurements. At $k=n$ the solid lines give the values of $n$ unbiased qubit links, temporal or maximally entangled spacelike, which for odd $n$ lie below the value $\sqrt2$ that biased temporal links reach (Fig.~\ref{fig:resources}).}
\label{fig:memory}
\end{figure*}

A single qubit among classical bits now gives $2^{1/(2n)}>1$, for instance $\sqrt2$ for $n=1$ and $2^{1/4}\approx1.19$ for one qubit and one bit. These values are shown by the dashed lines in Fig.~\ref{fig:memory}(b) and agree with our numerical optimization. The choice of readout thus sets the resolution of the star witness. A fixed joint measurement, such as the one performed by a repeater station or a Bell state analyzer, certifies quantum memories in pairs. A central node with a choice of measurement resolves them one by one, at the price of an additional setting.

\subsection{Noisy links}
\label{subsec:noise}

The certificates found so far assume ideal links. In a real device the particles also decohere while they are stored, and the outer measurements may be unsharp. Both effects enter the correlations through a single factor, and we now compute how they lower the values reached above.

Suppose that each particle undergoes depolarizing noise with visibility $v$ between $t_1$ and $t_2$,
\begin{align}
\mathcal{D}_v(\rho)=v\rho+(1-v)\tr(\rho)\,\tfrac12\id .
\label{eq:depol}
\end{align}
This map leaves the identity unchanged, since $v\id+(1-v)\cdot2\cdot\tfrac12\id=\id$, and it multiplies every Pauli matrix by $v$, since the Pauli matrices are traceless. It acts on each post-measurement state, and therefore on the link operator, so an unbiased qubit link operator $\tfrac12\vec m_x\cdot\vec\sigma$ becomes $\tfrac12v\,\vec m_x\cdot\vec\sigma$.

Suppose further that each outer node performs an unsharp measurement with effects
\begin{align}
E_\pm=\tfrac12\big(\id\pm\eta A\big),
\label{eq:unsharpeffects}
\end{align}
where $A^2=\id$ and $0\le\eta\le1$ is the sharpness, implemented by the instrument $\rho\mapsto\sqrt{E_\pm}\rho\sqrt{E_\pm}$. Because $A^2=\id$, the square root has the same form as the effect itself. Squaring $\alpha\id\pm\beta A$ gives $(\alpha^2+\beta^2)\id\pm2\alpha\beta A$, and this equals $E_\pm$ when
\begin{align}
\alpha^2+\beta^2=\tfrac12 ,\qquad 2\alpha\beta=\tfrac\eta2 .
\label{eq:alphabeta}
\end{align}
These equations have nonnegative solutions, $\alpha\pm\beta=\sqrt{(1\pm\eta)/2}$, so $\sqrt{E_\pm}=\alpha\id\pm\beta A$. Multiplying out the two products in the link operator, the terms proportional to $\alpha^2$ and to $\beta^2$ are the same for both outcomes and cancel in the difference, while the terms proportional to $\alpha\beta$ have opposite signs and add up. This leaves
\begin{align}
F_x&=(\alpha\id+\beta A)\rho(\alpha\id+\beta A)-(\alpha\id-\beta A)\rho(\alpha\id-\beta A)\nonumber\\
&=2\alpha\beta\,\{A,\rho\}=\tfrac\eta2\{A,\rho\}.
\label{eq:unsharp}
\end{align}
Unsharpness therefore multiplies the Jordan product by $\eta$. Consider now a star of $n$ qubit links with even $n$, maximally mixed initial states and common visibility $v$ and sharpness $\eta$, and use the protocol of Proposition~\ref{prop:bias}(iii). With $\rho=\tfrac12\id$ the Jordan product is $\tfrac12A_x$, so the operators of Eqs.~\eqref{eq:Fplusqubit} and \eqref{eq:Fminusqubit} become $F_+=v\eta\,\sigma_z/\sqrt2$ and $F_-=v\eta\,\sigma_x/\sqrt2$. Each link now contributes the factor $\sqrt2\,v\eta$ to the traces, so that $I_n=J_n=2^{-n}(\sqrt2\,v\eta)^n$ and
\begin{align}
\mathcal{S}_n=\sqrt2\,v\eta .
\label{eq:robust}
\end{align}
For larger stars with unbiased outcomes, Corollary~\ref{cor:certify} certifies all $n$ memories when $v\eta>2^{-1/n}$. Larger stars thus certify more memories, but they demand cleaner links.

\subsection{The full statistics count quantum memories}
\label{subsec:rank}

The quantity $\mathcal{S}_n$ keeps only two parity correlators of the data. The pairing theorem shows what is lost in this compression, and we now ask what the full distribution $p(\vec a,b|\vec x)$, recorded with one fixed joint measurement, can say about single memories. To answer this, we fix a link $i$ and arrange the data in a matrix $P^{(i)}$ whose rows are labelled by the input and outcome $(x_i,a_i)$ of outer node $i$, and whose columns are labelled by all other inputs and outcomes together with the outcome $b$ of the central node,
\begin{align}
P^{(i)}_{(x_i,a_i),(\vec x_{\bar i},\vec a_{\bar i},b)}=p(\vec a,b|\vec x).
\label{eq:datamatrix}
\end{align}
Here $\vec x_{\bar i}$ and $\vec a_{\bar i}$ collect the inputs and outcomes of all outer nodes except $i$. The rank of this matrix counts the independent ways in which link $i$ influences the rest of the network. For a single prepare-and-measure link without shared randomness, the rank of the data is known to be at most $d$ for a classical system with $d$ states and at most $d^2$ for a quantum one \cite{deVicente2017}, in line with the fact that a $d$-level quantum system stores no more classical information than a $d$-state classical one \cite{FrenkelWeiner2015}. Dimension witnesses for independent devices of this kind have been tested with photons and on superconducting qubits \cite{Sun2020,Bialecki2024,Rybotycki2025}. The following theorem states the bound for a link of a network, and adds a converse for two-level memories.

\begin{theorem}
Assume (A1) and (A2), and fix the measurement of the central node. (i) If link $i$ is a classical memory with $d$ states, then ${\rm rank}\,P^{(i)}\le d$. If it is a quantum memory of dimension $d$, then ${\rm rank}\,P^{(i)}\le d^2$. (ii) Conversely, if ${\rm rank}\,P^{(i)}\le2$, the data are reproduced exactly by a model that obeys (A1) and (A2), in which link $i$ is a classical bit and all other links are unchanged. Both statements hold for arbitrary biases.
\label{thm:rank}
\end{theorem}

The proof is given in Appendix~\ref{app:proofRank}. For part (i), everything that the rest of the network learns about $(x_i,a_i)$ passes through one of the $d$ memory states, or through the $d^2$ elements of an operator basis, so the matrix is a sum of that many products of a row factor and a column factor. For part (ii), the rows of a matrix of rank two, divided by the probability of $a_i$, lie on a line segment whose two endpoints are themselves rows of the matrix. The classical bit records which endpoint to use, and the central node prepares the corresponding state of particle $i$ before its measurement. Part (ii) is a physical form of the fact that a nonnegative matrix of rank at most two can be written as a sum of as many nonnegative matrices of rank one \cite{CohenRothblum1993}.

Replacing one link by a bit leaves the data unchanged, so part (ii) can be applied to one link after another. Together with part (i) this answers the question of how many quantum memories the data certify.

\begin{corollary}
Assume (A1) and (A2), and let every memory be a two-level system. The smallest number of qubits among the $n$ links that reproduces the data equals the number of links whose matrix $P^{(i)}$ has rank larger than two.
\label{cor:count}
\end{corollary}

The count is exact only for two-level memories. With two inputs and two outcomes the matrix $P^{(i)}$ has four rows, so its rank never exceeds four. Since $d^2\ge4$ for every $d\ge2$, the quantum bound is never violated, and the rank alone cannot exclude classical memories with four or more states. Larger memories would require more inputs, and for $d\ge3$ a rank of at most $d$ need not imply a classical model with $d$ states.

For the bilocal network, the protocol of Proposition~\ref{prop:bias}(iii) shows that the full statistics see both qubits through noisy links. Consider the bilocal network with maximally mixed qubits, the measurements of that protocol, a Bell state measurement, and the visibility $v$ and sharpness $\eta$ of Sec.~\ref{subsec:noise}. The operators left after the four pairs $(x,a)$ are $\tfrac14(\id+v\eta\,a\,\vec a_x\cdot\vec\sigma)$, and they span the three-dimensional space of operators generated by $\id$, $\sigma_z$ and $\sigma_x$. A direct computation gives the singular values
\begin{align}
\tfrac12,\qquad\tfrac14(v\eta)^2,\qquad\tfrac14(v\eta)^2,\qquad0
\label{eq:singular}
\end{align}
for the matrix of either link. The rank is three for every $v\eta>0$, so both memories are certified at any nonzero visibility, whereas $\mathcal{S}_2=\sqrt2\,v\eta$ of Eq.~\eqref{eq:robust} certifies them only above $v\eta=1/\sqrt2$. Larger stars admit an equally explicit measurement. The central node privately picks one of the $n(n-1)/2$ pairs of particles uniformly at random, performs a Bell state measurement on this pair, and reports only its outcome $b$. With the same outer measurements, we find numerically that the matrix of every link has rank three for $n=3$ and $n=4$, at $v\eta=1$ and at $v\eta=0.3$, with third singular value $(v\eta)^2/(2n\sqrt{n-1})$. For $n=3$ this includes the qubit that the pairing theorem hides from $\mathcal{S}_3$.

Not every fixed measurement reveals every qubit. For three qubits read through the parities $\sigma_z^{\otimes3}$ and $\sigma_x\otimes\sigma_x\otimes\id$, the third link has rank two even with unbiased outcomes, and two qubits whose fully biased outcomes leave them in $\ket0$ or $\ket+$ give rank two. By part (ii) such data can be reproduced with a bit in place of that qubit. The rank test never certifies a qubit that is not there, at any bias, but whether it reveals a qubit depends on the measurement.

The two certificates therefore answer different questions. The quantity $\mathcal{S}_n$ is the standard witness of star networks, and the pairing theorem gives its exact resolution. The rank test uses all the data, and for two-level memories it counts the quantum memories exactly. Its proof needs (A1) and (A2) but not (A3), so it is valid for any bias. It is, however, as sensitive to shared randomness as $\mathcal{S}_n$, since a classical bit that shares a random variable with $m$ values with the rest of the network can produce rank $2m$. Section~\ref{sec:imperfect} bounds both certificates for finite statistics, drift and leakage.

\section{Biased outcomes, finite statistics, drift and leakage}
\label{sec:imperfect}

The certificates of the previous section assume exactly unbiased outcomes. As there, every network in this section is temporal. In any experiment, however, the outcomes are only approximately unbiased, and Proposition~\ref{prop:bias}(i) shows that biased classical bits can reach the largest value $2$. The classical bounds must therefore grow with the bias, and a certificate is useful only if we know exactly how they grow. In this section we first derive tight bounds under assumption (A3), for networks of classical bits and for the bilocal network with one memory of unknown nature. We then account for finite statistics, for devices that drift from run to run, and for memories that leak out of their two levels.

\subsection{Bounds for biased outcomes}
\label{subsec:biasbounds}

We begin with networks made entirely of classical bits.

\begin{theorem}
Assume (A1) to (A3), so that every outer outcome has bias $|\avg{A^i_x}|=|p(a_i=1|x_i)-p(a_i=-1|x_i)|$ at most $\epsilon$ for both inputs. A star network of $n$ classical bits obeys
\begin{align}
\mathcal{S}_n\le1+\epsilon ,
\label{eq:biasbits}
\end{align}
and the bound is reached for every $n$.
\label{thm:biasbits}
\end{theorem}

The proof is given in Appendix~\ref{app:proofBiasbits}. It repeats the argument of Theorem~\ref{thm:memory}, except that the diagonal entries of each link operator now add up to the bias instead of zero, which raises the budget of each bit by at most $2\epsilon$.

Theorem~\ref{thm:biasbits} already provides a certificate that tolerates bias. If every memory is a two-level system, then $\mathcal{S}_n>1+\epsilon$ proves that at least one of them is quantum. For the bilocal network we can say more and recover the pairing rule in the presence of bias.

\begin{theorem}
Assume (A1) and (A2), and let the bilocal network contain one classical bit with bias at most $\epsilon_2$ and one arbitrary two-level memory, classical or quantum, with bias at most $\epsilon_1$. Then
\begin{align}
\mathcal{S}_2\le\sqrt{(1+\epsilon_1)(1+\epsilon_2)},
\label{eq:bilocal}
\end{align}
and for $\epsilon_1=\epsilon_2$ the bound is reached.
\label{thm:bilocal}
\end{theorem}

The proof is given in Appendix~\ref{app:proofBilocal}. It conditions on the state of the classical bit, which reduces the problem to the other memory alone, and then bounds the contributions of the two memories separately.

For $\epsilon_1=\epsilon_2=0$, Theorem~\ref{thm:bilocal} gives a short independent proof that a qubit and a classical bit cannot exceed the classical value $1$, which is the bilocal case of the pairing theorem. Its main use, however, is the following certificate, which needs only the largest observed bias.

\begin{corollary}
Assume (A1) to (A3). In the bilocal network, an observed value
\begin{align}
\mathcal{S}_2>1+\epsilon
\label{eq:biascert}
\end{align}
certifies that both memories are quantum.
\label{cor:bias}
\end{corollary}

Indeed, if either memory were a classical bit, Theorem~\ref{thm:bilocal} with $\epsilon_1,\epsilon_2\le\epsilon$ would give $\mathcal{S}_2\le1+\epsilon$. Figure~\ref{fig:bias}(a) shows this bound together with the values reached numerically. Two qubits with biases up to $\epsilon$ reach $\max\{\sqrt2,1+\epsilon\}$ in our optimization, so the certificate is available whenever $\epsilon<\sqrt2-1\approx0.41$.

Noise lowers the observed value, and combining Eq.~\eqref{eq:robust} with Corollary~\ref{cor:bias} shows that the bilocal network certifies both memories as soon as
\begin{align}
v\eta>\frac{1+\epsilon}{\sqrt2}.
\label{eq:robustcert}
\end{align}
For $\epsilon=0$ this threshold requires $v\eta>0.707$, and a bias of one percent raises it only to $v\eta>0.714$.

\subsection{Finite statistics}
\label{subsec:finite}

In an experiment both $\epsilon$ and $\mathcal{S}_2$ are estimated from a finite number $N$ of runs, and the certificate must account for statistical fluctuations. Suppose that the runs are independent and that every input is drawn uniformly at random. Then $I_2$ is the mean of the variable $a_1a_2(-1)^{b_0}$, $J_2$ is the mean of $(-1)^{x_1+x_2}a_1a_2(-1)^{b_1}$, and the bias $\avg{A^i_x}$ is the mean of the variable that equals $2a_i$ on runs with $x_i=x$ and zero on all other runs. All of these variables are bounded, and Hoeffding's inequality \cite{Hoeffding1963} bounds the probability that any of their sample means $\hat I_2$, $\hat J_2$ and $\hat t^{\,i}_x$ deviates from its average over the runs. A union bound over these six means shows that, with probability at least $1-\gamma$,
\begin{align}
\mathcal{S}_2&\ge\sqrt{|\hat I_2|-\delta}+\sqrt{|\hat J_2|-\delta},
\label{eq:Slow}\\
\epsilon&\le\hat\epsilon+2\delta,\qquad\delta=\sqrt{\frac{2}{N}\ln\frac{12}{\gamma}},
\label{eq:epsup}
\end{align}
where $\hat\epsilon=\max_{i,x}|\hat t^{\,i}_x|$ is the largest observed bias. Corollary~\ref{cor:bias} therefore certifies both memories at confidence level $1-\gamma$ whenever the right side of Eq.~\eqref{eq:Slow} exceeds $1+\hat\epsilon+2\delta$. The runs need not be identically distributed. If the devices change their strategy from run to run, however, the run number acts as randomness shared by all devices, which (A2) forbids, and Sec.~\ref{subsec:drift} bounds this effect.

The rank test of Theorem~\ref{thm:rank} has a finite-statistics version as well. Let $\hat P$ be the matrix of relative frequencies, where the block of each input string $\vec x$ is estimated from the $N_{\vec x}$ runs with these inputs, and let $P$ be the corresponding matrix of probabilities averaged over the runs. By Weyl's inequality \cite{Bhatia1997}, the singular values of a matrix move by at most the operator norm of a perturbation, which is at most its Frobenius norm. If $P$ has rank two, the third singular value $\hat\sigma_3$ of $\hat P$ is therefore at most $\|\hat P-P\|_F$. In Appendix~\ref{app:proofFinite} we use the method of bounded differences \cite{McDiarmid1989} to show that, with probability at least $1-\gamma$,
\begin{align}
\|\hat P-P\|_F\le\Delta=\Big[\sum_{\vec x}\frac{\big(1+\sqrt{\ln(2^n/\gamma)}\big)^2}{N_{\vec x}}\Big]^{1/2}.
\label{eq:Delta}
\end{align}
If the devices follow one fixed strategy in every run and the memories do not leak, an observed value $\hat\sigma_3>\Delta$ thus certifies at confidence level $1-\gamma$ that link $i$ is not a classical bit. The matrices of all links contain the same entries, so the same event bounds all of them at once. Section~\ref{subsec:drift} gives the condition that replaces this one for drifting or leaking devices.

\begin{figure*}[t]
\centering
\includegraphics[width=0.85\textwidth,height=0.4\textheight,keepaspectratio]{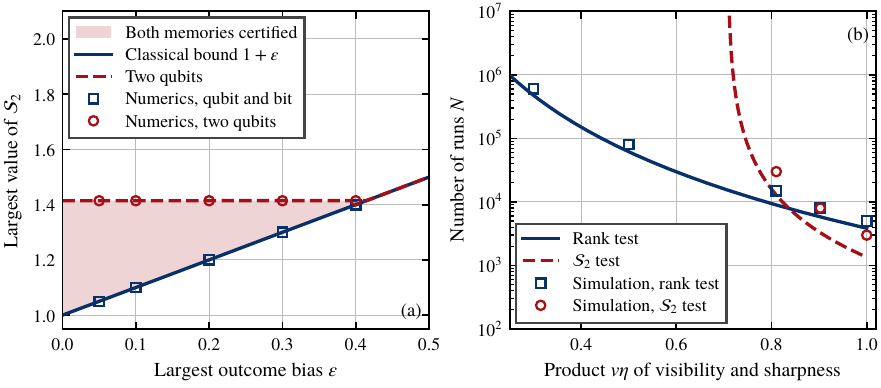}
\caption{\justifying\small Certifying quantum memories with biased outcomes in the temporal bilocal network. (a) Largest value of $\mathcal{S}_2$ as a function of the largest outcome bias $\epsilon$. The solid blue line is the bound $1+\epsilon$ for a classical bit together with any two-level memory (Theorem~\ref{thm:bilocal}), and open blue squares are numerical optima for a qubit and a bit. The dashed red line and open red circles show two qubits. In the light red region both memories are certified (Corollary~\ref{cor:bias}). (b) Number of runs $N$ needed to certify both memories at confidence level $1-10^{-3}$, as a function of the product $v\eta$ of link visibility and measurement sharpness, for unbiased outcomes. The solid blue line is the rank test and the dashed red line the test based on $\mathcal{S}_2$, both evaluated with all estimates equal to their expected values. The dashed red line diverges at $v\eta=1/\sqrt2$. Open blue squares (rank test) and open red circles ($\mathcal{S}_2$ test) mark the smallest simulated numbers of runs of Sec.~\ref{subsec:finite} at which all $200$ experiments certified both memories.}
\label{fig:bias}
\end{figure*}

We simulated both tests for the protocol of Proposition~\ref{prop:bias}(iii) with the noise model of Sec.~\ref{subsec:noise} and $\gamma=10^{-3}$.
For each value of $v\eta$ we increased $N$ along a fixed grid and recorded the smallest $N$ at which all of $200$ simulated experiments certified both memories. With $v\eta=1$, this took $3\times10^3$ runs for $\mathcal{S}_2$ and $5\times10^3$ for the rank test. For $v=\eta=0.95$, so that $v\eta\approx0.90$, both tests needed $8\times10^3$ runs, and for $v=\eta=0.9$, so that $v\eta=0.81$, they needed $3\times10^4$ and $1.5\times10^4$ runs. Below $v\eta=1/\sqrt2$ only the rank test works. It certified both memories with $8\times10^4$ runs for $v\eta=0.5$ and with $6\times10^5$ runs for $v\eta=0.3$. The number of runs grows as $(v\eta)^{-4}$, because the third singular value of Eq.~\eqref{eq:singular} is quadratic in $v\eta$. Figure~\ref{fig:bias}(b) compares these numbers with the numbers of runs at which the two certificates are passed when all estimates equal their expected values. The two tests need comparable numbers of runs above $v\eta\approx0.8$.

\subsection{Drift and leakage}
\label{subsec:drift}

Two further imperfections remain. Real devices drift, so they do not follow one fixed strategy in every run, and a stored two-level system may leak into additional levels, as the transmons of superconducting processors do. Drift violates (A2), because the run number then acts as randomness shared by all devices, and leakage violates the dimension bound of (A1). Small violations should shift the certificates only slightly, and we now show how much they do.

Drift is the more serious of the two for $\mathcal{S}_2$, because the region $\sqrt{|I_2|}+\sqrt{|J_2|}\le1$ is not convex. Two classical bits reach $(I_2,J_2)=(1,0)$ with one strategy and $(0,1)$ with another. If they use the second strategy in a fraction $q$ of the runs, then $I_2=1-q$ and $J_2=q$, so that $\mathcal{S}_2=\sqrt{1-q}+\sqrt q$. This is about $1.095$ already for $q=0.01$, and it reaches $\sqrt2$, the full qubit value, when the two strategies alternate. Leakage is milder. We say that a classical bit leaks with probability $p$ if, for each input, it ends up outside its two levels with probability at most $p$.

\begin{proposition}
Assume (A2) and (A3), and let every link be a classical bit that leaks with probability $p$ but otherwise satisfies (A1). Then
\begin{align}
\mathcal{S}_n\le1+\epsilon+2p ,
\label{eq:leak}
\end{align}
and $\mathcal{S}_n\le1+\epsilon+p$ if every bit can leak into only one additional level. For $p\le\tfrac12(1-\epsilon)$ both bounds are reached for every $n$.
\label{prop:leak}
\end{proposition}

The proof, in Appendix~\ref{app:proofLeak}, repeats the budget argument of Theorem~\ref{thm:biasbits}. The leaked part of each link adds at most $p$ to the budget for each input, so leakage of a few percent shifts the bound for networks of classical bits by a few percent.

For the bilocal certificates we combine both imperfections. We quantify drift by a number $q$ defined as follows. There is one fixed strategy that obeys (A2) such that, for every input string, the total variation distance between the distribution of a run and the distribution of the fixed strategy, averaged over all runs, is at most $q$. This covers a fraction $q$ of arbitrary runs as well as slow calibration drift that changes every run slightly. A classical bit leaks with probability $p$ as before. Moving every leaked state back into one of the two regular levels, and replacing every run by the fixed strategy, changes the averaged distribution for each input string by at most $p+q$ in total variation distance. Both certificates are continuous in the distribution, and we obtain the following bounds.

\begin{proposition}
Under the conditions just described, let one memory of the bilocal network be a classical bit and the other any two-level memory, and let all observed biases be at most $\epsilon$. Then
\begin{align}
\mathcal{S}_2\le1+\epsilon_q+2\sqrt{2(p+q)},\qquad\epsilon_q=\epsilon+2q,
\label{eq:driftS}
\end{align}
and the third singular value of the data matrix of the classical bit obeys
\begin{align}
\sigma_3\big(P^{(i)}\big)\le2p+2\sqrt2\,q .
\label{eq:driftrank}
\end{align}
\label{prop:drift}
\end{proposition}

The proof is given in Appendix~\ref{app:proofDrift}. The two certificates react differently. The bound on $\mathcal{S}_2$ grows with the square root of $p+q$, because $\mathcal{S}_2$ is built from square roots of correlators. With unbiased outcomes and $q=0.01$, it requires $\sqrt2\,v\eta>1.30$, that is $v\eta>0.92$, and with $p=0.01$ it requires $v\eta>0.91$. The bound on the rank test grows only linearly. With $q=0.01$, the singular values of Eq.~\eqref{eq:singular} certify both memories as long as $\tfrac14(v\eta)^2>0.028$, that is $v\eta>0.34$, and with $p=0.01$ as long as $v\eta>0.28$. With finitely many runs the condition becomes $\hat\sigma_3>\Delta+2p+2\sqrt2\,q$. The rank test is thus the more robust certificate, while the star witness $\mathcal{S}_n$ has a direct operational meaning in terms of two parity correlators and a known resolution.

Proposition~\ref{prop:leak} concerns networks made only of classical bits, and it must not be used to certify both memories of the bilocal network. The relevant case for Corollary~\ref{cor:bias} is a qubit together with a leaky bit, and there leakage enters more strongly. With unbiased outcomes, a numerical optimization over unbiased qubit links, leaky bits and central measurements reaches $\mathcal{S}_2=1.006$, $1.031$ and $1.085$ for $p=0.001$, $0.01$ and $0.05$ (Appendix~\ref{app:numerics}). For $p=0.001$ and $0.01$ these values exceed $1+2p$, and for this case one must use the bound of Proposition~\ref{prop:drift}, which is valid but not tight.

\section{Implementation}
\label{sec:robust}

The tests of the previous sections need only single-particle preparations, one measurement on each particle at $t_1$ and one joint measurement at $t_2$. The bounds of Secs.~\ref{subsec:noise} and \ref{sec:imperfect} tell how far a real device may depart from the ideal one before the certificates are lost, and we now ask which platforms meet these demands.

All ingredients of these tests are available on platforms with mid-circuit measurements, such as superconducting circuits and trapped ions \cite{Corcoles2021,PalaciosLaloy2010,White2016}, and in photonic setups with delay lines \cite{Megidish2013}. Unbiased outcomes are obtained by preparing each qubit in the maximally mixed state and measuring it projectively, and the residual bias $\epsilon$ is read off from the recorded outcomes. On superconducting processors, leakage out of the qubit subspace and slow drift of the control parameters are the most likely violations of (A1) and (A2), and Propositions~\ref{prop:leak} and \ref{prop:drift} show how they shift the certificates. In the bilocal network the central node performs a Bell state measurement. For every even $n$ it reads the two commuting parities $\sigma_z^{\otimes n}$ and $\sigma_x^{\otimes n}$, which can be obtained with two ancillas. Assumption (A1) requires in particular that the outcomes recorded at $t_1$ are not fed forward to the joint operation at $t_2$, which on a processor with mid-circuit measurements means that classical feed-forward between the two stages is switched off. Assumption (A2) is met by preparing the particles with separate devices and by drawing all inputs from independent random number generators that share no seed with each other or with the central node.

\begin{table*}[t]
\caption{\justifying\small Largest value of $\mathcal{S}_n$ for star networks with $n$ independent links, together with the assumptions under which it holds. All rows describe temporal networks, except the row marked spacelike and the row of qubits, which holds for temporal links and for spacelike maximally entangled pairs alike. The upper block allows biased outer outcomes, the middle block requires unbiased ones, and the lower block allows biases up to $\epsilon$. Every entry is a proven upper bound that is reached, with two exceptions. The entry marked $^\dagger$ is a value that is reached, not a proven maximum, and the bound for a bit and a two-level memory is reached for equal biases. For qutrits, which are not listed, the largest value of $\mathcal{S}_2$ with unbiased outcomes is known only to lie between $1.527$ and $(1+\sqrt5)/2$, and for biased outcomes the pairing rule is proved only for $n=2$. The bound for leaking bits holds for networks made only of classical bits, and with a qubit in the network leakage enters more strongly (Sec.~\ref{subsec:drift}). Bounds that include drift are given in Proposition~\ref{prop:drift}, and the rank test of Theorem~\ref{thm:rank} is not a bound on $\mathcal{S}_n$ and is not listed.}
\label{tab:summary}
\begin{ruledtabular}
\begin{tabular}{llcc}
Model & Assumptions & $n$ even & $n$ odd\\
\hline
Macrorealist links & Noninvasive measurement, (A2) & $1$ & $1$\\
Temporal, projective with L\"uders update & (A2) & $\sqrt2$ & $\sqrt2$\\
Spacelike Bell pairs and one classical bit$^\dagger$ & (A2) & & $2^{\frac12+\frac1{2n}}$\\
Classical bits & (A1), (A2) & $2$ & $2$\\
\hline
Classical memory, $d\ge2$ states & (A1), (A2), $\epsilon=0$ & $\min\{\frac d2,2\}$ & $\min\{\frac d2,2\}$\\
$k$ qubits and $n-k$ bits & (A1), (A2), $\epsilon=0$ & $2^{\lfloor k/2\rfloor/n}$ & $2^{\lfloor k/2\rfloor/n}$\\
Same, with central input & (A1), (A2), $\epsilon=0$ & $2^{k/(2n)}$ & $2^{k/(2n)}$\\
Qubits, temporal or Bell pairs & (A1), (A2), $\epsilon=0$ & $\sqrt2$ & $2^{\frac12-\frac1{2n}}$\\
\hline
Classical bits & (A1) to (A3) & $1+\epsilon$ & $1+\epsilon$\\
Bit and two-level memory, $n=2$ & (A1) to (A3) & $1+\epsilon$ & \\
Classical bits leaking with probability $p\le\frac{1-\epsilon}{2}$ & (A2), (A3) & $1+\epsilon+2p$ & $1+\epsilon+2p$\\
\end{tabular}
\end{ruledtabular}
\end{table*}

\section{Conclusions}
\label{sec:conclusions}

We set out to understand networks whose links are not shares of entanglement but the worldlines of independent particles, measured once and later measured together. The correlations of such temporal networks are governed by Jordan products of observables and states, equivalently by Margenau-Hill operators, and this structure bounds every temporal star network with projective measurements by $\sqrt2$, in every dimension. The identity part of these products is the bias of the outcomes, and biased statistics amount to classical communication sent forward in time. Once this communication is removed, temporal qubit links produce exactly the correlators of maximally entangled pairs, so for qubits time by itself offers a network nothing that space does not. For larger particles an unbiased outcome no longer removes the communication, and classical trits already exceed every spacelike star network without communication.

What temporal networks do offer is a clean way to certify memory. Assuming only the size of the memories, the absence of side channels and the independence of the devices, and without assuming that measurements are noninvasive, they decide whether the stored particles held information in quantum states that no classical memory of the same size can imitate. With a fixed joint measurement, the pairing theorem shows that the standard star witness $\mathcal{S}_n$ reveals quantum memories only in pairs, because one joint readout cannot access both anticommuting directions of a single qubit. The full statistics are not limited in this way. For two-level memories the rank of the data matrix of each link counts the quantum memories exactly, because a link can be replaced by a classical bit if and only if its matrix has rank at most two. This rank bound is the network form of a known dimension bound, it is valid for any bias, and in the stars we studied a suitable fixed measurement reveals every qubit at any nonzero visibility. A central node with a choice of measurement lets $\mathcal{S}_n$ resolve the memories one by one as well. Tight bounds for biased outcomes, together with explicit bounds for finite statistics, drift and leakage, turn the bilocal network into a practical test, which a few thousand runs suffice to pass with ideal devices. A summary of all bounds is given in Table~\ref{tab:summary}.

These results bring together two lines of research. Network nonlocality supplies the tools, and temporal correlations supply a setting in which those tools answer a concrete question about devices. Every mid-circuit measurement followed by a joint operation creates a temporal link, so the bounds derived here can benchmark quantum memories and dynamic circuits under assumptions only on dimension and independence, complementing semiquantum verification of memories \cite{Rosset2018}, witnesses of quantum memory in processes \cite{Giarmatzi2021} and temporal dimension witnesses \cite{Spee2020a,Spee2020b}.

Several directions follow from this work. Our certificates concern the stored particle and not the storage channel. Combining temporal networks with trusted quantum inputs at the outer nodes, as in semiquantum verification of memory channels \cite{Rosset2018}, could certify in addition that the particle preserved its quantum state between the two measurements. The Margenau-Hill form of the link operators raises the question whether network quasiprobabilities, built from products of Margenau-Hill operators, can quantify the nonclassicality of the stored particles in addition to detecting it, as moments do for a single Margenau-Hill distribution \cite{Chakrabarty2026MH}. Networks of other shapes follow the same logic. In a temporal triangle, three particles measured pairwise at three successive times obey exactly the triangle-local model under macrorealism and independence \cite{Renou2019}, which invites certification of memories without any inputs, and inflation techniques \cite{Wolfe2019} may be adapted to Jordan correlators to bound such networks systematically. The bias-tolerant pairing rule proved here for two links calls for an extension to larger stars, and the qutrit window of Fig.~\ref{fig:memory}(a) awaits an analytic resolution. Finally, networks that mix spacelike, temporal and causally indefinite links \cite{Oreshkov2012} can now be compared within one framework, in which measurement, memory and communication appear as distinct resources.

\section{acknowledgement}
AK acknowledges ANRF for funding this project under NPDF Scheme.

\section*{Use of AI}

The problem was conceived and the principal results were obtained by the authors. The large language model Claude (Anthropic) was used to assist with editing the prose, developing the numerical codes and preparing the figures. The authors checked every result, derivation and numerical value reported here and take full responsibility for the content of the paper.

\appendix

\section{Proofs of the main results}
\label{app:proofs}

This appendix collects the proofs of the results stated in Secs.~\ref{sec:bias} to \ref{sec:imperfect}, in the order in which the results appear in the main text.

\subsection{Proof of Theorem~\ref{thm:tsirelson}}
\label{app:proofTsirelson}

Theorem~\ref{thm:tsirelson} states that a temporal star network with projective outer measurements never exceeds $\mathcal{S}_n=\sqrt2$, whatever the dimension of the particles. The argument rests on Lemma~\ref{lem:budget} and on an exact formula for the trace norm of a Jordan product.

\begin{proof}
By Lemma~\ref{lem:budget} it is enough to show that the budget of every link is at most $2\sqrt2$, because then $\mathcal{S}_n\le\tfrac12\cdot2\sqrt2=\sqrt2$. We fix one link and drop the index $i$. By Lemma~\ref{lem:jordan} and the linearity of the anticommutator, its operators are
\begin{align}
F_\pm=\tfrac12\{O_\pm,\rho\},\qquad O_\pm=A_0\pm A_1 .
\label{eq:Opm}
\end{align}
We therefore need the trace norm of an anticommutator of a Hermitian operator with a state.

Let us first take a pure state $\rho=\ket\psi\bra\psi$ and a Hermitian operator $O$, and write $\ket u=O\ket\psi$. Since $O$ is Hermitian, $\bra\psi O=\bra u$, and the operator we need is
\begin{align}
G=\tfrac12\{O,\ket\psi\bra\psi\}=\tfrac12\big(\ket u\bra\psi+\ket\psi\bra u\big).
\label{eq:Gdef}
\end{align}
Every vector orthogonal to both $\ket\psi$ and $\ket u$ is mapped to zero by $G$. Hence $G$ has at most two nonzero eigenvalues, $\lambda_1$ and $\lambda_2$, and we can find them from their sum and from the sum of their squares. The sum is the trace of $G$. Using $\tr\ket u\bra\psi=\langle\psi|u\rangle=\bra\psi O\ket\psi$, which we write as $\avg{O}_\psi$ and which is real, we get
\begin{align}
\lambda_1+\lambda_2=\tr G=\avg{O}_\psi .
\label{eq:eigsum}
\end{align}
The sum of the squares is the trace of $G^2$. Multiplying out $G^2$ gives four terms. Two of them, $\ket u\langle\psi|u\rangle\bra\psi$ and $\ket\psi\langle u|\psi\rangle\bra u$, have trace $\avg{O}_\psi^2$. The other two, $\ket u\langle\psi|\psi\rangle\bra u$ and $\ket\psi\langle u|u\rangle\bra\psi$, have trace $\langle u|u\rangle=\|O\ket\psi\|^2$. With the prefactor $\tfrac14$ this gives
\begin{align}
\lambda_1^2+\lambda_2^2=\tr G^2=\tfrac12\big(\avg{O}_\psi^2+\|O\ket\psi\|^2\big).
\label{eq:eigsq}
\end{align}
From Eqs.~\eqref{eq:eigsum} and \eqref{eq:eigsq} we also know the product of the eigenvalues,
\begin{align}
\lambda_1\lambda_2&=\tfrac12\big[(\lambda_1+\lambda_2)^2-(\lambda_1^2+\lambda_2^2)\big]\nonumber\\
&=\tfrac14\big(\avg{O}^2_\psi-\|O\ket\psi\|^2\big).
\label{eq:eigprod}
\end{align}
The two eigenvalues are therefore the roots of a quadratic equation whose sum and product are known, and solving it gives
\begin{align}
\lambda_{1,2}=\tfrac12\big(\avg{O}_\psi\pm\|O\ket\psi\|\big).
\label{eq:eigvals}
\end{align}
The Cauchy-Schwarz inequality gives $|\avg{O}_\psi|=|\langle\psi|u\rangle|\le\|u\|=\|O\ket\psi\|$. The first eigenvalue is therefore nonnegative and the second nonpositive, and the sum of their absolute values is their difference,
\begin{align}
\|G\|_1=\lambda_1-\lambda_2=\|O\ket\psi\| .
\label{eq:normF}
\end{align}

For a mixed state $\rho=\sum_kp_k\ket{\psi_k}\bra{\psi_k}$, each operator $F_\pm$ is the corresponding mixture of the operators of Eq.~\eqref{eq:Gdef}. The trace norm of a sum is at most the sum of the trace norms, so Eq.~\eqref{eq:normF} gives
\begin{align}
\alpha_++\alpha_-\le\sum_kp_k\big(\|O_+\ket{\psi_k}\|+\|O_-\ket{\psi_k}\|\big).
\label{eq:mix}
\end{align}
Two nonnegative numbers $y$ and $z$ satisfy $y+z\le\sqrt{2(y^2+z^2)}$, since the difference of the squares of the two sides is $(y-z)^2\ge0$. We use this with $y=\|O_+\ket{\psi_k}\|$ and $z=\|O_-\ket{\psi_k}\|$. Because $O_\pm$ is Hermitian, $\|O_\pm\ket{\psi_k}\|^2=\bra{\psi_k}O_\pm^2\ket{\psi_k}$, and therefore
\begin{align}
\|O_+\ket{\psi_k}\|+\|O_-\ket{\psi_k}\|\le\sqrt{2\bra{\psi_k}O_+^2+O_-^2\ket{\psi_k}} .
\label{eq:cs}
\end{align}
Only now do we use that the measurements are projective, which means $A_0^2=A_1^2=\id$. Squaring the sum and the difference of $A_0$ and $A_1$, the mixed terms $A_0A_1+A_1A_0$ appear with opposite signs and cancel, so that
\begin{align}
O_+^2+O_-^2=2A_0^2+2A_1^2=4\,\id .
\label{eq:algebra}
\end{align}
The right side of Eq.~\eqref{eq:cs} is then $\sqrt{2\cdot4}=2\sqrt2$ for every $k$. Since the weights $p_k$ add up to one, Eq.~\eqref{eq:mix} gives $\alpha_++\alpha_-\le2\sqrt2$, and Lemma~\ref{lem:budget} gives $\mathcal{S}_n\le\sqrt2$. This completes the proof.
\end{proof}

\subsection{Proof of Proposition~\ref{prop:bias}}
\label{app:proofBias}

We now work out the three protocols of Proposition~\ref{prop:bias}, which show how far biased outcomes can go.

\begin{proof}
For the classical bits of part (i), each outer node always outputs $a_i=+1$ and writes its input $x_i$ into its bit. The central node reads all inputs and outputs $B^{(0)}=1$ and $B^{(1)}=(-1)^{\sum_ix_i}$. Every correlator in $I_n$ is then the average of a product of ones, so $I_n=1$. In $J_n$, every correlator equals $(-1)^{\sum_ix_i}$, and it is multiplied by the same sign in Eq.~\eqref{eq:J}, so $J_n=1$ as well, and $\mathcal{S}_n=2$.

For part (ii), the first $n-1$ links, an even number, are maximally entangled pairs $\ket{\Phi^+}=(\ket{00}+\ket{11})/\sqrt2$, and their outer nodes measure $A_x=\vec a_x\cdot\vec\sigma$ with $\vec a_x=[\hat z+(-1)^x\hat x]/\sqrt2$. For this state $\tr_A[(X\otimes\id)\ket{\Phi^+}\bra{\Phi^+}]=\tfrac12X^T$, and $A_x^T=A_x$ because $A_x$ has no $\sigma_y$ component. Since $A_0+A_1=\sqrt2\,\sigma_z$ and $A_0-A_1=\sqrt2\,\sigma_x$, the operators steered onto the central node are
\begin{align}
X_+=\tfrac{1}{\sqrt2}\,\sigma_z ,\qquad X_-=\tfrac{1}{\sqrt2}\,\sigma_x .
\label{eq:Xbell}
\end{align}
The last outer node outputs $a_n=+1$ and sends its input as the classical state $\ket{x_n}$. Its operators are $F^n_x=\ket{x}\bra{x}$, so that $F^n_+=\id$ and $F^n_-=\sigma_z$. The central node reads $B^{(0)}=\sigma_z^{\otimes(n-1)}\otimes\id$ and $B^{(1)}=\sigma_x^{\otimes(n-1)}\otimes\sigma_z$. The second parity flips its sign when $x_n=1$. These operators commute, because $\sigma_z$ and $\sigma_x$ anticommute on an even number of sites. Each entangled link contributes the factor $\tr[\sigma_zX_+]=\tr[\sigma_xX_-]=\sqrt2$, and the last link contributes $\tr[\id\,\id]=\tr[\sigma_z\sigma_z]=2$. Inserting these factors into Eqs.~\eqref{eq:Ipm} and \eqref{eq:Jpm},
\begin{align}
I_n=J_n=2^{-n}\big(\sqrt2\big)^{n-1}\cdot2=2^{-(n-1)/2},
\label{eq:bellbitIJ}
\end{align}
and therefore
\begin{align}
\mathcal{S}_n=2\cdot2^{-\frac{n-1}{2n}}=2^{\frac12+\frac1{2n}} .
\label{eq:bellbitS}
\end{align}

For part (iii), every outer node measures $\vec a_x=[\hat z+(-1)^x\hat x]/\sqrt2$ on a temporal link. Adding and subtracting Eq.~\eqref{eq:qubitF} for the two inputs, and using $\vec a_0+\vec a_1=\sqrt2\,\hat z$ and $\vec a_0-\vec a_1=\sqrt2\,\hat x$, we find
\begin{align}
F^i_+&=\tfrac{1}{\sqrt2}\big[(\hat z\cdot\vec r_i)\id+\sigma_z\big],
\label{eq:Fplusqubit}\\
F^i_-&=\tfrac{1}{\sqrt2}\big[(\hat x\cdot\vec r_i)\id+\sigma_x\big].
\label{eq:Fminusqubit}
\end{align}
For even $n$, the central node reads $B^{(0)}=\sigma_z^{\otimes n}$ and $B^{(1)}=\sigma_x^{\otimes n}$, which commute because they anticommute on an even number of sites. The Pauli matrices are traceless, so the identity parts of Eqs.~\eqref{eq:Fplusqubit} and \eqref{eq:Fminusqubit} drop out of the traces, and each link contributes
\begin{align}
\tr\big[\sigma_zF^i_+\big]=\tr\big[\sigma_xF^i_-\big]=\tfrac{1}{\sqrt2}\tr\id=\sqrt2 .
\label{eq:sqrt2factor}
\end{align}
This gives $I_n=J_n=2^{-n}(\sqrt2)^n=2^{-n/2}$ for all initial states, and $\mathcal{S}_n=2\cdot2^{-1/2}=\sqrt2$.

For odd $n$, the two parities $\sigma_z^{\otimes n}$ and $\sigma_x^{\otimes n}$ anticommute and cannot be read from one measurement. We then prepare particle $n$ in the $+1$ eigenstate of $\sigma_x$, so that $\vec r_n=\hat x$ and
\begin{align}
F^n_+=\tfrac{1}{\sqrt2}\,\sigma_z ,\qquad F^n_-=\tfrac{1}{\sqrt2}\big(\id+\sigma_x\big),
\label{eq:plusstate}
\end{align}
and let the central node read $B^{(0)}=\sigma_z^{\otimes n}$ and $B^{(1)}=\sigma_x^{\otimes(n-1)}\otimes\id$. These anticommute on the $n-1$ first sites, an even number, and therefore commute. Particle $n$ contributes $\tr[\sigma_zF^n_+]=\sqrt2$ to $I_n$, and $\tr[\id\,F^n_-]=\tfrac{1}{\sqrt2}\tr\id=\sqrt2$ to $J_n$, the latter through the identity part of $F^n_-$. The other particles contribute as before, so again $I_n=J_n=2^{-n/2}$ and $\mathcal{S}_n=\sqrt2$. This completes the proof.
\end{proof}

\subsection{Proof of Theorem~\ref{thm:equiv}}
\label{app:proofEquiv}

Theorem~\ref{thm:equiv} states that, for unbiased qubit outcomes, temporal links and maximally entangled spacelike links produce the same set of link operators. We compute this set in both settings.

\begin{proof}
We begin with a temporal link. Unbiasedness means that each outcome occurs with probability $\tfrac12$, that is, $\tr\mathcal{E}_{a|x}(\rho)=\tfrac12$. Every Hermitian $2\times2$ matrix can be written as a combination of the identity and the three Pauli matrices. For a matrix of trace $\tfrac12$ the coefficient of the identity is fixed, and we can write
\begin{align}
\mathcal{E}_{a|x}(\rho)=\tfrac14\big(\id+\vec r_{a|x}\cdot\vec\sigma\big)
\label{eq:quarter}
\end{align}
with a real vector $\vec r_{a|x}$. The eigenvalues of $\vec r\cdot\vec\sigma$ are $\pm|\vec r|$, so the eigenvalues of Eq.~\eqref{eq:quarter} are $\tfrac14(1\pm|\vec r_{a|x}|)$. Positivity therefore requires $|\vec r_{a|x}|\le1$, and $\vec r_{a|x}$ is simply the Bloch vector of the state left after outcome $a$. Subtracting the two outcomes, as in Eq.~\eqref{eq:F}, the identity parts cancel and
\begin{align}
F_x=\tfrac14\big(\vec r_{+|x}-\vec r_{-|x}\big)\cdot\vec\sigma=\tfrac12\,\vec m_x\cdot\vec\sigma ,
\label{eq:temporalball}
\end{align}
with $\vec m_x=\tfrac12(\vec r_{+|x}-\vec r_{-|x})$. The triangle inequality gives $|\vec m_x|\le\tfrac12(|\vec r_{+|x}|+|\vec r_{-|x}|)\le1$, so every temporal link lies in the set of Eq.~\eqref{eq:ball}.

Conversely, every pair in Eq.~\eqref{eq:ball} is realized by a temporal link. Let the particle start in the maximally mixed state. For input $x$, the outer node measures it in any basis, which gives each outcome with probability $\tfrac12$, outputs this outcome $a$, and prepares the particle in the state $\tfrac12(\id+a\,\vec m_x\cdot\vec\sigma)$. Then $\mathcal{E}_{a|x}(\rho)=\tfrac14(\id+a\,\vec m_x\cdot\vec\sigma)$, and the difference of the two outcomes is $F_x=\tfrac12\vec m_x\cdot\vec\sigma$.

We turn to a spacelike link with the maximally entangled state $\ket{\Phi^+}=(\ket{00}+\ket{11})/\sqrt2$. The share of the outer node is maximally mixed. A two-outcome measurement with effects $E_++E_-=\id$ is unbiased on this share only if $\tr E_+=\tr E_-=1$. Writing $E_+$ in terms of the identity and the Pauli matrices, this fixes
\begin{align}
E_\pm=\tfrac12\big(\id\pm\eta\,\hat n\cdot\vec\sigma\big),
\label{eq:Eunbiased}
\end{align}
with a unit vector $\hat n$ and a number $\eta$, and positivity of both effects requires $0\le\eta\le1$. For the state $\ket{\Phi^+}$ one has $\tr_A[(X\otimes\id)\ket{\Phi^+}\bra{\Phi^+}]=\tfrac12X^T$, where $X^T$ is the transpose. The transpose leaves $\sigma_x$ and $\sigma_z$ unchanged and reverses the sign of $\sigma_y$. With $X=E_+-E_-=\eta\,\hat n\cdot\vec\sigma$, the operator steered onto the central node is therefore
\begin{align}
\tr_A\big[(E_+-E_-)\otimes\id\,\ket{\Phi^+}\bra{\Phi^+}\big]=\tfrac12\eta\,(\mathcal{R}\hat n)\cdot\vec\sigma ,
\label{eq:steer}
\end{align}
where $\mathcal{R}={\rm diag}(1,-1,1)$ reverses the $y$ component. The vector $\eta\mathcal{R}\hat n$ has length $\eta\le1$, so the spacelike link also lies in the set of Eq.~\eqref{eq:ball}. Conversely, given $\vec m_x$ in the unit ball, the choice $\eta\hat n=\mathcal{R}\vec m_x$ gives $\eta\mathcal{R}\hat n=\vec m_x$, because $\mathcal{R}^2$ is the identity. Both settings therefore produce exactly the set of Eq.~\eqref{eq:ball}. Since all correlators depend on the links only through their link operators, by Eq.~\eqref{eq:jordan}, every correlator coincides as well. This completes the proof.
\end{proof}

\subsection{Proof of Theorem~\ref{thm:memory}}
\label{app:proofMemory}

Theorem~\ref{thm:memory} bounds star networks of classical memories with $d$ states by $\min\{d/2,2\}$. The proof bounds the budget of a single classical link and then applies Lemma~\ref{lem:budget}.

\begin{proof}
A classical memory with $d$ states is described by a diagonal density matrix in a fixed basis $\ket1,\dots,\ket d$. When the central node measures such a memory, only the diagonal entries of its effects enter the probabilities, so we may take all effects diagonal. Let $p(a,k|x)$ be the probability that the outer node, for input $x$, outputs $a$ and leaves its memory in state $k$. The state left after outcome $a$ is then the diagonal matrix with entries $p(a,k|x)$, and the link operator of Eq.~\eqref{eq:F} is diagonal with entries
\begin{align}
f_{x,k}=p(+1,k|x)-p(-1,k|x),\qquad k=1,\dots,d .
\label{eq:fdiag}
\end{align}

Unbiasedness means that $\sum_kp(+1,k|x)=\sum_kp(-1,k|x)=\tfrac12$. Three properties of the entries follow from this. First, they sum to zero. Second, each entry is the difference of two numbers between $0$ and $\tfrac12$, so $|f_{x,k}|\le\tfrac12$. Third, the absolute values sum to at most one, because
\begin{align}
\sum_k|f_{x,k}|\le\sum_k\big[p(+1,k|x)+p(-1,k|x)\big]=1 .
\label{eq:fsum}
\end{align}

The operators $F_\pm=F_0\pm F_1$ are diagonal as well, with entries $f_{0,k}\pm f_{1,k}$, so their trace norms are sums of the absolute values of these entries. For two real numbers $u$ and $w$ one has $|u+w|+|u-w|=2\max\{|u|,|w|\}$, as one sees by assuming $|u|\ge|w|$, in which case $u+w$ and $u-w$ both have the sign of $u$. The budget of the link is therefore
\begin{align}
\alpha_++\alpha_-&=\sum_k\big(|f_{0,k}+f_{1,k}|+|f_{0,k}-f_{1,k}|\big)\nonumber\\
&=2\sum_k\max\{|f_{0,k}|,|f_{1,k}|\}.
\label{eq:classsum}
\end{align}
We can bound this sum in two ways. Each maximum is at most $\tfrac12$, and there are $d$ of them, so the budget is at most $d$. Each maximum is also at most $|f_{0,k}|+|f_{1,k}|$, and by Eq.~\eqref{eq:fsum} the budget is then at most $2(1+1)=4$. Hence the budget is at most $\min\{d,4\}$.

Two remarks complete the argument. If a device uses private randomness, its link operator is an average of the link operators of deterministic strategies, and the trace norm of an average is at most the average of the trace norms, so the bound on the budget still holds. Assumption (A2) guarantees the product structure of Eqs.~\eqref{eq:Ipm} and \eqref{eq:Jpm}. Lemma~\ref{lem:budget} now gives $\mathcal{S}_n\le\tfrac12\min\{d,4\}=\min\{d/2,2\}$. Strategies that reach this value for every $n$ are given in Appendix~\ref{app:strategies}. This completes the proof.
\end{proof}

\subsection{Proof of Lemma~\ref{lem:sharp}}
\label{app:proofSharp}

Lemma~\ref{lem:sharp} allows us to restrict the pairing theorem to sharp qubit links. Its proof uses only the linearity of $I_n$ and $J_n$ in the link operators and the convexity of the unit ball.

\begin{proof}
Let us keep the central measurement and all other links fixed, and vary only the chosen qubit link. Its operators enter Eqs.~\eqref{eq:Ipm} and \eqref{eq:Jpm} linearly, through $F_+=\tfrac12(\vec m_0+\vec m_1)\cdot\vec\sigma$ and $F_-=\tfrac12(\vec m_0-\vec m_1)\cdot\vec\sigma$. We can therefore write
\begin{align}
I_n=(\vec m_0+\vec m_1)\cdot\vec g ,\qquad J_n=(\vec m_0-\vec m_1)\cdot\vec h .
\label{eq:IJlinear}
\end{align}
Here the $k$th component of $\vec g$ is $2^{-n-1}$ times the trace of $B^{(0)}$ with $\sigma_k$ on the chosen link and $F^j_+$ on every other link $j$, and $\vec h$ is defined in the same way with $B^{(1)}$ and $F^j_-$. These components are real, because they are traces of products of two Hermitian operators.

Consider now the set $\mathcal{Q}$ of all pairs $(I_n,J_n)$ that are obtained when $\vec m_0$ and $\vec m_1$ run over the unit ball. By Eq.~\eqref{eq:IJlinear} it is the image of a convex and compact set under a linear map, and so it is itself convex and compact. Replacing $(\vec m_0,\vec m_1)$ by $(-\vec m_0,-\vec m_1)$ changes $(I_n,J_n)$ into $(-I_n,-J_n)$, and exchanging $\vec m_0$ with $\vec m_1$ changes it into $(I_n,-J_n)$. Combining the two operations, $\mathcal{Q}$ is symmetric under a change of sign of either coordinate. Since $\mathcal{S}_n$ depends only on $|I_n|$ and $|J_n|$, we may restrict our attention to points with $I_n\ge0$ and $J_n\ge0$.

The value of $\mathcal{S}_n$ grows when $|I_n|$ or $|J_n|$ grows. Among the points of $\mathcal{Q}$ where $\mathcal{S}_n$ is largest we can therefore choose a point $(I^\ast,J^\ast)$, with nonnegative coordinates, that no other point of $\mathcal{Q}$ exceeds in both coordinates at once. The open quadrant of points with $I_n>I^\ast$ and $J_n>J^\ast$ then contains no point of $\mathcal{Q}$. A convex set in the plane and a convex region disjoint from it can be separated by a straight line, and here the line passes through $(I^\ast,J^\ast)$ and leaves the quadrant on its other side. Its normal vector $(\lambda,\mu)$ thus has $\lambda,\mu\ge0$, not both zero, and $(I^\ast,J^\ast)$ maximizes the linear function $\lambda I_n+\mu J_n$ over $\mathcal{Q}$. By Eq.~\eqref{eq:IJlinear} this function is
\begin{align}
\lambda I_n+\mu J_n=\vec m_0\cdot\vec w_++\vec m_1\cdot\vec w_- ,
\label{eq:linear}
\end{align}
with $\vec w_\pm=\lambda\vec g\pm\mu\vec h$. The two terms can be maximized separately. Over the unit ball, $\vec m_0\cdot\vec w_+\le|\vec w_+|$, with equality only for $\vec m_0=\vec w_+/|\vec w_+|$ when $\vec w_+\ne0$, and similarly for $\vec m_1$.

If both $\vec w_+$ and $\vec w_-$ are nonzero, the maximizers are unique unit vectors, so every choice of $(\vec m_0,\vec m_1)$ that produces $(I^\ast,J^\ast)$ consists of unit vectors. If instead $\vec w_+=0$, then $\lambda\vec g=-\mu\vec h$, and $\vec g$ and $\vec h$ are parallel to a common unit vector $\vec e$. In that case Eq.~\eqref{eq:IJlinear} depends on $\vec m_0$ only through its component $\vec m_0\cdot\vec e$. We may then replace $\vec m_0$ by a unit vector with the same component along $\vec e$, which leaves $(I_n,J_n)$ unchanged. The case $\vec w_-=0$ is treated in the same way with $\vec m_1$. In every case the maximum is attained with unit vectors. This completes the proof.
\end{proof}

\subsection{Proof of Theorem~\ref{thm:pairing}}
\label{app:proofPairing}

We now prove the pairing theorem. The proof combines Lemma~\ref{lem:sharp}, an anticommutation argument for the central measurement, and a H\"older inequality that collects the contributions of all links.

\begin{proof}
For even $k$, Eq.~\eqref{eq:pairing} reads $\mathcal{S}_n\le2^{k/(2n)}$. This is the budget bound discussed in Sec.~\ref{subsec:pairing}, obtained from Lemma~\ref{lem:budget} with budget $2\sqrt2$ for each qubit and $2$ for each bit. The work is therefore in the case of odd $k$, which we assume from now on. We apply Lemma~\ref{lem:sharp} to the first qubit link, keeping everything else fixed, then to the second, and so on. Each application can only increase $\mathcal{S}_n$, so it suffices to prove the bound when every qubit link is sharp.

A degenerate case must be set aside first. If some sharp qubit link has $\vec m_0=\pm\vec m_1$, then one of its operators $F_\pm$ vanishes, and with it $I_n$ or $J_n$. Suppose $J_n=0$, the other case being the same. Every link operator satisfies $\|F_x\|_1\le1$, so $\alpha_+\le\|F_0\|_1+\|F_1\|_1\le2$ on every link, and Eq.~\eqref{eq:IJnorm} gives $|I_n|\le1$. Then $\mathcal{S}_n=|I_n|^{1/n}\le1$, which is consistent with Eq.~\eqref{eq:pairing}. We may therefore assume $\vec m_0\ne\pm\vec m_1$ on every qubit link.

We now write the operators of every link in a common form. For two unit vectors the sum and the difference are orthogonal, since $(\vec m_0+\vec m_1)\cdot(\vec m_0-\vec m_1)=|\vec m_0|^2-|\vec m_1|^2=0$, and their squared lengths add up to $2|\vec m_0|^2+2|\vec m_1|^2=4$. Writing the sum and the difference as their lengths times unit vectors, each qubit link $i$ therefore has
\begin{align}
F^i_+=c_i\,\hat n_i\cdot\vec\sigma ,\qquad F^i_-=s_i\,\hat k_i\cdot\vec\sigma ,
\label{eq:sharpF}
\end{align}
with unit vectors $\hat n_i\perp\hat k_i$ and nonnegative numbers $c_i=\tfrac12|\vec m_0+\vec m_1|$ and $s_i=\tfrac12|\vec m_0-\vec m_1|$ that satisfy $c_i^2+s_i^2=1$. For a classical bit $j$ the operators are diagonal, and since unbiasedness makes their two entries opposite, they are multiples of $\sigma_z$,
\begin{align}
F^j_\pm=g^j_\pm\,\sigma_z ,\qquad |g^j_+|+|g^j_-|\le1 .
\label{eq:bitF}
\end{align}
The inequality is Eq.~\eqref{eq:classsum} with $d=2$, because each entry of a bit has absolute value at most $\tfrac12$.

Collecting the operators of all links, we define the two strings
\begin{align}
P&=\bigotimes_{\rm qubits}\hat n_i\cdot\vec\sigma\otimes\bigotimes_{\rm bits}\sigma_z ,
\label{eq:P}\\
Q&=\bigotimes_{\rm qubits}\hat k_i\cdot\vec\sigma\otimes\bigotimes_{\rm bits}\sigma_z .
\label{eq:Q}
\end{align}
On each qubit site the factors $\hat n_i\cdot\vec\sigma$ and $\hat k_i\cdot\vec\sigma$ anticommute, because two Pauli operators along orthogonal directions anticommute. On each bit site the two factors are equal and commute. When we exchange the order of $P$ and $Q$, we therefore collect one minus sign from every qubit site, and since $k$ is odd,
\begin{align}
PQ=-QP .
\label{eq:PQanti}
\end{align}
Each factor of $P$ and $Q$ squares to the identity, so $P^2=Q^2=\id$ as well. Pulling the numbers $c_i$, $s_i$ and $g^j_\pm$ out of the tensor products in Eqs.~\eqref{eq:Ipm} and \eqref{eq:Jpm}, we obtain
\begin{align}
I_n&=u\prod_ic_i\prod_jg^j_+ ,\qquad u=2^{-n}\tr\big[B^{(0)}P\big],
\label{eq:Iu}\\
J_n&=w\prod_is_i\prod_jg^j_- ,\qquad w=2^{-n}\tr\big[B^{(1)}Q\big].
\label{eq:Jw}
\end{align}
All dependence on the central measurement is now contained in the two numbers $u$ and $w$.

The anticommutation of Eq.~\eqref{eq:PQanti} limits how well one measurement can align with both strings, and this is where the odd number of qubits enters. Let $\lambda$ and $\mu$ be real numbers and $\beta_0,\beta_1=\pm1$, and consider $H=\lambda\beta_0P+\mu\beta_1Q$. When we square $H$, the mixed terms combine into $PQ+QP$, which vanishes, so
\begin{align}
H^2&=\lambda^2P^2+\mu^2Q^2+\lambda\mu\beta_0\beta_1(PQ+QP)\nonumber\\
&=(\lambda^2+\mu^2)\id .
\label{eq:Hsq}
\end{align}
Every eigenvalue of $H$ is therefore $\pm\sqrt{\lambda^2+\mu^2}$, and the expectation value of $H$ in any state is at most $\sqrt{\lambda^2+\mu^2}$. We now write the parities through the elements of the central POVM, $B^{(j)}=\sum_b\beta_j(b)M_b$ with $\beta_j(b)=(-1)^{b_j}$. Each $M_b$ is positive, so $\tr[M_bH]\le\sqrt{\lambda^2+\mu^2}\,\tr M_b$, and the traces of the $M_b$ add up to $\tr\id=2^n$. Hence
\begin{align}
\lambda u+\mu w&=2^{-n}\sum_b\tr\big[M_b\big(\lambda\beta_0(b)P+\mu\beta_1(b)Q\big)\big]\nonumber\\
&\le2^{-n}\sum_b\sqrt{\lambda^2+\mu^2}\,\tr M_b\nonumber\\
&=\sqrt{\lambda^2+\mu^2}.
\label{eq:anticomm}
\end{align}
This holds for all $\lambda$ and $\mu$. Choosing $\lambda=u$ and $\mu=w$, the left side becomes $u^2+w^2$ and the right side $\sqrt{u^2+w^2}$, so
\begin{align}
u^2+w^2\le1 .
\label{eq:uwbound}
\end{align}
For commuting strings the two numbers could both equal one. The anticommutation forces them to share a unit budget.

It remains to combine these pieces. By Eqs.~\eqref{eq:Iu} and \eqref{eq:Jw},
\begin{align}
\mathcal{S}_n&=\Big(|u|\prod_ic_i\prod_j|g^j_+|\Big)^{\frac1n}\nonumber\\
&\quad+\Big(|w|\prod_is_i\prod_j|g^j_-|\Big)^{\frac1n}.
\label{eq:Sform}
\end{align}
We bound this sum of two products with the H\"older inequality
\begin{align}
\prod_my_{1m}^{q_m}+\prod_my_{2m}^{q_m}\le\prod_m\big(y_{1m}+y_{2m}\big)^{q_m},
\label{eq:holderineq}
\end{align}
valid for nonnegative numbers $y_{1m},y_{2m}$ and weights $q_m\ge0$ that add up to one. It follows from the inequality of arithmetic and geometric means in the same way as Eq.~\eqref{eq:amgm}. We use one pair $(c_i^2,s_i^2)$ with weight $\frac1{2n}$ for each qubit, one pair $(|g^j_+|,|g^j_-|)$ with weight $\frac1n$ for each bit, the pair $(u^2,w^2)$ with weight $\frac1{2n}$, and the constant pair $(1,1)$ with weight $\frac{k-1}{2n}$. The weights add up to
\begin{align}
\frac{k}{2n}+\frac{n-k}{n}+\frac1{2n}+\frac{k-1}{2n}=\frac{2n}{2n}=1 .
\label{eq:weights}
\end{align}
With these choices the first product on the left of Eq.~\eqref{eq:holderineq} is the first term of Eq.~\eqref{eq:Sform}, because $(c_i^2)^{1/(2n)}=c_i^{1/n}$ and $(u^2)^{1/(2n)}=|u|^{1/n}$, and the second product is the second term. The H\"older inequality therefore gives
\begin{align}
\mathcal{S}_n&\le\prod_i\big(c_i^2+s_i^2\big)^{\frac1{2n}}\prod_j\big(|g^j_+|+|g^j_-|\big)^{\frac1n}\nonumber\\
&\qquad\times\big(u^2+w^2\big)^{\frac1{2n}}\,2^{\frac{k-1}{2n}} .
\label{eq:holder}
\end{align}
The first factor equals one, the second is at most one by Eq.~\eqref{eq:bitF}, and the third is at most one by Eq.~\eqref{eq:uwbound}. Hence $\mathcal{S}_n\le2^{(k-1)/(2n)}=2^{\lfloor k/2\rfloor/n}$ for odd $k$. Strategies that reach the bound for every $n$ and $k$ are given in Appendix~\ref{app:strategies}. This completes the proof.
\end{proof}

\subsection{Proof of Theorem~\ref{thm:rank} and Corollary~\ref{cor:count}}
\label{app:proofRank}

Theorem~\ref{thm:rank} bounds the rank of the data matrix of a single link and gives a converse for rank two. The proof of part (i) writes this matrix as a sum of a small number of products of a row factor and a column factor, and the proof of part (ii) constructs the classical model explicitly.

\begin{proof}
We fix the link $i$ and the measurement of the central node. Consider first a classical memory with $d$ states, and let $p_i(a_i,s|x_i)$ be the probability that outer node $i$, for input $x_i$, outputs $a_i$ and leaves its memory in state $s$. By (A1), the rest of the network depends on link $i$ only through the state $s$ that reaches the central node, and by (A2) it is otherwise independent of link $i$. The joint distribution therefore has the form
\begin{align}
p(\vec a,b|\vec x)=\sum_{s=1}^dp_i(a_i,s|x_i)\,r_s(\vec a_{\bar i},b|\vec x_{\bar i}),
\label{eq:rankclassical}
\end{align}
where $r_s$ is the probability of the remaining outcomes when link $i$ delivers the state $s$. Private randomness of the devices is already included in these probabilities. For each $s$, the term of the sum is a function of the row label $(x_i,a_i)$ times a function of the column label, so as a matrix it has rank one. A sum of $d$ matrices of rank one has rank at most $d$, which proves the first statement.

For a quantum memory of dimension $d$ we start from Eq.~\eqref{eq:prob}. We choose a basis $G_1,\dots,G_{d^2}$ of the real vector space of Hermitian $d\times d$ matrices and expand the operator left behind by outer node $i$ as
\begin{align}
\mathcal{E}^i_{a_i|x_i}(\rho_i)=\sum_{\mu=1}^{d^2}c_\mu(a_i,x_i)\,G_\mu ,
\label{eq:expandG}
\end{align}
with real coefficients $c_\mu$. Inserting this expansion into Eq.~\eqref{eq:prob} gives
\begin{align}
p(\vec a,b|\vec x)&=\sum_{\mu=1}^{d^2}c_\mu(a_i,x_i)\times\tr\Big[M_b\Big(G_\mu\otimes\bigotimes_{j\ne i}\mathcal{E}^j_{a_j|x_j}(\rho_j)\Big)\Big],
\label{eq:rankquantum}
\end{align}
where $G_\mu$ acts on particle $i$. Each of the $d^2$ terms is again a function of the row label times a function of the column label, so the rank is at most $d^2$. This proves part (i).

For part (ii), suppose that ${\rm rank}\,P^{(i)}\le2$, and let $p_i(a_i|x_i)$ be the probability of the outcome $a_i$ for input $x_i$. By (A2) the outcome of node $i$ does not depend on the inputs of the other nodes, so for every choice of the other inputs the entries of row $(x_i,a_i)$ add up to $p_i(a_i|x_i)$. Rows with $p_i(a_i|x_i)=0$ vanish and need no model. Dividing every other row by $p_i(a_i|x_i)$ gives a normalized row $c_{(x_i,a_i)}$, which for every choice of the other inputs is a probability distribution of the remaining outcomes. All normalized rows lie in a linear space of dimension at most two, and they also satisfy the affine condition that each of these distributions adds up to one. A linear space of dimension two meets such an affine condition in a line, so all normalized rows lie on one line. Among the at most four points on this line we choose the two extreme ones, $c_{\rm L}=c_{(x_{\rm L},a_{\rm L})}$ and $c_{\rm R}=c_{(x_{\rm R},a_{\rm R})}$. Every normalized row is then a convex combination
\begin{align}
c_{(x_i,a_i)}=\lambda(x_i,a_i)\,c_{\rm L}+\big[1-\lambda(x_i,a_i)\big]\,c_{\rm R},
\label{eq:segment}
\end{align}
with $0\le\lambda(x_i,a_i)\le1$. If all normalized rows coincide, we take $c_{\rm L}=c_{\rm R}$ and $\lambda=1$.

The classical model is now the following. Outer node $i$, for input $x_i$, outputs $a_i$ with probability $p_i(a_i|x_i)$, and then stores the bit value ${\rm L}$ with probability $\lambda(x_i,a_i)$ and the value ${\rm R}$ otherwise, using private randomness. The central node reads the bit. If it holds ${\rm L}$, the central node prepares particle $i$ in the normalized state $\mathcal{E}^i_{a_{\rm L}|x_{\rm L}}(\rho_i)/p_i(a_{\rm L}|x_{\rm L})$ of the original model, and similarly for ${\rm R}$. It then performs its original measurement on this particle together with the particles of all other links, which are unchanged. Given the bit value ${\rm L}$, the remaining outcomes are distributed exactly as in the original model after the pair $(x_{\rm L},a_{\rm L})$, that is, according to $c_{\rm L}$, and similarly for ${\rm R}$. By Eq.~\eqref{eq:segment}, the model therefore reproduces every row $p_i(a_i|x_i)\,c_{(x_i,a_i)}$ of $P^{(i)}$, and hence all the data. The bit is the only system that carries information from node $i$ to the central node, the devices use only private randomness, and all other links are untouched, so the model obeys (A1) and (A2). Neither part of the argument uses the bias of any outcome. This completes the proof.
\end{proof}

Corollary~\ref{cor:count} follows by applying the theorem to one link after another.

\begin{proof}
By part (i) of Theorem~\ref{thm:rank}, every link whose matrix has rank larger than two must be a qubit. Conversely, part (ii) replaces one link of rank at most two by a classical bit without changing the data. The matrices of the remaining links are built from the same data, so they are unchanged, and the replacement can be repeated for every link of rank at most two. The final model contains qubits only on the links of rank larger than two, and no model with fewer qubits exists. This completes the proof.
\end{proof}

\subsection{Proof of Theorem~\ref{thm:biasbits}}
\label{app:proofBiasbits}

Theorem~\ref{thm:biasbits} bounds networks of classical bits with biased outcomes by $1+\epsilon$. The proof follows that of Theorem~\ref{thm:memory}, with the bias entering through the sum of the diagonal entries.

\begin{proof}
For a bit with memory states $s=1,2$, the link operator is diagonal with entries $f_{x,1}$ and $f_{x,2}$, defined as in Eq.~\eqref{eq:fdiag}. Their sum is now the bias rather than zero, and the sum of their absolute values is still at most one,
\begin{align}
f_{x,1}+f_{x,2}=t_x ,\qquad |f_{x,1}|+|f_{x,2}|\le1 ,
\label{eq:bitconstr}
\end{align}
where $t_x=\avg{A_x}$ satisfies $|t_x|\le\epsilon$. It is convenient to introduce also the difference $h_x=f_{x,1}-f_{x,2}$, which satisfies $|h_x|\le|f_{x,1}|+|f_{x,2}|\le1$. Solving for the two entries gives $f_{x,1}=\tfrac12(t_x+h_x)$ and $f_{x,2}=\tfrac12(t_x-h_x)$, and since $|h_x|\le1$,
\begin{align}
|f_{x,s}|\le\tfrac12\big(|t_x|+|h_x|\big)\le\tfrac12\big(1+|t_x|\big).
\label{eq:entrybound}
\end{align}
As in Eq.~\eqref{eq:classsum}, the budget is $\alpha_++\alpha_-=2\sum_s\max_x|f_{x,s}|$, a sum of two maxima, one for each memory state. Suppose first that both maxima are attained at the same input $x$. The budget is then $2(|f_{x,1}|+|f_{x,2}|)$, which is at most $2$ by Eq.~\eqref{eq:bitconstr}. Otherwise one maximum is attained at $x=0$ and the other at $x=1$, and Eq.~\eqref{eq:entrybound} gives
\begin{align}
\alpha_++\alpha_-\le\big(1+|t_0|\big)+\big(1+|t_1|\big)\le2(1+\epsilon).
\label{eq:biasbudget}
\end{align}
In both cases the budget is at most $2(1+\epsilon)$, and Lemma~\ref{lem:budget} gives Eq.~\eqref{eq:biasbits}.

To see that the bound is reached, let each outer node output $a_i=\pm1$ with average $\avg{a_i}=(-1)^{x_i}\epsilon$, so that the bias is exactly $\epsilon$ in size, and store $a_i$ in its bit. The central node reads all bits and outputs $B^{(0)}=\prod_ia_i$ and $B^{(1)}=1$. Every correlator in $I_n$ is then the average of $(\prod_ia_i)^2=1$, so $I_n=1$. Every correlator in $J_n$ is the average of $\prod_ia_i$, which equals $\prod_i\avg{a_i}$ because the devices are independent. The sign $(-1)^{\sum_ix_i}$ of Eq.~\eqref{eq:J} cancels the signs of the averages, and
\begin{align}
J_n=2^{-n}\sum_{\vec x}(-1)^{\sum_ix_i}\prod_i(-1)^{x_i}\epsilon=\epsilon^n .
\label{eq:biastight}
\end{align}
Hence $\mathcal{S}_n=1+(\epsilon^n)^{1/n}=1+\epsilon$. This completes the proof.
\end{proof}

\subsection{Proof of Theorem~\ref{thm:bilocal}}
\label{app:proofBilocal}

We now prove Theorem~\ref{thm:bilocal}, which bounds a bilocal network made of one classical bit and one arbitrary two-level memory, both with biased outcomes.

\begin{proof}
Let link $1$ carry the arbitrary memory and link $2$ the classical bit, with memory states $s=1,2$. The idea is to condition on the state of the bit. The operators of the bit are diagonal, $F^{(2)}_\pm={\rm diag}(\delta^\pm_1,\delta^\pm_2)$. Only the diagonal blocks of the central POVM with respect to the bit then enter the correlators. We write them as $M^{(s)}_b=\bra sM_b\ket s$, which are operators on particle $1$. For each $s$ they are positive and add up to $\bra s\id\ket s=\id$, so they form a POVM on particle $1$, with parities $B^{(j,s)}=\sum_b(-1)^{b_j}M^{(s)}_b$. Evaluating the trace over the bit in Eqs.~\eqref{eq:Ipm} and \eqref{eq:Jpm}, we obtain
\begin{align}
I_2&=\tfrac14\sum_s\delta^+_s\,u_s ,\qquad u_s=\tr\big[B^{(0,s)}F^{(1)}_+\big],
\label{eq:Is}\\
J_2&=\tfrac14\sum_s\delta^-_s\,w_s ,\qquad w_s=\tr\big[B^{(1,s)}F^{(1)}_-\big].
\label{eq:Js}
\end{align}
The numbers $u_s$ and $w_s$ concern only particle $1$, and the numbers $\delta^\pm_s$ only the bit. We bound them separately.

We start with particle $1$. Its link operator is $F^{(1)}_x=p_{+|x}\rho_{+|x}-p_{-|x}\rho_{-|x}$, where $p_{\pm|x}=\tfrac12(1\pm t_x)$ are the outcome probabilities, with $|t_x|\le\epsilon_1$, and $\rho_{\pm|x}$ are the normalized states after each outcome. Removing a positive operator can only lower expectation values, so $F^{(1)}_x\le p_{+|x}\rho_{+|x}$ and $-F^{(1)}_x\le p_{-|x}\rho_{-|x}$. The eigenvalues of a state are at most one, so every eigenvalue of $\pm F^{(1)}_x$ is at most $\tfrac12(1+\epsilon_1)$. Now choose signs $\sigma_u,\sigma_w=\pm1$ and write $\beta_j=\beta_j(b)=(-1)^{b_j}$. Then
\begin{align}
\sigma_uu_s+\sigma_ww_s=\sum_b\tr\Big[M^{(s)}_b\big(\sigma_u\beta_0F^{(1)}_++\sigma_w\beta_1F^{(1)}_-\big)\Big].
\label{eq:signs}
\end{align}
Expanding $F^{(1)}_\pm=F^{(1)}_0\pm F^{(1)}_1$, the operator in brackets becomes
\begin{align}
(\sigma_u\beta_0+\sigma_w\beta_1)F^{(1)}_0+(\sigma_u\beta_0-\sigma_w\beta_1)F^{(1)}_1 .
\label{eq:twocoeff}
\end{align}
The numbers $\sigma_u\beta_0$ and $\sigma_w\beta_1$ are both $\pm1$. If they are equal, the first coefficient is $\pm2$ and the second vanishes, and if they are opposite it is the other way round. The operator in brackets is therefore $\pm2F^{(1)}_x$ for one of the two inputs, and its largest eigenvalue is at most $1+\epsilon_1$. Since each $M^{(s)}_b$ is positive and their traces add up to $\tr\id=2$ for the two-level particle $1$, each term of Eq.~\eqref{eq:signs} is at most $(1+\epsilon_1)\tr M^{(s)}_b$, and the sum is at most $2(1+\epsilon_1)$. Choosing $\sigma_u$ and $\sigma_w$ equal to the signs of $u_s$ and $w_s$ gives
\begin{align}
|u_s|+|w_s|\le2(1+\epsilon_1).
\label{eq:uw}
\end{align}

Next we consider the bit. With $t_x$ and $h_x$ defined as in the proof of Theorem~\ref{thm:biasbits}, now with $|t_x|\le\epsilon_2$, the entries of the bit are $f_{x,s}=\tfrac12(t_x+\varsigma_sh_x)$, where $\varsigma_1=+1$ and $\varsigma_2=-1$. The diagonal entries of $F^{(2)}_\pm=F^{(2)}_0\pm F^{(2)}_1$ are therefore
\begin{align}
\delta^\pm_s=\tfrac12\big[(t_0\pm t_1)+\varsigma_s(h_0\pm h_1)\big],
\label{eq:dentries}
\end{align}
and they satisfy $|\delta^\pm_s|\le\tfrac12\kappa_\pm$ with $\kappa_\pm=|t_0\pm t_1|+|h_0\pm h_1|$. Using $|u+w|+|u-w|=2\max\{|u|,|w|\}$ once for the biases and once for the differences, and $|h_x|\le1$, we find
\begin{align}
\kappa_++\kappa_-=2\max_x|t_x|+2\max_x|h_x|\le2(1+\epsilon_2).
\label{eq:kappa}
\end{align}

Finally we combine the two estimates. With $U=\sum_s|u_s|$ and $W=\sum_s|w_s|$, Eqs.~\eqref{eq:Is} and \eqref{eq:Js} give $|I_2|\le\tfrac18\kappa_+U$ and $|J_2|\le\tfrac18\kappa_-W$. For nonnegative numbers, $\sqrt{ab}+\sqrt{ce}\le\sqrt{(a+c)(b+e)}$, which is the Cauchy-Schwarz inequality for the vectors $(\sqrt a,\sqrt c)$ and $(\sqrt b,\sqrt e)$. Summing Eq.~\eqref{eq:uw} over $s=1,2$ gives $U+W\le4(1+\epsilon_1)$, and together with Eq.~\eqref{eq:kappa},
\begin{align}
\sqrt{|I_2|}+\sqrt{|J_2|}&\le\sqrt{\tfrac18(\kappa_++\kappa_-)(U+W)}\nonumber\\
&\le\sqrt{\tfrac18\cdot2(1+\epsilon_2)\cdot4(1+\epsilon_1)}\nonumber\\
&=\sqrt{(1+\epsilon_1)(1+\epsilon_2)}.
\label{eq:bilocalproof}
\end{align}
For $\epsilon_1=\epsilon_2=\epsilon$ this bound is $1+\epsilon$, and two classical bits reach it with the strategy of Theorem~\ref{thm:biasbits}. This completes the proof.
\end{proof}

\subsection{\texorpdfstring{Proof of the finite-statistics bound~\eqref{eq:Delta}}{Proof of the finite-statistics bound}}
\label{app:proofFinite}

Here we derive the bound~\eqref{eq:Delta} on the distance between the matrix of relative frequencies and the matrix of probabilities, conditioned on the recorded inputs.

\begin{proof}
We fix an input string $\vec x$ and consider the $N_{\vec x}$ runs with this input. Let $p_{\vec x}$ be the vector of the probabilities $p(\vec a,b|\vec x)$, averaged over these runs, and $\hat p_{\vec x}$ the vector of relative frequencies. We regard the Euclidean distance $f=\|\hat p_{\vec x}-p_{\vec x}\|_2$ as a function of the outcomes of the independent runs. Changing the outcome of a single run moves one relative frequency up by $1/N_{\vec x}$ and another down by the same amount, so $f$ changes by at most $\sqrt2/N_{\vec x}$. The method of bounded differences \cite{McDiarmid1989} then gives
\begin{align}
{\rm Prob}\big[f\ge\mathbb{E}f+t\big]\le\exp\big(-N_{\vec x}t^2\big)
\label{eq:mcdiarmid}
\end{align}
for every $t>0$. The mean of $f$ is at most the square root of the mean of $f^2$. Each relative frequency is an average of $N_{\vec x}$ independent indicator variables, so its variance is at most its mean divided by $N_{\vec x}$. The means add up to one, and therefore $\mathbb{E}f^2\le1/N_{\vec x}$ and $\mathbb{E}f\le1/\sqrt{N_{\vec x}}$. Choosing $t=\sqrt{\ln(2^n/\gamma)/N_{\vec x}}$, we find that the bound
\begin{align}
\|\hat p_{\vec x}-p_{\vec x}\|_2\le\frac{1+\sqrt{\ln(2^n/\gamma)}}{\sqrt{N_{\vec x}}}
\label{eq:blockbound}
\end{align}
fails with probability at most $\gamma/2^n$. A union bound over the $2^n$ input strings shows that it holds for all of them with probability at least $1-\gamma$. The squared Frobenius norm of $\hat P-P$ is the sum of the squares of all entries, that is, the sum of $\|\hat p_{\vec x}-p_{\vec x}\|_2^2$ over the input strings, and this gives Eq.~\eqref{eq:Delta}. Finally, Weyl's inequality \cite{Bhatia1997} states that $\sigma_3(\hat P)\le\sigma_3(P)+\|\hat P-P\|$, where $\|\cdot\|$ is the operator norm, which never exceeds the Frobenius norm. If $P$ has rank at most two, then $\sigma_3(P)=0$, and hence $\hat\sigma_3\le\Delta$. This completes the proof.
\end{proof}

\subsection{Proof of Proposition~\ref{prop:leak}}
\label{app:proofLeak}

Proposition~\ref{prop:leak} extends Theorem~\ref{thm:biasbits} to classical bits that leak into additional levels. The proof bounds the budget of a single leaky bit and then applies Lemma~\ref{lem:budget}.

\begin{proof}
Consider one leaky bit with regular levels $1$ and $2$ and additional levels $k\ge3$, and let $p_x\le p$ be its leakage probability for input $x$. As in the proof of Theorem~\ref{thm:memory}, its link operator is diagonal with entries $f_{x,k}$, and by Eq.~\eqref{eq:classsum} its budget is $2\sum_k\max_x|f_{x,k}|$. We bound the contributions of the additional and of the regular levels separately.

For an additional level, $|f_{x,k}|\le p(+1,k|x)+p(-1,k|x)$, and these probabilities add up to $p_x$ when summed over $k\ge3$. A maximum over the two inputs is at most the sum over both, so
\begin{align}
\sum_{k\ge3}\max_x|f_{x,k}|\le p_0+p_1\le2p .
\label{eq:leaklevels}
\end{align}
If there is only one additional level, the left side is a single maximum, and it is at most $\max_xp_x\le p$.

For the regular levels we follow the proof of Theorem~\ref{thm:biasbits}. The entries of all levels add up to the bias $t_x$, so that $f_{x,1}+f_{x,2}=t_x-L_x$, where $L_x=\sum_{k\ge3}f_{x,k}$ satisfies $|L_x|\le p_x$. The regular levels are occupied with probability $1-p_x$, so $|f_{x,1}|+|f_{x,2}|\le1-p_x$, and the difference $f_{x,1}-f_{x,2}$ obeys the same bound. Writing each regular entry as half the sum plus or minus half the difference, we obtain
\begin{align}
|f_{x,s}|\le\tfrac12\big(|t_x|+p_x+1-p_x\big)=\tfrac12\big(1+|t_x|\big)
\label{eq:leakentry}
\end{align}
for $s=1,2$. If both maxima over $x$ are attained at the same input, the regular part of the budget is $2(|f_{x,1}|+|f_{x,2}|)\le2$. Otherwise Eq.~\eqref{eq:leakentry} bounds it by $2(1+\epsilon)$. Adding Eq.~\eqref{eq:leaklevels}, the budget is at most $2(1+\epsilon+2p)$, or $2(1+\epsilon+p)$ for a single additional level, and Lemma~\ref{lem:budget} gives both bounds of the proposition.

To reach them, let each outer node, for input $x$, output $a=(-1)^x$ with probability $\tfrac12(1+\epsilon)$ and store it faithfully, in level $1$ for $a=+1$ and in level $2$ for $a=-1$. The other outcome, which occurs with probability $\tfrac12(1-\epsilon)$, is also stored faithfully, except that with probability $p$ the bit is placed in an additional level, level $3$ for $x=0$ and level $4$ for $x=1$. The bias is then $(-1)^x\epsilon$, the leakage probability is $p$ for each input, and the diagonals of the link operators are
\begin{align}
f_0&=\big(\tfrac{1+\epsilon}{2},\,-\tfrac{1-\epsilon}{2}+p,\,-p,\,0\big),\nonumber\\
f_1&=\big(\tfrac{1-\epsilon}{2}-p,\,-\tfrac{1+\epsilon}{2},\,0,\,p\big).
\label{eq:leakstrategy}
\end{align}
Their sum is $(1-p,-1+p,-p,p)$ and their difference is $(\epsilon+p,\epsilon+p,-p,-p)$, so $\alpha_+=2$ and $\alpha_-=2\epsilon+4p$. As for the trit in Appendix~\ref{app:strategies}, the central node reads the signs of the diagonal entries of $\bigotimes_iF^i_+$ and of $\bigotimes_iF^i_-$, which gives $I_n=1$ and $J_n=(\epsilon+2p)^n$, and hence $\mathcal{S}_n=1+\epsilon+2p$. With a single additional level, only input $x=0$ leaks, into level $3$, and the same steps give $\alpha_-=2\epsilon+2p$ and $\mathcal{S}_n=1+\epsilon+p$. This requires $p\le\tfrac12(1-\epsilon)$ and completes the proof.
\end{proof}

\subsection{Proof of Proposition~\ref{prop:drift}}
\label{app:proofDrift}

Proposition~\ref{prop:drift} bounds both bilocal certificates for devices that drift and bits that leak. The proof compares the observed distribution with a distribution that obeys all assumptions, and uses that both certificates change continuously with the distribution.

\begin{proof}
Let $P$ be the observed distribution, averaged over all runs, and let $P_{\rm dom}$ be the distribution of the fixed strategy. For every input string, $P$ is the average over the runs of the distributions $P_r$ of the individual runs. The total variation distance is convex, so the distance between $P$ and $P_{\rm dom}$ is at most the average of the distances between $P_r$ and $P_{\rm dom}$, which is at most $q$. The bias of an outcome is a difference of two marginal probabilities, so it changes by at most the $\ell_1$ distance between the distributions, which is twice their total variation distance. The biases of the fixed strategy are therefore at most $\epsilon_q=\epsilon+2q$.

Next we remove the leakage. Let $G$ be the distribution obtained from $P_{\rm dom}$ when the classical bit, whenever it would occupy an additional level, is placed in level $1$ instead. The outer outcomes are unchanged, so $G$ has the same biases, and it describes a genuine classical bit and an arbitrary two-level memory that satisfy (A1) and (A2). Theorem~\ref{thm:bilocal} therefore gives $\sqrt{|I_G|}+\sqrt{|J_G|}\le1+\epsilon_q$. The distributions $P_{\rm dom}$ and $G$ differ only in runs where the bit leaks, so for every input string their total variation distance is at most $p$. By the triangle inequality, the total variation distance between $P$ and $G$ is at most $p+q$.

The quantity $I_2$ is an average over the input strings of a sum of probabilities weighted by signs $\pm1$. Its change is therefore at most the average of the $\ell_1$ distances between the distributions, which is twice their total variation distance, so that $|I_2|\le|I_G|+2(p+q)$, and similarly for $J_2$. Using $\sqrt{y+z}\le\sqrt y+\sqrt z$ for nonnegative numbers, we obtain
\begin{align}
\mathcal{S}_2&\le\sqrt{|I_G|}+\sqrt{|J_G|}+2\sqrt{2(p+q)}\nonumber\\
&\le1+\epsilon_q+2\sqrt{2(p+q)},
\label{eq:driftproof}
\end{align}
which is Eq.~\eqref{eq:driftS}.

For the rank test, let $P^{(i)}$ be arranged as in Eq.~\eqref{eq:datamatrix} with the classical bit as link $i$. The matrix of $P_{\rm dom}$ splits into the part in which the bit occupies its regular levels and a leaked part $L$. By Eq.~\eqref{eq:rankclassical} the first part has rank at most two. Each row of $L$ is a sum, over the additional levels $s$, of $p_i(a_i,s|x_i)$ times the probabilities $r_s$. For each of the two inputs of the other link, these probabilities form a distribution whose Euclidean length is at most one, so the length of a row is at most $\sqrt2$ times its leaked weight. The leaked weights of a given input add up to at most $p$, and summing the squares over the four rows gives $\|L\|_F\le2p$. It remains to compare $P$ with $P_{\rm dom}$. Their difference consists of four blocks, one for each input string. In each block the positive entries add up to the total variation distance, which is at most $q$, and so do the negative entries. The Euclidean length of a vector of nonnegative numbers is at most their sum, so each block has squared length at most $q^2+q^2=2q^2$, and the four blocks give a Frobenius norm of at most $2\sqrt2\,q$. Weyl's inequality \cite{Bhatia1997} applied to the rank-two part plus the remainder now gives
\begin{align}
\sigma_3\big(P^{(i)}\big)\le\|L\|_F+2\sqrt2\,q\le2p+2\sqrt2\,q,
\label{eq:driftrankproof}
\end{align}
which is Eq.~\eqref{eq:driftrank}. This completes the proof.
\end{proof}

\section{Optimal strategies}
\label{app:strategies}

This appendix gives the strategies that reach the bounds of Theorems~\ref{thm:memory} and \ref{thm:pairing}, as referred to in Sec.~\ref{sec:memory}.

We begin with classical memories. For $d=2$, each outer node outputs a uniformly random outcome $a_i$ and stores it in its bit, whatever its input. For both inputs the bit then holds state $1$ with probability $\tfrac12$ after outcome $+1$ and state $2$ with probability $\tfrac12$ after outcome $-1$, so that
\begin{align}
F^i_0=F^i_1=\tfrac12\sigma_z ,\qquad F^i_+=\sigma_z ,\qquad F^i_-=0 .
\label{eq:bitstore}
\end{align}
The central node outputs $B^{(0)}=\sigma_z^{\otimes n}$, which is the product of all stored outcomes, and $B^{(1)}=\id$. Equation~\eqref{eq:Ipm} gives $I_n=2^{-n}\tr[\sigma_z^{\otimes n}\sigma_z^{\otimes n}]=2^{-n}\cdot2^n=1$, while $J_n=0$, so $\mathcal{S}_n=1$.

For $d=3$, outer node $i$ again outputs a uniformly random $a_i$, but now uses the third state to record part of its input. It stores state $1$ when $a_i=+1$, state $2$ when $a_i=-1$ and $x_i=0$, and state $3$ when $a_i=-1$ and $x_i=1$. Each of these events has probability $\tfrac12$ for the given input, so the diagonals of the link operators are $f_0=\tfrac12(1,-1,0)$ and $f_1=\tfrac12(1,0,-1)$. Their sum and difference are
\begin{align}
f_0+f_1&=\big(1,-\tfrac12,-\tfrac12\big),\nonumber\\
f_0-f_1&=\big(0,-\tfrac12,\tfrac12\big),
\label{eq:trit}
\end{align}
which gives $\alpha_+=1+\tfrac12+\tfrac12=2$ and $\alpha_-=0+\tfrac12+\tfrac12=1$. The central node sets $B^{(0)}$ equal to the sign of each diagonal entry of $\bigotimes_iF^i_+$, and $B^{(1)}$ equal to the sign of each diagonal entry of $\bigotimes_iF^i_-$. Both are functions of the same classical data, so they are read from one measurement. With this choice each trace in Eqs.~\eqref{eq:Ipm} and \eqref{eq:Jpm} equals the corresponding trace norm, and
\begin{align}
I_n=2^{-n}\cdot2^n=1 ,\qquad J_n=2^{-n}\cdot1^n=2^{-n}.
\label{eq:tritIJ}
\end{align}
Hence $\mathcal{S}_n=1+(2^{-n})^{1/n}=\tfrac32$. For $d\ge4$, each particle stores the pair $(x_i,a_i)$. The central node then knows all inputs and outcomes, outputs $B^{(0)}=\prod_ia_i$ and $B^{(1)}=(-1)^{\sum_ix_i}\prod_ia_i$, and reaches $I_n=J_n=1$.

We turn to the pairing theorem, and consider first even $k$. Every qubit link starts in the maximally mixed state and uses the measurements $\vec a_x=[\hat z+(-1)^x\hat x]/\sqrt2$. By Eqs.~\eqref{eq:Fplusqubit} and \eqref{eq:Fminusqubit} with $\vec r_i=0$, this gives $F_+=\sigma_z/\sqrt2$ and $F_-=\sigma_x/\sqrt2$. Every bit link outputs a uniformly random outcome. For $x=0$ it stores the outcome, which gives $F_0=\tfrac12\sigma_z$ as above. For $x=1$ it stores a fresh random bit that is independent of the outcome, so both outcomes leave the same state and $F_1=0$. Hence $F_\pm=\tfrac12\sigma_z$ on every bit link. The central node reads
\begin{align}
B^{(0)}&=\sigma_z^{\otimes k}\otimes\sigma_z^{\otimes(n-k)},
\label{eq:B0tight}\\
B^{(1)}&=\sigma_x^{\otimes k}\otimes\sigma_z^{\otimes(n-k)},
\label{eq:B1tight}
\end{align}
which differ only on the $k$ qubit sites. There $\sigma_z$ and $\sigma_x$ anticommute, and an even number of such sites makes the two parities commute. Each qubit contributes the factor $\tr[\sigma_z\sigma_z]/\sqrt2=\sqrt2$ to the traces and each bit the factor $\tr[\sigma_z\sigma_z]/2=1$, so $I_n=J_n=2^{-n}(\sqrt2)^k=2^{k/2-n}$, and
\begin{align}
\mathcal{S}_n=2\cdot2^{\frac{k}{2n}-1}=2^{k/(2n)} .
\label{eq:pairtight}
\end{align}
For odd $k$, one of the qubits is operated as a classical bit, by storing it in the eigenbasis of $\sigma_z$, and the same protocol gives $2^{(k-1)/(2n)}$. Exact simulations of the sequential process, including the projection postulate and the classical updates, reproduce these values.

\section{Relaying central nodes}
\label{app:relay}

This appendix supports the remark of Sec.~\ref{sec:equiv} that relaying, rather than time itself, lets a node be strongly correlated with both its past and its future. A joint measurement not only reveals correlations of the past, it also prepares the particles for the future. Let the two particles of the bilocal network be measured again at a time $t_3$, with observables $\tilde A_x$ and $\tilde C_z$, as in Fig.~\ref{fig:scheme}(c). Let $\SP$ be the value of $\mathcal{S}_2$ for the past triple $(a,b,c)$ and $\SF$ its value for the future triple $(\tilde a,b,\tilde c)$. A node that does not relay cannot pass anything from the past link to the future link, so every correlation between its particles and the measurements at $t_3$ must already be present when the particles are distributed. The most general model of such a node therefore receives each particle from a source that also prepares a system measured at $t_1$ and a system measured at $t_3$, that is, from a tripartite source. The following proposition compares a central node that relays its particles with such a node.

\begin{proposition}
With qubits, a nondemolition Bell state measurement at $t_2$ and measurement directions in the $x$-$z$ plane, a relaying central node reaches $\SP=\SF=\sqrt2$ for all initial states. A central node that receives one qubit from each of two tripartite sources and does not relay it obeys $\SP+\SF\le2$.
\label{prop:relay}
\end{proposition}

\begin{proof}
Consider first the relaying node. The value $\SP=\sqrt2$ follows from Proposition~\ref{prop:bias}(iii) with $n=2$, which holds for all initial states. For the future we label the Bell states by the outcome $b=(b_0,b_1)$, where $(-1)^{b_0}$ is the value of $\sigma_z\otimes\sigma_z$ and $(-1)^{b_1}$ that of $\sigma_x\otimes\sigma_x$. Each Bell state is a common eigenvector of the three operators $\sigma_k\otimes\sigma_k$, and its projector can be written as
\begin{align}
\ket{\Phi_b}\bra{\Phi_b}=\tfrac14\Big(\id\otimes\id+\sum_kT_b^{kk}\,\sigma_k\otimes\sigma_k\Big),
\label{eq:bellpauli}
\end{align}
with the eigenvalues collected in the diagonal matrices
\begin{align}
T_{00}&={\rm diag}(1,-1,1),&T_{01}&={\rm diag}(-1,1,1),\nonumber\\
T_{10}&={\rm diag}(1,1,-1),&T_{11}&={\rm diag}(-1,-1,-1).
\label{eq:Tb}
\end{align}
After outcome $b$ the particles are in $\ket{\Phi_b}$, whatever happened at $t_1$. Only the terms with $k=l$ survive in $\bra{\Phi_b}\sigma_k\otimes\sigma_l\ket{\Phi_b}$, so measuring $\tilde{\vec a}_x\cdot\vec\sigma$ and $\tilde{\vec c}_z\cdot\vec\sigma$ at $t_3$ gives the correlator $\tilde{\vec a}_x^{\,T}T_b\tilde{\vec c}_z$, and
\begin{align}
\avg{\tilde A_xB^{(j)}\tilde C_z}=\sum_b(-1)^{b_j}p(b)\,\tilde{\vec a}_x^{\,T}T_b\tilde{\vec c}_z .
\label{eq:future}
\end{align}
It remains to find $p(b)$. At $t_1$ the particles are measured along unit vectors $\vec a$ and $\vec c$, and the outcomes $a,c=\pm1$ leave them in the states $\tfrac12(\id+a\,\vec a\cdot\vec\sigma)$ and $\tfrac12(\id+c\,\vec c\cdot\vec\sigma)$. Taking the trace with Eq.~\eqref{eq:bellpauli}, the Pauli matrices are traceless and only the terms $\sigma_k\otimes\sigma_k$ meet a matching term, so the probability of $b$ given $a$ and $c$ is $\tfrac14(1+ac\,\vec a^{\,T}T_b\vec c)$. The outcomes occur with probabilities $\tfrac12(1+a\,\vec a\cdot\vec r_1)$ and $\tfrac12(1+c\,\vec c\cdot\vec r_2)$, where $\vec r_1$ and $\vec r_2$ are the initial Bloch vectors. The averages of $a$ and $c$ are therefore $\vec a\cdot\vec r_1$ and $\vec c\cdot\vec r_2$, and
\begin{align}
p(b)=\tfrac14\big[1+(\vec a\cdot\vec r_1)(\vec c\cdot\vec r_2)\,\vec a^{\,T}T_b\vec c\big].
\label{eq:pb}
\end{align}
We insert Eq.~\eqref{eq:pb} into Eq.~\eqref{eq:future} and treat its two parts in turn. The constant part $\tfrac14$ produces the matrices
\begin{align}
\tfrac14\sum_b(-1)^{b_0}T_b&={\rm diag}(0,0,1),\nonumber\\
\tfrac14\sum_b(-1)^{b_1}T_b&={\rm diag}(1,0,0),
\label{eq:Tsums}
\end{align}
as one checks entry by entry from Eq.~\eqref{eq:Tb}. It therefore gives the correlators $\tilde a^z_x\tilde c^z_z$ for $j=0$ and $\tilde a^x_x\tilde c^x_z$ for $j=1$, which do not depend on the initial states. The second part contains the sums $\sum_b(-1)^{b_j}T_b^{kk}T_b^{ll}$. For $k=l$ the product is one and the signed sum vanishes. For $k\ne l$ the same entry-by-entry check shows that the sum is nonzero only for $\{k,l\}=\{x,y\}$ when $j=0$ and for $\{k,l\}=\{y,z\}$ when $j=1$. Every surviving term thus contains the $y$ component of one of the measurement directions, and it vanishes for directions in the $x$-$z$ plane. The future correlators have the same form as the past ones, and the same choice of directions gives $\SF=\sqrt2$.

Consider next the nonrelaying node. Let the first source prepare a state $\sigma_1$ on $\mathcal{H}_A\otimes\mathbb{C}^2\otimes\mathcal{H}_{\tilde A}$. System $A$ is measured at $t_1$, the middle qubit $B$ goes to the central node, and system $\tilde A$ is measured at $t_3$. On the middle qubit we define the steered operators
\begin{align}
X_\pm&=\tr_{A\tilde A}\big[(O_\pm\otimes\id\otimes\id)\,\sigma_1\big],\nonumber\\
\tilde X_\pm&=\tr_{A\tilde A}\big[(\id\otimes\id\otimes\tilde O_\pm)\,\sigma_1\big],
\label{eq:Xsteer}
\end{align}
with $O_\pm=A_0\pm A_1$ and $\tilde O_\pm=\tilde A_0\pm\tilde A_1$, and similarly $Y_\pm$ and $\tilde Y_\pm$ for the second source. The first steps of the proof of Lemma~\ref{lem:budget}, with $n=2$, give $\sqrt{|I_2|}\le\tfrac12(\|X_+\|_1\|Y_+\|_1)^{1/2}$ and $\sqrt{|J_2|}\le\tfrac12(\|X_-\|_1\|Y_-\|_1)^{1/2}$ for the past, and the same with tildes for the future. Adding the four square roots and applying the Cauchy-Schwarz inequality to the four terms, we find
\begin{align}
\SP+\SF\le\tfrac12\sqrt{\Xi_X\,\Xi_Y},
\label{eq:hubbound}
\end{align}
where $\Xi_X=\|X_+\|_1+\|X_-\|_1+\|\tilde X_+\|_1+\|\tilde X_-\|_1$ and $\Xi_Y$ is defined in the same way. We now show that $\Xi_X\le4$, and the same argument gives $\Xi_Y\le4$.

The trace norm of a Hermitian operator is the largest value of its trace with an operator $C$ that satisfies $-\id\le C\le\id$. Hence $\|X_\pm\|_1$ is the largest value of $\avg{O_\pm\otimes C}$ in the reduced state $\omega_{AB}$ of $A$ and the middle qubit, and
\begin{align}
&\|X_+\|_1+\|X_-\|_1\nonumber\\
&=\max_{C,C'}\avg{(A_0+A_1)\otimes C+(A_0-A_1)\otimes C'}\nonumber\\
&=\max_{C,C'}\avg{A_0\otimes(C+C')+A_1\otimes(C-C')}.
\label{eq:chshform}
\end{align}
The last expression is a CHSH expression with the observables $C$ and $C'$ on the middle qubit, so $\|X_+\|_1+\|X_-\|_1$ is at most the largest CHSH value of $\omega_{AB}$. In the same way, $\|\tilde X_+\|_1+\|\tilde X_-\|_1$ is at most the largest CHSH value of $\omega_{B\tilde A}$. Jordan's lemma \cite{Pironio2009} decomposes each pair of dichotomic observables, $A_0,A_1$ and $\tilde A_0,\tilde A_1$, into blocks of dimension at most two. The state restricted to a pair of blocks is a three-qubit state $\omega$, and by the triangle inequality $\Xi_X$ is at most an average of ${\rm CHSH}_{\max}(\omega_{AB})+{\rm CHSH}_{\max}(\omega_{B\tilde A})$ over such three-qubit states. By the Horodecki criterion \cite{Horodecki1995}, the largest CHSH value of a two-qubit state is $2\sqrt{\mathcal M}$, where $\mathcal M$ is the sum of the two largest eigenvalues of $T^TT$ and $T$ is the correlation matrix of the pair.

For a three-qubit state and a unit vector $\vec u$ on the middle qubit, let $f(\vec u)=\|T_{AB}\vec u\|^2$ and $g(\vec u)=\|T^T_{B\tilde A}\vec u\|^2$. Then $\mathcal M_{AB}$ is the largest value of $f(\vec p_1)+f(\vec p_2)$ over orthonormal pairs, and this value does not depend on which orthonormal basis of the optimal plane is used. The same holds for $\mathcal M_{B\tilde A}$ and $g$. The main step is to show that $f$ and $g$ cannot both be large in orthogonal directions. For $\vec u\perp\vec w$, the six operators $\sigma_k\otimes\vec u\cdot\vec\sigma\otimes\id$ and $\id\otimes\vec w\cdot\vec\sigma\otimes\sigma_k$, with $k=x,y,z$, anticommute pairwise. Correlation complementarity \cite{Kurzynski2011} then bounds the sum of their squared expectation values by one, which reads
\begin{align}
f(\vec u)+g(\vec w)\le1\qquad\text{for }\vec u\perp\vec w .
\label{eq:complement}
\end{align}
Two planes through the origin in three dimensions always share a unit vector $\vec n$, so the two optimal planes can be written as ${\rm span}(\vec n,\vec p)$ and ${\rm span}(\vec n,\vec q)$ with $\vec p,\vec q\perp\vec n$. Pairing orthogonal vectors and using Eq.~\eqref{eq:complement} twice, we obtain
\begin{align}
\mathcal M_{AB}+\mathcal M_{B\tilde A}&=\big[f(\vec n)+g(\vec q)\big]+\big[f(\vec p)+g(\vec n)\big]\nonumber\\
&\le2 .
\label{eq:Msum}
\end{align}
Finally, two nonnegative numbers satisfy $\sqrt y+\sqrt z\le\sqrt{2(y+z)}$, so
\begin{align}
&{\rm CHSH}_{\max}(\omega_{AB})+{\rm CHSH}_{\max}(\omega_{B\tilde A})\nonumber\\
&=2\big(\sqrt{\mathcal M_{AB}}+\sqrt{\mathcal M_{B\tilde A}}\big)\le2\sqrt{2\cdot2}=4 .
\label{eq:chshsum}
\end{align}
Therefore $\Xi_X\le4$, likewise $\Xi_Y\le4$, and Eq.~\eqref{eq:hubbound} gives $\SP+\SF\le\tfrac12\sqrt{16}=2$. This completes the proof.
\end{proof}

The bound for nonrelaying nodes expresses the monogamy of Bell correlations among three qubits \cite{Scarani2001,Toner2009,Kurzynski2011,Qin2015,Coffman2000}, and Eq.~\eqref{eq:Msum} strengthens the trade-off of Ref.~\cite{Qin2015} for two pairs that share a qubit with independent measurements on it. Its value $2$ coincides with the macrorealist total. The relaying node escapes it because its two links are of different kinds. Towards the past it acts on temporal links, and towards the future it creates spacelike entanglement through its collapse, while the projective measurement erases every correlation between $t_1$ and $t_3$. Proposition~\ref{prop:relay} is therefore a contrast between nodes that relay their particles and nodes that do not, extending to networks the observation that single temporal links are not monogamous \cite{Brukner2004}.

\section{Numerical methods}
\label{app:numerics}

This appendix describes the numerical optimizations quoted in Secs.~\ref{sec:memory} and \ref{sec:imperfect}. All optimizations used a quasi-Newton method from many random starting points.
Qubit link operators were parametrized by a bias $t_x$ with $|t_x|\le\epsilon$ and a vector $\vec m_x$ in the unit ball, and classical bits by a bias and a Bloch vector along $\hat z$. Central measurements were parametrized by unitaries $e^{iH}$, with Hermitian $H$, followed by projective measurements with every partition of ranks, including outcomes that never occur, or by Naimark dilations with an ancillary qubit for general POVMs. Central measurements with input were parametrized by two independent dichotomic observables. Proposition~\ref{prop:leak} was checked by linear programming over classical strategies with one, two and three additional levels. For a qubit together with a leaky bit, unbiased qubit link operators, unbiased bits with three or four levels and leakage at most $p$, and a qubit measurement for each state of the bit were optimized from many random starting points, which gave the values quoted in Sec.~\ref{subsec:drift}. Part (ii) of Theorem~\ref{thm:rank} was tested on $500$ random bilocal models with a link of rank two, and the explicit classical model reproduced the data to machine precision in every case. The ranks quoted for the protocol with a randomly chosen pair were obtained from the exact distributions for $n=2$, $3$ and $4$. The finite-statistics simulations of Sec.~\ref{subsec:finite} draw the inputs uniformly at random, sample multinomial counts from the exact distributions for each input string, and evaluate both certificates.

For unbiased outcomes and a fixed central measurement, the optima agree with Eq.~\eqref{eq:pairing} to five digits for $n\le3$ and every $k$. For $n=4$, with fewer iterations, they lie below the bound by at most $3\times10^{-4}$ for $k=1,\dots,4$. With a central input, the optima agree with Eq.~\eqref{eq:input} to five digits for every configuration with $n\le3$. For the bilocal network with biases $\epsilon\in\{0.05,0.1,0.2,0.3,0.4,0.6\}$, two bits and a qubit with a bit both reach exactly $1+\epsilon$, in agreement with Theorems~\ref{thm:biasbits} and \ref{thm:bilocal}, and two qubits reach $\max\{\sqrt2,1+\epsilon\}$. Temporal links with projective measurements in local dimensions $d=2,3,4$ gave $\sqrt2$, in agreement with Theorem~\ref{thm:tsirelson}. For unbiased qutrit links, maximizing the budget $\alpha_++\alpha_-$ gives $1+\sqrt5$, so Lemma~\ref{lem:budget} bounds qutrits by $(1+\sqrt5)/2$, while the best protocol found reaches $1.5273$. For $n=3$, spacelike stars with arbitrary pure or mixed two-qubit sources, outer measurements of any rank and arbitrary central POVMs never exceeded $2^{1/3}$, which extends Theorem~\ref{thm:pairing} numerically beyond maximally entangled and temporal links. No run exceeded any of the bounds stated in this paper.

\bibliography{refs}

@article{Bell1964,
  author = {Bell, J. S.},
  title = {On the {E}instein {P}odolsky {R}osen paradox},
  journal = {Physics Physique Fizika},
  volume = {1},
  pages = {195},
  year = {1964},
  doi = {10.1103/PhysicsPhysiqueFizika.1.195},
  url = {https://doi.org/10.1103/PhysicsPhysiqueFizika.1.195}
}

@article{CHSH1969,
  author = {Clauser, John F. and Horne, Michael A. and Shimony, Abner and Holt, Richard A.},
  title = {Proposed experiment to test local hidden-variable theories},
  journal = {Phys. Rev. Lett.},
  volume = {23},
  pages = {880},
  year = {1969},
  doi = {10.1103/PhysRevLett.23.880},
  url = {https://doi.org/10.1103/PhysRevLett.23.880}
}

@article{Brunner2014,
  author = {Brunner, Nicolas and Cavalcanti, Daniel and Pironio, Stefano and Scarani, Valerio and Wehner, Stephanie},
  title = {Bell nonlocality},
  journal = {Rev. Mod. Phys.},
  volume = {86},
  pages = {419},
  year = {2014},
  doi = {10.1103/RevModPhys.86.419},
  url = {https://doi.org/10.1103/RevModPhys.86.419}
}

@article{Tsirelson1980,
  author = {Cirel'son, B. S.},
  title = {Quantum generalizations of {B}ell's inequality},
  journal = {Lett. Math. Phys.},
  volume = {4},
  pages = {93},
  year = {1980},
  doi = {10.1007/BF00417500},
  url = {https://doi.org/10.1007/BF00417500}
}

@article{Branciard2010,
  author = {Branciard, Cyril and Gisin, Nicolas and Pironio, Stefano},
  title = {Characterizing the nonlocal correlations created via entanglement swapping},
  journal = {Phys. Rev. Lett.},
  volume = {104},
  pages = {170401},
  year = {2010},
  doi = {10.1103/PhysRevLett.104.170401},
  url = {https://doi.org/10.1103/PhysRevLett.104.170401}
}

@article{Branciard2012,
  author = {Branciard, Cyril and Rosset, Denis and Gisin, Nicolas and Pironio, Stefano},
  title = {Bilocal versus nonbilocal correlations in entanglement-swapping experiments},
  journal = {Phys. Rev. A},
  volume = {85},
  pages = {032119},
  year = {2012},
  doi = {10.1103/PhysRevA.85.032119},
  url = {https://doi.org/10.1103/PhysRevA.85.032119}
}

@article{Fritz2012,
  author = {Fritz, Tobias},
  title = {Beyond {B}ell's theorem: correlation scenarios},
  journal = {New J. Phys.},
  volume = {14},
  pages = {103001},
  year = {2012},
  doi = {10.1088/1367-2630/14/10/103001},
  url = {https://doi.org/10.1088/1367-2630/14/10/103001}
}

@article{Renou2019,
  author = {Renou, Marc-Olivier and B\"aumer, Elisa and Boreiri, Sadra and Brunner, Nicolas and Gisin, Nicolas and Beigi, Salman},
  title = {Genuine quantum nonlocality in the triangle network},
  journal = {Phys. Rev. Lett.},
  volume = {123},
  pages = {140401},
  year = {2019},
  doi = {10.1103/PhysRevLett.123.140401},
  url = {https://doi.org/10.1103/PhysRevLett.123.140401}
}

@article{Tavakoli2022,
  author = {Tavakoli, Armin and Pozas-Kerstjens, Alejandro and Luo, Ming-Xing and Renou, Marc-Olivier},
  title = {Bell nonlocality in networks},
  journal = {Rep. Prog. Phys.},
  volume = {85},
  pages = {056001},
  year = {2022},
  doi = {10.1088/1361-6633/ac41bb},
  url = {https://doi.org/10.1088/1361-6633/ac41bb}
}

@article{Gisin2017,
  author = {Gisin, Nicolas and Mei, Quanxin and Tavakoli, Armin and Renou, Marc Olivier and Brunner, Nicolas},
  title = {All entangled pure quantum states violate the bilocality inequality},
  journal = {Phys. Rev. A},
  volume = {96},
  pages = {020304},
  year = {2017},
  doi = {10.1103/PhysRevA.96.020304},
  url = {https://doi.org/10.1103/PhysRevA.96.020304}
}

@article{Saunders2017,
  author = {Saunders, Dylan J. and Bennet, Adam J. and Branciard, Cyril and Pryde, Geoff J.},
  title = {Experimental demonstration of nonbilocal quantum correlations},
  journal = {Sci. Adv.},
  volume = {3},
  pages = {e1602743},
  year = {2017},
  doi = {10.1126/sciadv.1602743},
  url = {https://doi.org/10.1126/sciadv.1602743}
}

@article{Carvacho2017,
  author = {Carvacho, Gonzalo and Andreoli, Francesco and Santodonato, Luca and Bentivegna, Marco and Chaves, Rafael and Sciarrino, Fabio},
  title = {Experimental violation of local causality in a quantum network},
  journal = {Nat. Commun.},
  volume = {8},
  pages = {14775},
  year = {2017},
  doi = {10.1038/ncomms14775},
  url = {https://doi.org/10.1038/ncomms14775}
}

@article{LeggettGarg1985,
  author = {Leggett, A. J. and Garg, Anupam},
  title = {Quantum mechanics versus macroscopic realism: Is the flux there when nobody looks?},
  journal = {Phys. Rev. Lett.},
  volume = {54},
  pages = {857},
  year = {1985},
  doi = {10.1103/PhysRevLett.54.857},
  url = {https://doi.org/10.1103/PhysRevLett.54.857}
}

@article{Emary2014,
  author = {Emary, Clive and Lambert, Neill and Nori, Franco},
  title = {{L}eggett-{G}arg inequalities},
  journal = {Rep. Prog. Phys.},
  volume = {77},
  pages = {016001},
  year = {2014},
  doi = {10.1088/0034-4885/77/1/016001},
  url = {https://doi.org/10.1088/0034-4885/77/1/016001}
}

@article{Vitagliano2023,
  author = {Vitagliano, Giuseppe and Budroni, Costantino},
  title = {{L}eggett-{G}arg macrorealism and temporal correlations},
  journal = {Phys. Rev. A},
  volume = {107},
  pages = {040101},
  year = {2023},
  doi = {10.1103/PhysRevA.107.040101},
  url = {https://doi.org/10.1103/PhysRevA.107.040101}
}

@misc{Brukner2004,
  author = {Brukner, {\v{C}}aslav and Taylor, Samuel and Cheung, Sancho and Vedral, Vlatko},
  title = {Quantum entanglement in time},
  year = {2004},
  eprint = {quant-ph/0402127},
  archivePrefix = {arXiv},
  doi = {10.48550/arXiv.quant-ph/0402127},
  url = {https://arxiv.org/abs/quant-ph/0402127}
}

@article{Fritz2010,
  author = {Fritz, Tobias},
  title = {Quantum correlations in the temporal {C}lauser-{H}orne-{S}himony-{H}olt ({CHSH}) scenario},
  journal = {New J. Phys.},
  volume = {12},
  pages = {083055},
  year = {2010},
  doi = {10.1088/1367-2630/12/8/083055},
  url = {https://doi.org/10.1088/1367-2630/12/8/083055}
}

@article{Budroni2013,
  author = {Budroni, Costantino and Moroder, Tobias and Kleinmann, Matthias and G\"uhne, Otfried},
  title = {Bounding temporal quantum correlations},
  journal = {Phys. Rev. Lett.},
  volume = {111},
  pages = {020403},
  year = {2013},
  doi = {10.1103/PhysRevLett.111.020403},
  url = {https://doi.org/10.1103/PhysRevLett.111.020403}
}

@article{Kofler2013,
  author = {Kofler, Johannes and Brukner, {\v{C}}aslav},
  title = {Condition for macroscopic realism beyond the {L}eggett-{G}arg inequalities},
  journal = {Phys. Rev. A},
  volume = {87},
  pages = {052115},
  year = {2013},
  doi = {10.1103/PhysRevA.87.052115},
  url = {https://doi.org/10.1103/PhysRevA.87.052115}
}

@article{Chen2014,
  author = {Chen, Yueh-Nan and Li, Che-Ming and Lambert, Neill and Chen, Shin-Liang and Ota, Yukihiro and Chen, Guang-Yin and Nori, Franco},
  title = {Temporal steering inequality},
  journal = {Phys. Rev. A},
  volume = {89},
  pages = {032112},
  year = {2014},
  doi = {10.1103/PhysRevA.89.032112},
  url = {https://doi.org/10.1103/PhysRevA.89.032112}
}

@article{Fitzsimons2015,
  author = {Fitzsimons, Joseph F. and Jones, Jonathan A. and Vedral, Vlatko},
  title = {Quantum correlations which imply causation},
  journal = {Sci. Rep.},
  volume = {5},
  pages = {18281},
  year = {2015},
  doi = {10.1038/srep18281},
  url = {https://doi.org/10.1038/srep18281}
}

@article{Costa2018,
  author = {Costa, Fabio and Ringbauer, Martin and Goggin, Michael E. and White, Andrew G. and Fedrizzi, Alessandro},
  title = {Unifying framework for spatial and temporal quantum correlations},
  journal = {Phys. Rev. A},
  volume = {98},
  pages = {012328},
  year = {2018},
  doi = {10.1103/PhysRevA.98.012328},
  url = {https://doi.org/10.1103/PhysRevA.98.012328}
}

@article{Marletto2021,
  author = {Marletto, Chiara and Vedral, Vlatko and Virz\`i, Salvatore and Avella, Alessio and Piacentini, Fabrizio and Gramegna, Marco and Degiovanni, Ivo Pietro and Genovese, Marco},
  title = {Temporal teleportation with pseudo-density operators: How dynamics emerges from temporal entanglement},
  journal = {Sci. Adv.},
  volume = {7},
  pages = {eabe4742},
  year = {2021},
  doi = {10.1126/sciadv.abe4742},
  url = {https://doi.org/10.1126/sciadv.abe4742}
}

@article{Zukowski1993,
  author = {\.Zukowski, M. and Zeilinger, A. and Horne, M. A. and Ekert, A. K.},
  title = {``{E}vent-ready-detectors'' {B}ell experiment via entanglement swapping},
  journal = {Phys. Rev. Lett.},
  volume = {71},
  pages = {4287},
  year = {1993},
  doi = {10.1103/PhysRevLett.71.4287},
  url = {https://doi.org/10.1103/PhysRevLett.71.4287}
}

@article{Pan1998,
  author = {Pan, Jian-Wei and Bouwmeester, Dik and Weinfurter, Harald and Zeilinger, Anton},
  title = {Experimental entanglement swapping: Entangling photons that never interacted},
  journal = {Phys. Rev. Lett.},
  volume = {80},
  pages = {3891},
  year = {1998},
  doi = {10.1103/PhysRevLett.80.3891},
  url = {https://doi.org/10.1103/PhysRevLett.80.3891}
}

@article{Peres2000,
  author = {Peres, Asher},
  title = {Delayed choice for entanglement swapping},
  journal = {J. Mod. Opt.},
  volume = {47},
  pages = {139},
  year = {2000},
  doi = {10.1080/09500340008244032},
  url = {https://doi.org/10.1080/09500340008244032}
}

@article{Ma2012,
  author = {Ma, Xiao-song and Zotter, Stefan and Kofler, Johannes and Ursin, Rupert and Jennewein, Thomas and Brukner, {\v{C}}aslav and Zeilinger, Anton},
  title = {Experimental delayed-choice entanglement swapping},
  journal = {Nat. Phys.},
  volume = {8},
  pages = {479},
  year = {2012},
  doi = {10.1038/nphys2294},
  url = {https://doi.org/10.1038/nphys2294}
}

@article{Megidish2013,
  author = {Megidish, E. and Halevy, A. and Shacham, T. and Dvir, T. and Dovrat, L. and Eisenberg, H. S.},
  title = {Entanglement swapping between photons that have never coexisted},
  journal = {Phys. Rev. Lett.},
  volume = {110},
  pages = {210403},
  year = {2013},
  doi = {10.1103/PhysRevLett.110.210403},
  url = {https://doi.org/10.1103/PhysRevLett.110.210403}
}

@article{Horodecki1995,
  author = {Horodecki, R. and Horodecki, P. and Horodecki, M.},
  title = {Violating {B}ell inequality by mixed spin-$\frac{1}{2}$ states: necessary and sufficient condition},
  journal = {Phys. Lett. A},
  volume = {200},
  pages = {340},
  year = {1995},
  doi = {10.1016/0375-9601(95)00214-N},
  url = {https://doi.org/10.1016/0375-9601(95)00214-N}
}

@article{Scarani2001,
  author = {Scarani, Valerio and Gisin, Nicolas},
  title = {Quantum communication between {N} partners and {B}ell's inequalities},
  journal = {Phys. Rev. Lett.},
  volume = {87},
  pages = {117901},
  year = {2001},
  doi = {10.1103/PhysRevLett.87.117901},
  url = {https://doi.org/10.1103/PhysRevLett.87.117901}
}

@article{Toner2009,
  author = {Toner, Ben},
  title = {Monogamy of non-local quantum correlations},
  journal = {Proc. R. Soc. A},
  volume = {465},
  pages = {59},
  year = {2009},
  doi = {10.1098/rspa.2008.0149},
  url = {https://doi.org/10.1098/rspa.2008.0149}
}

@article{Kurzynski2011,
  author = {Kurzy\'nski, P. and Paterek, T. and Ramanathan, R. and Laskowski, W. and Kaszlikowski, D.},
  title = {Correlation complementarity yields {B}ell monogamy relations},
  journal = {Phys. Rev. Lett.},
  volume = {106},
  pages = {180402},
  year = {2011},
  doi = {10.1103/PhysRevLett.106.180402},
  url = {https://doi.org/10.1103/PhysRevLett.106.180402}
}

@article{Qin2015,
  author = {Qin, Hui-Hui and Fei, Shao-Ming and Li-Jost, Xianqing},
  title = {Trade-off relations of {B}ell violations among pairwise qubit systems},
  journal = {Phys. Rev. A},
  volume = {92},
  pages = {062339},
  year = {2015},
  doi = {10.1103/PhysRevA.92.062339},
  url = {https://doi.org/10.1103/PhysRevA.92.062339}
}

@article{Coffman2000,
  author = {Coffman, Valerie and Kundu, Joydip and Wootters, William K.},
  title = {Distributed entanglement},
  journal = {Phys. Rev. A},
  volume = {61},
  pages = {052306},
  year = {2000},
  doi = {10.1103/PhysRevA.61.052306},
  url = {https://doi.org/10.1103/PhysRevA.61.052306}
}

@article{Pironio2009,
  author = {Pironio, Stefano and Ac\'in, Antonio and Brunner, Nicolas and Gisin, Nicolas and Massar, Serge and Scarani, Valerio},
  title = {Device-independent quantum key distribution secure against collective attacks},
  journal = {New J. Phys.},
  volume = {11},
  pages = {045021},
  year = {2009},
  doi = {10.1088/1367-2630/11/4/045021},
  url = {https://doi.org/10.1088/1367-2630/11/4/045021}
}

@article{Knee2012,
  author = {Knee, George C. and Simmons, Stephanie and Gauger, Erik M. and Morton, John J. L. and Riemann, Helge and Abrosimov, Nikolai V. and Becker, Peter and Pohl, Hans-Joachim and Itoh, Kohei M. and Thewalt, Mike L. W. and Briggs, G. Andrew D. and Benjamin, Simon C.},
  title = {Violation of a {L}eggett-{G}arg inequality with ideal non-invasive measurements},
  journal = {Nat. Commun.},
  volume = {3},
  pages = {606},
  year = {2012},
  doi = {10.1038/ncomms1614},
  url = {https://doi.org/10.1038/ncomms1614}
}

@article{Wilde2012,
  author = {Wilde, Mark M. and Mizel, Ari},
  title = {Addressing the clumsiness loophole in a {L}eggett-{G}arg test of macrorealism},
  journal = {Found. Phys.},
  volume = {42},
  pages = {256},
  year = {2012},
  doi = {10.1007/s10701-011-9598-4},
  url = {https://doi.org/10.1007/s10701-011-9598-4}
}

@article{PalaciosLaloy2010,
  author = {Palacios-Laloy, Agustin and Mallet, Fran\c{c}ois and Nguyen, Fran\c{c}ois and Bertet, Patrice and Vion, Denis and Esteve, Daniel and Korotkov, Alexander N.},
  title = {Experimental violation of a {B}ell's inequality in time with weak measurement},
  journal = {Nat. Phys.},
  volume = {6},
  pages = {442},
  year = {2010},
  doi = {10.1038/nphys1641},
  url = {https://doi.org/10.1038/nphys1641}
}

@article{White2016,
  author = {White, T. C. and Mutus, J. Y. and Dressel, J. and Kelly, J. and Barends, R. and Jeffrey, E. and Sank, D. and Megrant, A. and Campbell, B. and Chen, Yu and Chen, Z. and Chiaro, B. and Dunsworth, A. and Hoi, I.-C. and Neill, C. and O'Malley, P. J. J. and Roushan, P. and Vainsencher, A. and Wenner, J. and Korotkov, A. N. and Martinis, John M.},
  title = {Preserving entanglement during weak measurement demonstrated with a violation of the {B}ell-{L}eggett-{G}arg inequality},
  journal = {npj Quantum Inf.},
  volume = {2},
  pages = {15022},
  year = {2016},
  doi = {10.1038/npjqi.2015.22},
  url = {https://doi.org/10.1038/npjqi.2015.22}
}

@article{Fullwood2026,
  author = {Fullwood, James and Li, Junxian},
  title = {Partial transpose as a space-time swap},
  journal = {Phys. Rev. A},
  volume = {113},
  pages = {012209},
  year = {2026},
  doi = {10.1103/glvk-ns5c},
  url = {https://doi.org/10.1103/glvk-ns5c}
}

@article{Tavakoli2014,
  author = {Tavakoli, Armin and Skrzypczyk, Paul and Cavalcanti, Daniel and Ac\'in, Antonio},
  title = {Nonlocal correlations in the star-network configuration},
  journal = {Phys. Rev. A},
  volume = {90},
  pages = {062109},
  year = {2014},
  doi = {10.1103/PhysRevA.90.062109},
  url = {https://doi.org/10.1103/PhysRevA.90.062109}
}

@article{Andreoli2017,
  author = {Andreoli, Francesco and Carvacho, Gonzalo and Santodonato, Luca and Chaves, Rafael and Sciarrino, Fabio},
  title = {Maximal qubit violation of n-locality inequalities in a star-shaped quantum network},
  journal = {New J. Phys.},
  volume = {19},
  pages = {113020},
  year = {2017},
  doi = {10.1088/1367-2630/aa8b9b},
  url = {https://doi.org/10.1088/1367-2630/aa8b9b}
}

@article{Gallego2010,
  author = {Gallego, Rodrigo and Brunner, Nicolas and Hadley, Christopher and Ac\'in, Antonio},
  title = {Device-independent tests of classical and quantum dimensions},
  journal = {Phys. Rev. Lett.},
  volume = {105},
  pages = {230501},
  year = {2010},
  doi = {10.1103/PhysRevLett.105.230501},
  url = {https://doi.org/10.1103/PhysRevLett.105.230501}
}

@article{Bowles2014,
  author = {Bowles, Joseph and Quintino, Marco T\'ulio and Brunner, Nicolas},
  title = {Certifying the dimension of classical and quantum systems in a prepare-and-measure scenario with independent devices},
  journal = {Phys. Rev. Lett.},
  volume = {112},
  pages = {140407},
  year = {2014},
  doi = {10.1103/PhysRevLett.112.140407},
  url = {https://doi.org/10.1103/PhysRevLett.112.140407}
}

@article{Bowles2015,
  author = {Bowles, Joseph and Brunner, Nicolas and Paw\l{}owski, Marcin},
  title = {Testing dimension and nonclassicality in communication networks},
  journal = {Phys. Rev. A},
  volume = {92},
  pages = {022351},
  year = {2015},
  doi = {10.1103/PhysRevA.92.022351},
  url = {https://doi.org/10.1103/PhysRevA.92.022351}
}

@article{Spee2020a,
  author = {Spee, Cornelia and Siebeneich, Hendrik and Gloger, Timm Florian and Kaufmann, Peter and Johanning, Michael and Kleinmann, Matthias and Wunderlich, Christof and G\"uhne, Otfried},
  title = {Genuine temporal correlations can certify the quantum dimension},
  journal = {New J. Phys.},
  volume = {22},
  pages = {023028},
  year = {2020},
  doi = {10.1088/1367-2630/ab6d42},
  url = {https://doi.org/10.1088/1367-2630/ab6d42}
}

@article{Spee2020b,
  author = {Spee, Cornelia and Budroni, Costantino and G\"uhne, Otfried},
  title = {Simulating extremal temporal correlations},
  journal = {New J. Phys.},
  volume = {22},
  pages = {103037},
  year = {2020},
  doi = {10.1088/1367-2630/abb899},
  url = {https://doi.org/10.1088/1367-2630/abb899}
}

@article{Briegel1998,
  author = {Briegel, H.-J. and D\"ur, W. and Cirac, J. I. and Zoller, P.},
  title = {Quantum repeaters: The role of imperfect local operations in quantum communication},
  journal = {Phys. Rev. Lett.},
  volume = {81},
  pages = {5932},
  year = {1998},
  doi = {10.1103/PhysRevLett.81.5932},
  url = {https://doi.org/10.1103/PhysRevLett.81.5932}
}

@article{Renou2021,
  author = {Renou, Marc-Olivier and Trillo, David and Weilenmann, Mirjam and Le, Thinh P. and Tavakoli, Armin and Gisin, Nicolas and Ac\'in, Antonio and Navascu\'es, Miguel},
  title = {Quantum theory based on real numbers can be experimentally falsified},
  journal = {Nature},
  volume = {600},
  pages = {625},
  year = {2021},
  doi = {10.1038/s41586-021-04160-4},
  url = {https://doi.org/10.1038/s41586-021-04160-4}
}

@article{Wolfe2019,
  author = {Wolfe, Elie and Spekkens, Robert W. and Fritz, Tobias},
  title = {The inflation technique for causal inference with latent variables},
  journal = {J. Causal Inference},
  volume = {7},
  pages = {20170020},
  year = {2019},
  doi = {10.1515/jci-2017-0020},
  url = {https://doi.org/10.1515/jci-2017-0020}
}

@article{Oreshkov2012,
  author = {Oreshkov, Ognyan and Costa, Fabio and Brukner, {\v{C}}aslav},
  title = {Quantum correlations with no causal order},
  journal = {Nat. Commun.},
  volume = {3},
  pages = {1092},
  year = {2012},
  doi = {10.1038/ncomms2076},
  url = {https://doi.org/10.1038/ncomms2076}
}

@article{Chiribella2009,
  author = {Chiribella, Giulio and D'Ariano, Giacomo Mauro and Perinotti, Paolo},
  title = {Theoretical framework for quantum networks},
  journal = {Phys. Rev. A},
  volume = {80},
  pages = {022339},
  year = {2009},
  doi = {10.1103/PhysRevA.80.022339},
  url = {https://doi.org/10.1103/PhysRevA.80.022339}
}

@article{Goggin2011,
  author = {Goggin, M. E. and Almeida, M. P. and Barbieri, M. and Lanyon, B. P. and O'Brien, J. L. and White, A. G. and Pryde, G. J.},
  title = {Violation of the {L}eggett-{G}arg inequality with weak measurements of photons},
  journal = {Proc. Natl. Acad. Sci. USA},
  volume = {108},
  pages = {1256},
  year = {2011},
  doi = {10.1073/pnas.1005774108},
  url = {https://doi.org/10.1073/pnas.1005774108}
}

@article{Corcoles2021,
  author = {C\'orcoles, A. D. and Takita, Maika and Inoue, Ken and Lekuch, Scott and Minev, Zlatko K. and Chow, Jerry M. and Gambetta, Jay M.},
  title = {Exploiting dynamic quantum circuits in a quantum algorithm with superconducting qubits},
  journal = {Phys. Rev. Lett.},
  volume = {127},
  pages = {100501},
  year = {2021},
  doi = {10.1103/PhysRevLett.127.100501},
  url = {https://doi.org/10.1103/PhysRevLett.127.100501}
}

@article{Rosset2018,
  author = {Rosset, Denis and Buscemi, Francesco and Liang, Yeong-Cherng},
  title = {Resource theory of quantum memories and their faithful verification with minimal assumptions},
  journal = {Phys. Rev. X},
  volume = {8},
  pages = {021033},
  year = {2018},
  doi = {10.1103/PhysRevX.8.021033},
  url = {https://doi.org/10.1103/PhysRevX.8.021033}
}

@article{Rosset2016,
  author = {Rosset, Denis and Branciard, Cyril and Barnea, Tomer Jack and P\"utz, Gilles and Brunner, Nicolas and Gisin, Nicolas},
  title = {Nonlinear {B}ell inequalities tailored for quantum networks},
  journal = {Phys. Rev. Lett.},
  volume = {116},
  pages = {010403},
  year = {2016},
  doi = {10.1103/PhysRevLett.116.010403},
  url = {https://doi.org/10.1103/PhysRevLett.116.010403}
}

@article{MargenauHill1961,
  author = {Margenau, Henry and Hill, Robert Nyden},
  title = {Correlation between measurements in quantum theory},
  journal = {Prog. Theor. Phys.},
  volume = {26},
  pages = {722},
  year = {1961},
  doi = {10.1143/PTP.26.722},
  url = {https://doi.org/10.1143/PTP.26.722}
}

@article{Kirkwood1933,
  author = {Kirkwood, John G.},
  title = {Quantum statistics of almost classical assemblies},
  journal = {Phys. Rev.},
  volume = {44},
  pages = {31},
  year = {1933},
  doi = {10.1103/PhysRev.44.31},
  url = {https://doi.org/10.1103/PhysRev.44.31}
}

@article{Dirac1945,
  author = {Dirac, P. A. M.},
  title = {On the analogy between classical and quantum mechanics},
  journal = {Rev. Mod. Phys.},
  volume = {17},
  pages = {195},
  year = {1945},
  doi = {10.1103/RevModPhys.17.195},
  url = {https://doi.org/10.1103/RevModPhys.17.195}
}

@article{Giarmatzi2021,
  author = {Giarmatzi, Christina and Costa, Fabio},
  title = {Witnessing quantum memory in non-{M}arkovian processes},
  journal = {Quantum},
  volume = {5},
  pages = {440},
  year = {2021},
  doi = {10.22331/q-2021-04-26-440},
  url = {https://doi.org/10.22331/q-2021-04-26-440}
}

@article{Wang2019,
  author = {Wang, Yukun and Primaatmaja, Ignatius William and Lavie, Emilien and Varvitsiotis, Antonios and Lim, Charles Ci Wen},
  title = {Characterising the correlations of prepare-and-measure quantum networks},
  journal = {npj Quantum Inf.},
  volume = {5},
  pages = {17},
  year = {2019},
  doi = {10.1038/s41534-019-0133-3},
  url = {https://doi.org/10.1038/s41534-019-0133-3}
}

@article{Hoffmann2018,
  author = {Hoffmann, Jannik and Spee, Cornelia and G\"uhne, Otfried and Budroni, Costantino},
  title = {Structure of temporal correlations of a qubit},
  journal = {New J. Phys.},
  volume = {20},
  pages = {102001},
  year = {2018},
  doi = {10.1088/1367-2630/aae87f},
  url = {https://doi.org/10.1088/1367-2630/aae87f}
}

@article{Hoeffding1963,
  author = {Hoeffding, Wassily},
  title = {Probability inequalities for sums of bounded random variables},
  journal = {J. Am. Stat. Assoc.},
  volume = {58},
  pages = {13--30},
  year = {1963},
  doi = {10.1080/01621459.1963.10500830},
  url = {https://doi.org/10.1080/01621459.1963.10500830}
}

@article{Bennett1992,
  author = {Bennett, Charles H. and Wiesner, Stephen J.},
  title = {Communication via one- and two-particle operators on {Einstein-Podolsky-Rosen} states},
  journal = {Phys. Rev. Lett.},
  volume = {69},
  pages = {2881},
  year = {1992},
  doi = {10.1103/PhysRevLett.69.2881},
  url = {https://doi.org/10.1103/PhysRevLett.69.2881}
}

@article{Kundu2020,
  author = {Kundu, Amit and Molla, Mostak Kamal and Chattopadhyay, Indrani and Sarkar, Debasis},
  title = {Maximal qubit violation of $n$-local inequalities in a quantum network},
  journal = {Phys. Rev. A},
  volume = {102},
  pages = {052222},
  year = {2020},
  doi = {10.1103/PhysRevA.102.052222},
  url = {https://doi.org/10.1103/PhysRevA.102.052222}
}

@article{Chakrabarty2026CV,
  author = {Chakrabarty, Sudip and Kundu, Amit and Majumdar, A. S.},
  title = {Nonlocality in continuous-variable quantum networks},
  journal = {APS Open Sci.},
  volume = {1},
  pages = {000095},
  year = {2026},
  doi = {10.1103/dklm-6g7s},
  url = {https://doi.org/10.1103/dklm-6g7s}
}

@misc{Chakrabarty2026Tri,
  author = {Chakrabarty, Sudip and Kundu, Amit},
  title = {Network nonlocality with tripartite entangled sources},
  year = {2026},
  eprint = {2610.35838},
  archivePrefix = {arXiv},
  primaryClass = {quant-ph},
  doi = {10.48550/arXiv.2610.35838},
  url = {https://arxiv.org/abs/2610.35838}
}

@article{Chakrabarty2026KD,
  author = {Chakrabarty, Sudip and Mallick, Bivas and Mukherjee, Saheli and Maity, Ananda G.},
  title = {Probing {K}irkwood-{D}irac nonpositivity and its operational implications via moments},
  journal = {Phys. Rev. A},
  volume = {113},
  pages = {032434},
  year = {2026},
  doi = {10.1103/lkcb-nqqb},
  url = {https://doi.org/10.1103/lkcb-nqqb}
}

@article{Chakrabarty2026MH,
doi = {10.1088/2058-9565/aec478},
url = {https://doi.org/10.1088/2058-9565/aec478},
year = {2026},
month = {nov},
publisher = {IOP Publishing},
volume = {11},
number = {4},
pages = {0450e6},
author = {Chakrabarty, Sudip},
title = {Quantifying {M}argenau–{H}ill nonclassicality},
journal = {Quantum Science and Technology}
}

@article{Munshi2022,
  author = {Munshi, Sneha and Pan, A. K.},
  title = {Characterizing nonlocal correlations through various $n$-locality inequalities in a quantum network},
  journal = {Phys. Rev. A},
  volume = {105},
  pages = {032216},
  year = {2022},
  doi = {10.1103/PhysRevA.105.032216},
  url = {https://doi.org/10.1103/PhysRevA.105.032216}
}

@book{Bhatia1997,
  author = {Bhatia, Rajendra},
  title = {Matrix Analysis},
  series = {Graduate Texts in Mathematics},
  volume = {169},
  publisher = {Springer},
  address = {New York},
  year = {1997},
  doi = {10.1007/978-1-4612-0653-8},
  url = {https://doi.org/10.1007/978-1-4612-0653-8}
}

@incollection{McDiarmid1989,
  author = {McDiarmid, Colin},
  title = {On the method of bounded differences},
  booktitle = {Surveys in Combinatorics, 1989},
  series = {London Mathematical Society Lecture Note Series},
  volume = {141},
  publisher = {Cambridge University Press},
  address = {Cambridge},
  pages = {148--188},
  year = {1989},
  doi = {10.1017/CBO9781107359949.008},
  url = {https://doi.org/10.1017/CBO9781107359949.008}
}

@article{deVicente2017,
  author = {de Vicente, Julio I.},
  title = {Shared randomness and device-independent dimension witnessing},
  journal = {Phys. Rev. A},
  volume = {95},
  pages = {012340},
  year = {2017},
  doi = {10.1103/PhysRevA.95.012340},
  url = {https://doi.org/10.1103/PhysRevA.95.012340}
}

@article{FrenkelWeiner2015,
  author = {Frenkel, P{\'e}ter E. and Weiner, Mih{\'a}ly},
  title = {Classical information storage in an $n$-level quantum system},
  journal = {Commun. Math. Phys.},
  volume = {340},
  pages = {563},
  year = {2015},
  doi = {10.1007/s00220-015-2463-0},
  url = {https://doi.org/10.1007/s00220-015-2463-0}
}

@article{Sun2020,
  author = {Sun, Yong-Nan and Liu, Zhao-Di and Bowles, Joseph and Chen, Geng and Xu, Xiao-Ye and Tang, Jian-Shun and Li, Chuan-Feng and Guo, Guang-Can},
  title = {Experimental certification of quantum dimensions and irreducible high-dimensional quantum systems with independent devices},
  journal = {Optica},
  volume = {7},
  pages = {1073},
  year = {2020},
  doi = {10.1364/OPTICA.396932},
  url = {https://doi.org/10.1364/OPTICA.396932}
}

@article{Bialecki2024,
  author = {Bia{\l}ecki, Tomasz and Rybotycki, Tomasz and Batle, Josep and Tworzyd{\l}o, Jakub and Bednorz, Adam},
  title = {Precise certification of a qubit space},
  journal = {EPJ Quantum Technol.},
  volume = {11},
  pages = {21},
  year = {2024},
  doi = {10.1140/epjqt/s40507-024-00230-4},
  url = {https://doi.org/10.1140/epjqt/s40507-024-00230-4}
}

@article{Rybotycki2025,
  author = {Rybotycki, Tomasz and Bia{\l}ecki, Tomasz and Batle, Josep and Tworzyd{\l}o, Jakub and Bednorz, Adam},
  title = {Cross-platform certification of the qubit space with a minimal number of parameters},
  journal = {Sci. Rep.},
  volume = {15},
  pages = {43201},
  year = {2025},
  doi = {10.1038/s41598-025-27248-7},
  url = {https://doi.org/10.1038/s41598-025-27248-7}
}

@article{CohenRothblum1993,
  author = {Cohen, Joel E. and Rothblum, Uriel G.},
  title = {Nonnegative ranks, decompositions, and factorizations of nonnegative matrices},
  journal = {Linear Algebra Appl.},
  volume = {190},
  pages = {149},
  year = {1993},
  doi = {10.1016/0024-3795(93)90224-C},
  url = {https://doi.org/10.1016/0024-3795(93)90224-C}
}

\end{document}